\pdfoutput=1
\documentclass[11pt]{article}
\usepackage[letterpaper,margin=1in]{geometry}
\usepackage[T1]{fontenc}
\usepackage[utf8]{inputenc}
\usepackage{lmodern}
\usepackage{microtype}
\usepackage{amsmath,amssymb}
\usepackage{graphicx}
\usepackage{booktabs,tabularx,array,longtable}
\usepackage[font=small,labelfont=bf,skip=4pt]{caption}
\usepackage{enumitem}
\usepackage{xcolor}
\usepackage{float}
\usepackage[section,above]{placeins}
\usepackage[most]{tcolorbox}
\usepackage{tikz}
\usetikzlibrary{positioning,arrows.meta,shapes.geometric,calc}
\usepackage[colorlinks=true,linkcolor=blue!45!black,citecolor=blue!45!black,urlcolor=blue!45!black]{hyperref}
\usepackage{xurl}
\hypersetup{pdftitle={Big Model, Fixed GPUs: Multi-GPU LLM Inference That Fits, Runs Fast, and Stays Accurate},
  pdfauthor={Luv Verma},
  pdfkeywords={LLM inference, multi-GPU inference, long-context inference, mixture-of-experts, tensor parallelism,
  chunked prefill, quantization, KV cache, vLLM, RULER}}
\usepackage{fancyhdr}

\setlist{itemsep=0.15em,topsep=0.25em,leftmargin=1.4em}

\newcommand{\x}{\ensuremath{\times}}
\newcommand{\cfg}[1]{\textsf{#1}}                         % configuration name
\newcommand{\rtw}{correct\,$\rightarrow$\,wrong}
\newcommand{\wtr}{wrong\,$\rightarrow$\,correct}
\newcommand{\Nact}{N_{\mathrm{act}}}
\newcommand{\Ntot}{N_{\mathrm{tot}}}
\newcommand{\figw}[3]{%
  \begin{figure}[!htb]\centering
  \includegraphics[width=\linewidth]{figs/#1}
  \caption{#2}\label{fig:#3}
  \end{figure}}

\definecolor{cardframe}{gray}{0.62}
\definecolor{cardback}{gray}{0.975}
\definecolor{cardtitle}{gray}{0.90}
\definecolor{exback}{RGB}{242,247,253}
\definecolor{exframe}{RGB}{37,125,224}
\definecolor{takeback}{RGB}{247,247,247}

\newtcolorbox{card}[1]{enhanced,colback=cardback,colframe=cardframe,boxrule=0.5pt,arc=2pt,
  left=6pt,right=6pt,top=4pt,bottom=4pt,fonttitle=\bfseries\small,coltitle=black,colbacktitle=cardtitle,
  title={#1},before skip=8pt,after skip=8pt}
\newenvironment{cardrows}{\small\renewcommand{\arraystretch}{1.25}%
  \tabularx{\linewidth}{@{}>{\bfseries\raggedright\arraybackslash}p{2.05cm}>{\raggedright\arraybackslash}X@{}}}%
  {\endtabularx}
\newtcolorbox{notebox}[2][]{enhanced,colback=white,colframe=cardframe,boxrule=0.5pt,arc=2pt,
  left=7pt,right=7pt,top=5pt,bottom=5pt,fonttitle=\bfseries\small,coltitle=black,colbacktitle=cardtitle,
  title={#2},before skip=8pt,after skip=8pt,#1}
\newtcolorbox{example}[1][]{enhanced,colback=exback,colframe=exback,borderline west={2pt}{0pt}{exframe},
  boxrule=0pt,arc=0pt,left=9pt,right=7pt,top=4pt,bottom=4pt,before skip=7pt,after skip=7pt,
  fontupper=\small,before upper={\textbf{Worked example#1.}\ }}
\newtcolorbox{takeawaybox}[1]{enhanced,colback=takeback,colframe=black!55,boxrule=0.5pt,arc=2pt,
  left=7pt,right=7pt,top=4pt,bottom=4pt,before skip=8pt,after skip=8pt,fontupper=\small,
  before upper={\textbf{#1}\ }}
\newenvironment{takeaway}[1]{\FloatBarrier\begin{takeawaybox}{#1}}{\end{takeawaybox}}
\newtcbox{\goodchip}{on line,arc=2pt,colback=green!9!white,colframe=green!40!black,boxrule=0.4pt,
  left=2pt,right=2pt,top=0.6pt,bottom=0.6pt,fontupper=\sffamily\scriptsize}
\newtcbox{\costchip}{on line,arc=2pt,colback=red!7!white,colframe=red!55!black,boxrule=0.4pt,
  left=2pt,right=2pt,top=0.6pt,bottom=0.6pt,fontupper=\sffamily\scriptsize}
\newtcbox{\nonechip}{on line,arc=2pt,colback=black!4,colframe=black!35,boxrule=0.4pt,
  left=2pt,right=2pt,top=0.6pt,bottom=0.6pt,fontupper=\sffamily\scriptsize}

\makeatletter
\newcommand{\stepbar}[1]{%
  \par\nobreak\noindent\begin{tikzpicture}[font=\sffamily\scriptsize]
  \foreach \i/\name in {1/Fit,2/Why slow,3/All GPUs,4/Engine,5/Chunk size,6/Precision,7/Context,8/Scale}{
    \ifnum\i=#1
      \node[draw=black!75,fill=black!75,text=white,rounded corners=1.5pt,minimum height=0.42cm,
            minimum width=1.93cm,inner sep=1pt] at (\i*2.04,0) {\i\ \ \name};
    \else\ifnum\i<#1
      \node[draw=black!25,fill=black!10,text=black!70,rounded corners=1.5pt,minimum height=0.42cm,
            minimum width=1.93cm,inner sep=1pt] at (\i*2.04,0) {\i\ \ \name};
    \else
      \node[draw=black!25,fill=white,text=black!55,rounded corners=1.5pt,minimum height=0.42cm,
            minimum width=1.93cm,inner sep=1pt] at (\i*2.04,0) {\i\ \ \name};
    \fi\fi}
  \end{tikzpicture}\par\nobreak\vspace{0.15em}\@afterheading}
\makeatother

\title{\vspace{-1.2em}\textbf{Big Model, Fixed GPUs:\\ Multi-GPU LLM Inference That Fits,\\ Runs Fast, and Stays Accurate}\\[0.5em]
\large A deployment study of a 122B mixture-of-experts model on eight A100 40GB GPUs}
\author{Luv Verma, PhD}
\date{}

\begin{document}
\maketitle
\thispagestyle{fancy}
\vspace{-1.6em}

\begin{abstract}
\noindent
A team may need to run a large model on the GPUs it already has. Which settings help the model fit, reduce
request time, and preserve answer quality? We study this question for Qwen3.5-122B-A10B on eight NVIDIA A100
40GB GPUs, using prompts of 32K to 256K tokens and the RULER benchmark. We compare six groups of settings,
from how work is shared across GPUs to precision and request concurrency. BF16 inference is demonstrated
through 256K. At 128K, the initial layer-dispatched runner takes a median of 105.9~s per request; a
tensor-parallel vLLM configuration with larger prefill chunks takes 7.23~s, about 15\x\ faster. Increasing the
chunk size alone loses no previously correct answer against default vLLM on 1,008 items. Lower precision
provides more cache capacity, but its speed and quality effects differ. Int4 reduces request time by 9.5\%
against default BF16 while losing three correct answers on 360 items and failing the category-quality
requirement. The results lead to a practical decision procedure: check memory and request admission, identify
the phase that takes the time, and evaluate each change against the workload and accuracy it must support.
\end{abstract}

\section{Introduction}
\label{sec:intro}

A team wants to use a model that is too large for one GPU. Its GPU allocation is fixed, so it must decide how
to place the model, which precision to use, and how much work the remaining memory can support. Three
questions guide that decision.
\begin{enumerate}[itemsep=0.1em]
\item \textbf{Fit.} Does the model fit in the memory of the GPUs we have?
\item \textbf{Speed.} Once it fits, how fast can it generate output?
\item \textbf{Accuracy.} Do the changes we make to fit the model, or to speed it up, change its answers?
\end{enumerate}

The questions are linked. Storing weights with fewer bits saves memory but can change answers. Reading a
prompt in larger chunks can reduce latency while requiring more working memory. A layout that is faster for a
short answer may admit a shorter maximum sequence. We call a setting we can change a \emph{lever}. For each
comparison, we explain the reason to test it, report what happened, and check the answers.

\paragraph{The case we study.}
We study Qwen3.5-122B-A10B~\cite{qwen35}, a \emph{mixture-of-experts} (MoE) model: it has 122B parameters in
total, but each token uses only about 10B of them. The hardware is one \emph{node}, meaning one server, with
eight NVIDIA A100 GPUs of 40~GB each. The test data come from the RULER benchmark~\cite{ruler}. Each test
\emph{item} is a long prompt of 32K to 256K tokens with a short expected answer, and RULER checks whether the
model's answer contains the expected text. Our main quality set has 1,008 items with 128K-token prompts.
Timing uses a separate, smaller set, defined in Section~\ref{sec:method}.

The practical difficulty is that a resource saving does not determine the final outcome. Fewer bytes need not
mean a faster request. A busy GPU need not be doing useful model computation. And an unchanged number of
correct answers can hide losses on individual items. We examine these effects together so that a reader can
see which change addresses a constraint and which new constraint it introduces.

\paragraph{Main result.}
The starting configuration places consecutive groups of layers on different GPUs using Hugging Face
Transformers~\cite{accelerate}. This \emph{baseline} fits, but a 128K request takes 105.9~s. A tensor-parallel
vLLM configuration with larger prompt chunks reduces the median to 7.23~s while retaining BF16 weights
(Figure~\ref{fig:1}). The engine, kernels, and work distribution change together; the later ablations separate
the settings that can be tested individually.

\figw{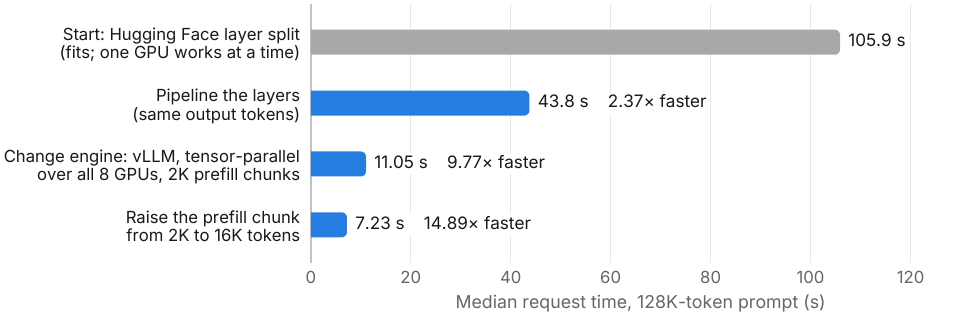}{\textbf{From 105.9~s to 7.23~s per request, with the same weights.} Median time of one request
with a 128K-token prompt on eight A100 GPUs. Speedups use matched items and need not equal the ratios of the
displayed medians; Section~\ref{sec:measure_speed} gives the timing boundaries and summaries.}{1}

\begin{notebox}{Six findings that guide the deployment}
\begin{enumerate}[leftmargin=1.5em,itemsep=0.25em]
\item \textbf{Fitting is only the first step.} The baseline executes one GPU's layers at a time. Moving to
the tensor-parallel engine gives a reported 9.77\x\ speedup (Sections~\ref{sec:slow} and~\ref{sec:parallel}).
\item \textbf{A utilization of 91\% did not mean the GPUs were computing.} In one configuration
\texttt{nvidia-smi} showed 91\% utilization. Averaged over the eight GPUs, compute kernels occupied 3\% of the
profiling window. Most summed kernel time was in communication kernels, which can include waiting
(Section~\ref{sec:parallel}).
\item \textbf{One setting gave the largest tuning gain.} Reading the prompt in chunks of 16K tokens instead
of 2K cut request time by 34.5\%, with no lost correct answer against the 2K setting on 1,008 items
(Section~\ref{sec:chunk}).
\item \textbf{Lower precision increased capacity, with mixed speed results.} Text-layer FP8 was slower; Int4
reduced time by 9.5\% against default BF16. Neither establishes the effect of combining quantization with the
tuned chunk size (Section~\ref{sec:precision}).
\item \textbf{The number of correct answers hid changed answers.} With 4-bit weights, 340 of 360 answers
were correct, the same number as before. But three correct answers had become wrong, and three wrong answers
had become correct (Section~\ref{sec:precision}).
\item \textbf{More requests and more GPUs are different choices.} Four outstanding 128K requests did not
increase throughput. A second node raised total throughput by 1.88\x, using twice as many GPUs
(Section~\ref{sec:scale}).
\end{enumerate}
\end{notebox}

\paragraph{What this study adds.}
NVIDIA's benchmarking guidance defines the latency and throughput metrics~\cite{nvidia_nim_bench}; research on
inference cost explains the hardware limits~\cite{pope2023,erdil2025}. We connect these ideas to a complete
deployment decision, including settings that failed the objective and answer changes that aggregate scores
hid. The result is a record of which choices were useful under this GPU budget and why.

\paragraph{Scope.}
This is a case study of one model, one GPU generation, and mostly one request at a time. Its numerical
rankings need not transfer to another deployment. The procedure does: check admission, identify the dominant
cost, and compare speed and answers against a named reference. Calculations, fitted models, and projections
are identified where they appear.

\begin{figure}[!t]
\centering
\begin{tikzpicture}[font=\sffamily\footnotesize,
  q/.style={draw=black!45,rounded corners=2pt,fill=black!5,align=left,text width=6.75cm,inner sep=4pt,minimum height=0.9cm},
  ans/.style={align=left,text width=8.2cm,inner sep=1pt,text=black!85,font=\sffamily\scriptsize,anchor=west},
  hdr/.style={font=\sffamily\scriptsize\bfseries,text=black!60,anchor=south west,inner sep=1pt},
  arr/.style={-{Stealth[length=4.5pt]},draw=black!60,line width=0.6pt},
  grp/.style={font=\sffamily\scriptsize\bfseries,text=black!60,rotate=90,anchor=south,inner sep=2pt},
  node distance=0.27cm]
\node[q,fill=white] (s0) {\textbf{Start.} A model that is larger than one GPU, and a fixed set of GPUs.};
\node[q,below=of s0] (s1) {\textbf{Step 1: Does the model fit in memory?}\\{\scriptsize Section~\ref{sec:fit}}};
\node[q,below=of s1] (s2) {\textbf{Step 2: Why is the baseline slow?}\\{\scriptsize Section~\ref{sec:slow}}};
\node[q,below=of s2] (s3) {\textbf{Step 3: Use all GPUs at the same time}\\{\scriptsize Section~\ref{sec:parallel}}};
\node[q,below=of s3] (s4) {\textbf{Step 4: Which engine settings matter?}\\{\scriptsize Section~\ref{sec:engine}}};
\node[q,below=of s4] (s5) {\textbf{Step 5: Choose the prefill chunk size}\\{\scriptsize Section~\ref{sec:chunk}}};
\node[q,below=of s5] (s6) {\textbf{Step 6: Does lower precision help?}\\{\scriptsize Section~\ref{sec:precision}}};
\node[q,below=of s6] (s7) {\textbf{Step 7: What changes with longer prompts?}\\{\scriptsize Section~\ref{sec:context}}};
\node[q,below=of s7] (s8) {\textbf{Step 8: How can we serve more requests?}\\{\scriptsize Section~\ref{sec:scale}}};
\node[q,below=of s8,fill=black!16,draw=black!70,line width=0.8pt] (s9) {\textbf{Choose a configuration.}\\ Compare results (Section~\ref{sec:pareto}) with your constraints (Section~\ref{sec:decide}).};
\foreach \a/\b in {s0/s1,s1/s2,s2/s3,s3/s4,s4/s5,s5/s6,s6/s7,s7/s8,s8/s9} \draw[arr] (\a.south) -- (\b.north);
\node[hdr] at ($(s0.north west)+(0,0.08)$) {THE QUESTION OF EACH STEP};
\node[hdr] at ($(s0.north east)+(0.35,0.08)$) {WHAT WE FOUND, AND WHY THE NEXT STEP FOLLOWS};
\node[ans] at ($(s0.east)+(0.35,0)$) {Memory is a hard limit: a model that does not fit cannot run.\\\textbf{So we check memory first.}};
\node[ans] at ($(s1.east)+(0.35,0)$) {BF16 runs on eight GPUs; four cannot hold the weights.\\\textbf{The next question is how efficiently it runs.}};
\node[ans] at ($(s2.east)+(0.35,0)$) {One 128K request takes 105.9 s: one GPU works at a time.\\\textbf{So we change how the GPUs share the work.}};
\node[ans] at ($(s3.east)+(0.35,0)$) {The tensor-parallel engine takes 11.05 s per request.\\\textbf{We now test its individual settings.}};
\node[ans] at ($(s4.east)+(0.35,0)$) {Two defaults matter; reading the prompt dominates latency.\\\textbf{So we tune the prefill chunk size.}};
\node[ans] at ($(s5.east)+(0.35,0)$) {16K chunks: 7.23 s, no correct answer lost. Weights unchanged.\\\textbf{So we test whether fewer bits help further.}};
\node[ans] at ($(s6.east)+(0.35,0)$) {Fewer bits free capacity, but some settings fail the quality check.\\\textbf{We retain BF16 and test longer prompts.}};
\node[ans] at ($(s7.east)+(0.35,0)$) {Time grows faster than the prompt: 19.83 s at 256K.\\\textbf{So we ask how to serve many requests.}};
\node[ans] at ($(s8.east)+(0.35,0)$) {Queue depth four gives no gain here; two nodes give 1.88\x.\\\textbf{We compare the eligible choices for each objective.}};
% groups
\draw[black!45,line width=0.8pt] ($(s1.north west)+(-0.22,0)$) -- ($(s1.south west)+(-0.22,0)$);
\node[grp] at ($(s1.west)+(-0.26,0)$) {FIT};
\draw[black!45,line width=0.8pt] ($(s2.north west)+(-0.22,0)$) -- ($(s5.south west)+(-0.22,0)$);
\node[grp] at ($(s2.north west)!0.5!(s5.south west)+(-0.26,0)$) {SPEED};
\draw[black!45,line width=0.8pt] ($(s6.north west)+(-0.22,0)$) -- ($(s8.south west)+(-0.22,0)$);
\node[grp] at ($(s6.north west)!0.5!(s8.south west)+(-0.26,0)$) {PRECISION, CONTEXT, LOAD};
\end{tikzpicture}
\caption{\textbf{The path of the paper.} Left: the question of each step. Right: what the step found, which
is the reason for the next step. The sections use the same step names. After every change we also check
whether answers changed (Section~\ref{sec:measure_acc}).}
\label{fig:2}
\end{figure}
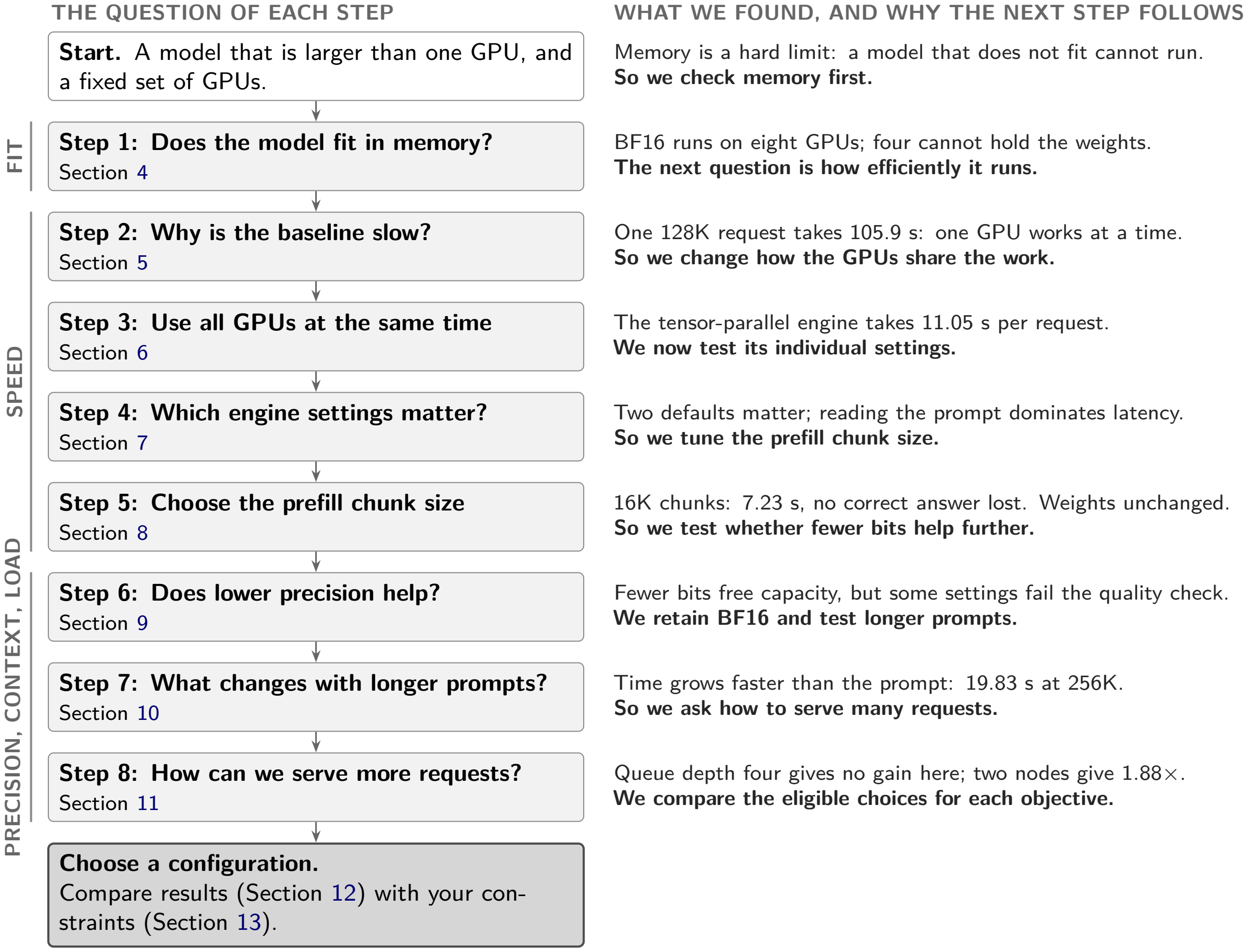

\paragraph{How to read the paper.}
Sections~\ref{sec:problem} and~\ref{sec:method} define the terms, workload, and quality checks.
Figure~\ref{fig:2} then follows eight questions: memory, baseline execution, parallelism, engine settings,
chunk size, precision, context length, and serving load. Each step explains why the next question matters.
Section~\ref{sec:pareto} compares the resulting operating points; Section~\ref{sec:decide} turns them into a
decision table for different GPU and workload constraints.

\section{The problem and the terms}
\label{sec:problem}

Before changing settings, we need to specify what a request must do and which limits it must satisfy.

\subsection{Terms}
\label{sec:terms}

Table~\ref{tab:1} lists the terms that appear in every section. Terms that belong to one step, such as the
ways to split a model across GPUs, are defined in that step.

\begin{table}[!htb]
\centering\small
\renewcommand{\arraystretch}{1.22}
\caption{Terms used in this paper.}
\label{tab:1}
\begin{tabularx}{\linewidth}{@{}>{\raggedright\arraybackslash\bfseries}p{2.9cm}>{\raggedright\arraybackslash}X@{}}
\toprule
\normalfont Term & Meaning \\
\midrule
Token & A piece of text, usually a word or part of a word. Prompt and answer lengths are counted in tokens. \\
Prompt, sequence length & The prompt is the input text. The live sequence includes input and generated
tokens. K means 1,024, so 128K denotes 131,072 tokens. \\
Prefill & The phase that processes the prompt and prepares the first output token. \\
Decode & Generation after the first output token, one token per sequence at each step. \\
TTFT & Time from request submission to the first output token, including prefill and other delays inside
that timing boundary. \\
TPOT & The reported time-per-output-token metric. Section~\ref{sec:measure_speed} explains the first-token
convention used in calculations. \\
Weights & The learned parameters. In the fully resident deployments studied here, they are held across the
allocated GPUs. \\
Precision & The number of bits that store one number. BF16 is a 16-bit floating-point format, FP8 is an
8-bit floating-point format, and Int4 is a 4-bit integer format. Storing weights with fewer bits is called
quantization. \\
KV cache & Full-attention layers retain keys and values for earlier tokens so that later tokens can reuse
them. This cache grows as the sequence grows. Other layer types can keep a fixed-size state. \\
Cache capacity & The engine's aggregate token capacity in its reserved cache pool. It is distinct from the
configured maximum length of one sequence. \\
Engine & The software that loads the model and runs requests. We use Hugging Face Transformers and
vLLM~\cite{vllm}. \\
Kernel & One small program that runs on the GPU, for example one matrix multiplication. One step of the
model runs many kernels. \\
Node, replica & A node is one server; ours has eight GPUs. A replica is one complete copy of the model
that serves requests on its own. \\
Configuration & One complete choice of settings: engine, split across GPUs, chunk size, precision, and so
on. \\
Reference & The configuration that a change is compared with. \\
\bottomrule
\end{tabularx}
\end{table}

\subsection{The choice we need to make}
\label{sec:formula}

The hardware and workload define which configurations are eligible. The hardware gives us $G$ GPUs with $U$
usable bytes each. The workload $\mathcal{W}$ specifies prompt lengths, the output space to reserve, and the number of
concurrent requests. Among eligible configurations $c$, a latency objective asks for
\begin{equation}
\begin{aligned}
\min_{c}\quad & t(c) && \text{goal: the shortest request time}\\
\text{subject to}\quad & M_g(c)\le U\ \ \text{on every GPU } g && \text{Limit 1: memory}\\
& \mathcal{A}(c,\mathcal{W})=1 && \text{Limit 2: request admission}\\
& \rho_k(c)\ge 1-\varepsilon\ \ \text{in every task category } k && \text{Limit 3: accuracy}
\end{aligned}
\label{eq:1}
\end{equation}
Admission, written $\mathcal{A}=1$, means the engine can accept the required workload. Each prompt plus its
output allowance must stay within the configured sequence limit; concurrent requests must also fit the cache
pool and available workspace. Loading the weights alone is not enough~\cite{vllm_engineargs}.
Table~\ref{tab:2} defines the symbols, and Figure~\ref{fig:3} connects the checks to the case study.

\begin{table}[!htb]
\centering\small
\renewcommand{\arraystretch}{1.18}
\caption{Symbols in Eq.~\eqref{eq:1}. Example results refer to the stated workload, rather than one combined
measurement of memory, timing, and accuracy.}
\label{tab:2}
\begin{tabularx}{\linewidth}{@{}>{\raggedright\arraybackslash}p{1.5cm}>{\raggedright\arraybackslash}X>{\raggedright\arraybackslash}p{4.9cm}@{}}
\toprule
Symbol & Meaning & In our case \\
\midrule
$c$ & A configuration: one value for every setting we can change & see Figure~\ref{fig:4} \\
$G$ & Number of GPUs & 8 \\
$U$ & Usable memory on one GPU & 39.5~GiB of the 40~GB card \\
$M_g(c)$ & Memory required on GPU $g$ for the workload & Budgeted in Step~1; live memory is not inferred from
reserved pool size \\
$\mathcal{W}$ & Prompt, output, and concurrency requirements & Main timing at 128K; separate context tests through
256K \\
$\mathcal{A}$ & Whether the configuration admits the workload & Check both sequence limit and total cache demand \\
$t(c)$ & Time of one request & 7.23~s for a 128K prompt \\
$\rho_k(c)$ & Category score divided by the reference score on the same items & Lowest reported ratio 1.000
for the tuned BF16 screen \\
$\varepsilon$ & The accuracy loss we accept in a category & 0.01 \\
\bottomrule
\end{tabularx}
\end{table}

\figw{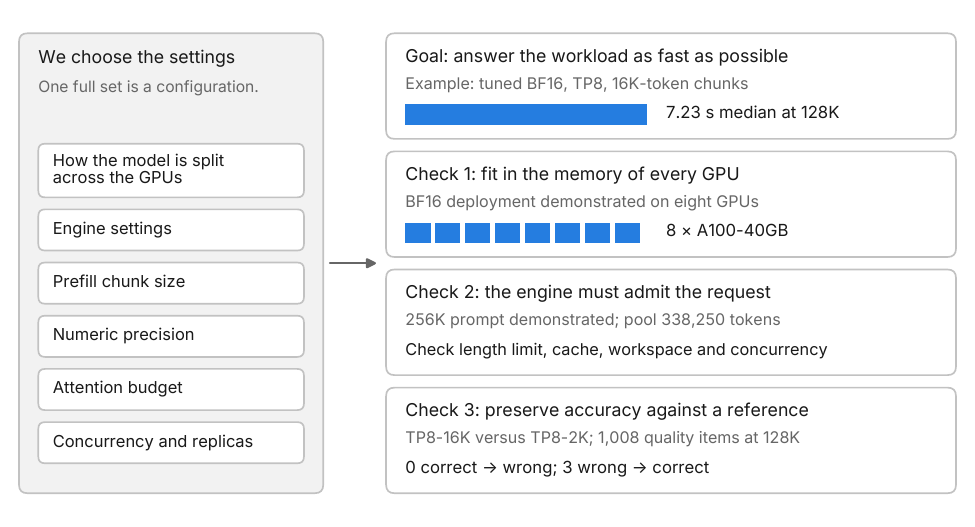}{\textbf{From settings to deployment requirements.} The tuned BF16 configuration illustrates the
goal and three checks. Timing and the main quality comparison use 128K prompts; the 256K admission result is a
separate context test.}{3}

The first two checks answer whether the workload fits. The third asks whether the answers remain acceptable.
Only then do we rank eligible configurations for speed. A throughput objective changes the quantity being
optimized, while retaining the admission and quality checks. Section~\ref{sec:measure_acc} adds the
answer-level quality rule used in this study.

\subsection{The six levers}
\label{sec:levers}

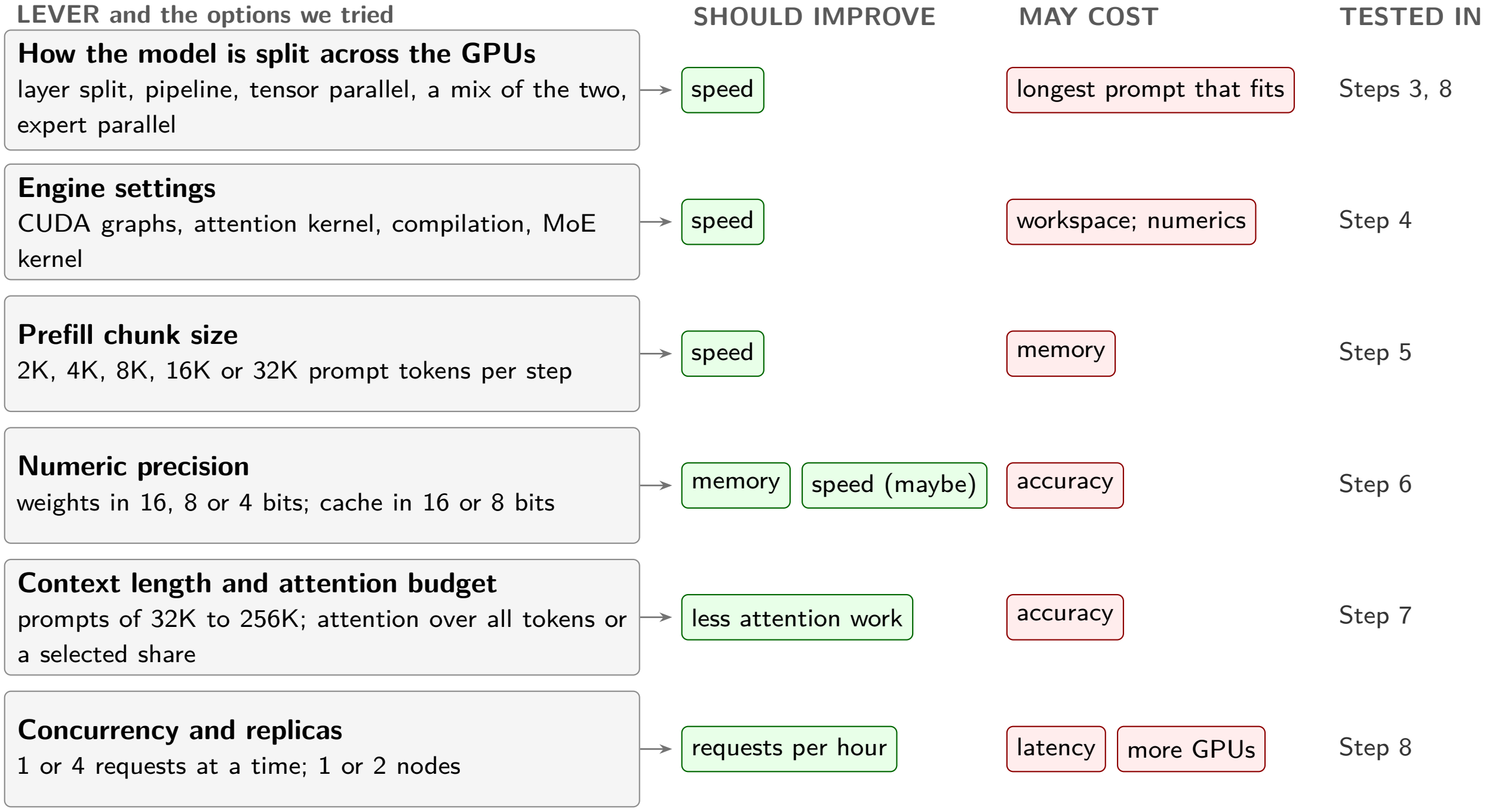
\begin{figure}[!htb]
\centering
\begin{tikzpicture}[font=\sffamily\footnotesize,
  lever/.style={draw=black!45,rounded corners=2pt,fill=black!4,align=left,text width=6.75cm,inner sep=4pt,minimum height=1.28cm,anchor=west},
  good/.style={draw=green!40!black,fill=green!9,rounded corners=2pt,inner sep=3pt,minimum height=0.5cm,anchor=west,font=\sffamily\scriptsize},
  cost/.style={draw=red!55!black,fill=red!7,rounded corners=2pt,inner sep=3pt,minimum height=0.5cm,anchor=west,font=\sffamily\scriptsize},
  hdr/.style={font=\sffamily\scriptsize\bfseries,text=black!65,anchor=west},
  stp/.style={anchor=west,font=\sffamily\scriptsize,text=black!80},
  arr/.style={-{Stealth[length=4pt]},draw=black!55,line width=0.5pt}]
\def\xg{7.5}\def\xc{11.1}\def\xs{14.65}
\node[hdr] at (0,0.82) {LEVER and the options we tried};
\node[hdr] at (\xg,0.82) {SHOULD IMPROVE};
\node[hdr] at (\xc,0.82) {MAY COST};
\node[hdr] at (\xs,0.82) {TESTED IN};
% row 1
\node[lever] (l1) at (0,0) {\textbf{How the model is split across the GPUs}\\{\scriptsize layer split, pipeline, tensor parallel, a mix of the two, expert parallel}};
\draw[arr] (l1.east) -- (\xg-0.1,0);
\node[good] at (\xg,0) {speed};
\node[cost] at (\xc,0) {longest prompt that fits};
\node[stp] at (\xs,0) {Steps 3, 8};
% row 2
\node[lever] (l2) at (0,-1.46) {\textbf{Engine settings}\\{\scriptsize CUDA graphs, attention kernel, compilation, MoE kernel}};
\draw[arr] (l2.east) -- (\xg-0.1,-1.46);
\node[good] at (\xg,-1.46) {speed};
\node[cost] at (\xc,-1.46) {workspace; numerics};
\node[stp] at (\xs,-1.46) {Step 4};
% row 3
\node[lever] (l3) at (0,-2.92) {\textbf{Prefill chunk size}\\{\scriptsize 2K, 4K, 8K, 16K or 32K prompt tokens per step}};
\draw[arr] (l3.east) -- (\xg-0.1,-2.92);
\node[good] at (\xg,-2.92) {speed};
\node[cost] at (\xc,-2.92) {memory};
\node[stp] at (\xs,-2.92) {Step 5};
% row 4
\node[lever] (l4) at (0,-4.38) {\textbf{Numeric precision}\\{\scriptsize weights in 16, 8 or 4 bits; cache in 16 or 8 bits}};
\draw[arr] (l4.east) -- (\xg-0.1,-4.38);
\node[good] (g4) at (\xg,-4.38) {memory};
\node[good,right=0.12cm of g4,anchor=west] {speed (maybe)};
\node[cost] at (\xc,-4.38) {accuracy};
\node[stp] at (\xs,-4.38) {Step 6};
% row 5
\node[lever] (l5) at (0,-5.84) {\textbf{Context length and attention budget}\\{\scriptsize prompts of 32K to 256K; attention over all tokens or a selected share}};
\draw[arr] (l5.east) -- (\xg-0.1,-5.84);
\node[good] at (\xg,-5.84) {less attention work};
\node[cost] at (\xc,-5.84) {accuracy};
\node[stp] at (\xs,-5.84) {Step 7};
% row 6
\node[lever] (l6) at (0,-7.3) {\textbf{Concurrency and replicas}\\{\scriptsize 1 or 4 requests at a time; 1 or 2 nodes}};
\draw[arr] (l6.east) -- (\xg-0.1,-7.3);
\node[good] at (\xg,-7.3) {requests per hour};
\node[cost] (c6) at (\xc,-7.3) {latency};
\node[cost,right=0.12cm of c6,anchor=west] {more GPUs};
\node[stp] at (\xs,-7.3) {Step 8};
\end{tikzpicture}
\caption{\textbf{The six levers.} Green shows the intended benefit; red shows a requirement to recheck. These
are reasons to test a setting, not guaranteed effects. The sparse-attention experiment measures quality; it
does not establish a runtime saving.}
\label{fig:4}
\end{figure}

A lever is a setting we can change. Figure~\ref{fig:4} lists the six groups of levers in this study. For each
group it gives the options we tried, what the lever should improve, and what it may cost. The last column says
which step tests it.

When BF16 fits, we first test changes to execution and chunk size. They preserve the intended model and
attention pattern, though different numerical execution can still change answers. Precision and attention
selection alter the representation or computation more directly, so their quality checks are especially
important. Concurrency and replicas then address how to serve many requests with the chosen configuration.

\section{How we measure}
\label{sec:method}

Each comparison names what changed, what stayed fixed, and which reference it uses. We measure the resource or
speed benefit and check whether the answers change. Some comparisons alter one setting; changes of engine or
parallel layout can alter several components together. Their results describe the complete configuration.

\subsection{Speed}
\label{sec:measure_speed}

\paragraph{Time of one request.}
A request first reads the prompt and produces its first output token. Decode then produces the remaining
tokens. If the answer contains $n_{\mathrm{out}}$ tokens, its latency is
\begin{equation}
t_{\mathrm{req}} \;=\; \mathrm{TTFT} \;+\; (n_{\mathrm{out}}-1)\,d ,
\label{eq:2}
\end{equation}
where $d$ is the mean time between subsequent output tokens for that request. The first token is already
included in TTFT, as in NVIDIA's metric definitions~\cite{nvidia_nim_metrics}. TTFT can also include queueing
or other delays inside the timing boundary. We report step-time summaries as TPOT and use
Eq.~\eqref{eq:2} for explicitly stated scenarios.

\begin{example}[ (scenario)]
Use the tuned configuration's reported TTFT of 6.81~s and assume a constant 9.85~ms between later tokens. A
64-token answer would take $6.81+63\times 0.00985=7.43$~s; a 512-token answer would take 11.84~s. The same
prompt can therefore call for different tuning when the required answer is longer. These are calculations, not
measured output lengths. In the reported short-answer workload, first-token latency dominates the request
time.
\end{example}

\paragraph{Throughput and cost.}
Let $\bar n$ be the average number of requests in flight and $\bar t$ their mean latency in a steady
workload. The throughput relation and resource cost are
\begin{equation}
Q \;=\; \frac{3600\,\bar n}{\bar t}\ \text{requests per hour},
\qquad
\text{cost} \;=\; \frac{1000\,G}{Q}\ \text{GPU-hours per 1,000 requests}.
\label{eq:3}
\end{equation}
The first relation uses compatible averages; it does not hold by substituting a latency median and a queue
limit. In the results, $Q$ is the reported completed-request throughput. Resource cost counts every allocated
GPU, including all replicas.

\begin{example}
The tuned configuration finishes $Q=507.4$ requests per hour on $G=8$ GPUs. Then 1,000 requests
cost $1000\times 8/507.4=15.8$ GPU-hours.
\end{example}

\paragraph{Comparing two configurations.}
Prompts differ in length, so their times differ. To compare a new configuration with its reference, we run
both on the same items and compare item by item:
\begin{equation}
r \;=\; \operatorname*{median}_{i}\ \frac{t_i^{\text{new}}}{t_i^{\text{reference}}} .
\label{eq:4}
\end{equation}
Here $t_i$ is the request time on item $i$. A value of $r$ below 1 means the new configuration is faster,
and $1/r$ is the speedup. We call $r$ the \emph{paired time ratio}. Its 95\% interval comes from 10,000
bootstrap resamples of the items~\cite{efron1993}.

\begin{example}
We compare 16K-token chunks with 2K-token chunks on the 20 timing items. For each item we divide
the two request times. The median of the 20 ratios is $r=0.655$, with a 95\% interval of [0.648, 0.659]. The
request takes 65.5\% of the time it took before, a cut of 34.5\%.
\end{example}

For the tuned configuration, the median paired speedup over 20 items is 14.89\x\ [14.81, 14.92]. Dividing the
two displayed medians instead gives $105.89/7.232=14.64$\x; these are different summaries.
Figure~\ref{fig:1} also includes the \cfg{HF pipeline}'s 2.37\x\ result, which is a ratio of matched execution
totals on 60 items. Including the full item wall time gives 2.22\x. We keep these timing boundaries distinct
and use ``about 15\x'' for the overall magnitude of the tuned result.

\subsection{Accuracy}
\label{sec:measure_acc}

\paragraph{The data.}
We measure accuracy on RULER~\cite{ruler}, a benchmark built to test whether a model can use a long prompt.
Each item has three parts: a long prompt, a question about information placed somewhere in that prompt, and a
list of expected strings. We use nine RULER tasks in four categories (Table~\ref{tab:3}).

\begin{table}[!htb]
\centering\small
\renewcommand{\arraystretch}{1.2}
\caption{The RULER tasks we use, by category.}
\label{tab:3}
\begin{tabularx}{\linewidth}{@{}>{\raggedright\arraybackslash}p{2.9cm}>{\raggedright\arraybackslash}p{5.0cm}>{\raggedright\arraybackslash}X@{}}
\toprule
Category & Tasks & What the model must do \\
\midrule
Retrieval & needle: single, multiple keys, multiple values, multiple queries & Find one or more facts
(``needles'') inserted in long filler text. \\
Multi-hop tracing & variable tracking & Follow a chain of variable assignments spread over the prompt. \\
Aggregation & common-words extraction, frequent-words extraction & Name the words that occur most often
across the whole prompt. \\
Question answering (QA) & single-hop QA, multi-hop QA & Answer a question about a document placed among
distracting documents. \\
\bottomrule
\end{tabularx}
\end{table}

\paragraph{Why RULER.}
RULER suits this study for three reasons. The prompt length can be set, so the same tasks run at 32K, 128K
and 256K tokens. Its short answers make changes easy to inspect, and automatic scoring avoids a separate
model-based judge. The four categories also keep a concentrated loss visible. These structured tasks do not
cover every capability a production application may need.

\paragraph{How an answer is scored.}
The score of an answer is the share of the expected strings that it contains. For QA items, one accepted
string is enough. An item is \emph{fully correct} when its score is 1.

\paragraph{Four checks.}
After a change we compare the new answers with the reference answers on the same items, in four ways. Each
check finds something the others can miss.
\begin{enumerate}[itemsep=0.1em]
\item \textbf{Mean score.} The average score over all items. It gives the overall level.
\item \textbf{Fully correct items.} How many items are fully correct.
\item \textbf{Flips.} We count changed answers in each direction~\cite{dutta2024}: \rtw\ and \wtr.
\item \textbf{Category ratio $\rho_k$.} The score in category $k$ divided by the reference score in that
category. It finds a loss concentrated in one kind of task.
\end{enumerate}
Flips matter because the two directions cancel in the count of correct items (Figure~\ref{fig:5}):
\begin{equation}
\begin{aligned}
\text{change in correct items} &\;=\; \#(\text{\wtr}) \;-\; \#(\text{\rtw}),\\
\text{flips} &\;=\; \#(\text{\wtr}) \;+\; \#(\text{\rtw}).
\end{aligned}
\label{eq:5}
\end{equation}

\figw{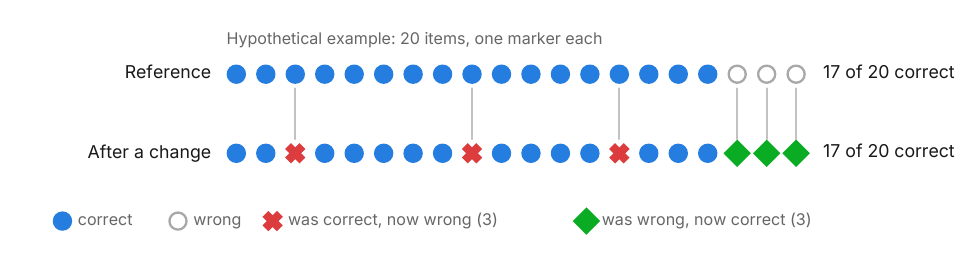}{\textbf{Why we count flips.} In this made-up example of 20 items, 17 are correct before and after
the change. The count hides that six answers changed, three in each direction.}{5}

Where a change is supposed to be exact, we also use a fifth and stricter check: the output tokens must be
identical to the reference.

\paragraph{The selection rule.}
We first require a configuration to fit the workload and pass the quality screen. For an experiment whose
goal is lower request latency, we also require a substantial timing improvement:
\begin{equation}
\begin{aligned}
\text{latency screen:}\quad & r\le 0.95,\ \text{with its 95\% interval below } 1,\\
\text{quality screen:}\quad & \min_k \rho_k \ge 0.99
\quad\text{and}\quad
\#(\text{\rtw}) \le 0.02\,N ,
\end{aligned}
\label{eq:6}
\end{equation}
where $N$ is the number of items. These thresholds are choices for this study: at least 5\% lower latency, no
category more than 1\% below its reference score, and harmful flips on at most 2\% of items. A speed gain does
not override a failed quality condition. Capacity and throughput experiments use the same quality screen but
a different objective: fitting the required workload or serving more requests with the allocated GPUs.
Passing this benchmark screen does not establish equal accuracy on other inputs.

\subsection{Setup}
\label{sec:setup}

\begin{itemize}[itemsep=0.2em]
\item \textbf{Hardware.} One node with eight NVIDIA A100-SXM 40GB GPUs. Each GPU has a peak of 312~TFLOP/s in
BF16 and a memory bandwidth of 1.555~TB/s~\cite{a100}. A second, identical node is used only to test a
second copy of the model (Step~8).
\item \textbf{Model.} Qwen3.5-122B-A10B with BF16 weights~\cite{qwen35}. It has 48 layers. 12 of them use
full attention and 36 use linear attention with a fixed-size state. Each MoE layer has 256 experts, and a
token is routed to 8 of them.
\item \textbf{Software.} Hugging Face Transformers 5.19.0 and vLLM 0.35.0~\cite{vllm}, on PyTorch 2.8.0.
\item \textbf{Accuracy workload.} 1,008 fixed RULER items with 128K prompts. Most changes are first
screened on 180 or 360 of these items.
\item \textbf{Timing workload.} 60 requests over 20 items with 128K prompts (median 130,352 tokens), one
request at a time.
\item \textbf{Other workloads.} A context sweep from 32K to 256K (Step~7), and an operational run of 360
items at 32K in which each prompt is answered 17 times with different attention settings (Steps~2 and~8).
Appendix~\ref{app:setup} gives the full list.
\end{itemize}

\paragraph{Named configurations.}
Four configurations appear in many sections, and Table~\ref{tab:4} names them. In these names, TP8 stands for
tensor parallelism over 8 GPUs, and 2K or 16K is the prefill chunk size. Both terms are explained where they
are first used, in Steps~3 and~5.

\begin{table}[!htb]
\centering\small
\renewcommand{\arraystretch}{1.2}
\caption{The four named configurations. All use BF16 weights on eight GPUs. Request times are medians for a
128K prompt.}
\label{tab:4}
\begin{tabularx}{\linewidth}{@{}>{\raggedright\arraybackslash}p{2.6cm}>{\raggedright\arraybackslash}X>{\raggedright\arraybackslash}p{3.4cm}r@{}}
\toprule
Name & What it is & Role & Request \\
\midrule
\cfg{HF layer split} & Hugging Face Transformers. Consecutive layers sit on consecutive GPUs. & the
baseline & 105.9~s \\
\cfg{HF pipeline} & The same placement, but the GPUs work on different prompt chunks at the same time. &
keeps the baseline's exact output & 43.76~s \\
\cfg{TP8-2K} & vLLM. Every layer is split across all eight GPUs (tensor parallelism). Prefill chunks of
2,048 tokens. & reference for Steps~4 to~6 & 11.05~s \\
\cfg{TP8-16K} & The same with prefill chunks of 16,384 tokens. & the tuned configuration & 7.23~s \\
\bottomrule
\end{tabularx}
\end{table}

\paragraph{Computed values.}
Numbers that we computed from measurements, such as fitted curves and bounds, are named as such in the text,
and Appendix~\ref{app:formulas} lists where each formula comes from.

\paragraph{Relation to common benchmarking practice.}
NVIDIA recommends comparing throughput and latency at stated input lengths, output lengths, and concurrency
levels~\cite{nvidia_nim_bench,nvidia_nim_ref,dinatale2025}. We use these metrics and attach memory-admission
and answer-quality checks to the operating points. Most configurations here have one measured load level;
they do not define full serving curves.

\section{Step 1: Does the model fit in memory?}
\label{sec:fit}
\stepbar{1}

Memory is the first question because it is a hard limit. Each GPU must hold its share of the weights, cache
and working memory. We first estimate those parts, then check which configurations actually ran.

\subsection{What each GPU must hold}

The memory used on GPU $g$ is the sum of five parts, and the sum must stay below the usable memory $U$:
\begin{equation}
M_g \;=\; W_g + K_g + S_g + A_g + R_g \;\le\; U .
\label{eq:7}
\end{equation}
Table~\ref{tab:5} explains the parts. This is bookkeeping of what the engine places on a GPU. The condition
must hold on every GPU separately: a total that fits across the node is not enough.

\begin{table}[!htb]
\centering\small
\renewcommand{\arraystretch}{1.15}
\caption{Symbols of Step~1.}
\label{tab:5}
\begin{tabularx}{\linewidth}{@{}>{\raggedright\arraybackslash}p{1.6cm}>{\raggedright\arraybackslash}X@{}}
\toprule
Symbol & Meaning \\
\midrule
$W_g$ & Weights stored on GPU $g$ \\
$K_g$ & Attention KV cache on GPU $g$ \\
$S_g$ & State of the linear-attention layers. For a fixed number of live requests, its size does not grow
with the prompt. \\
$A_g$ & Working memory of the largest single step \\
$R_g$ & Buffers of the engine and the GPU runtime \\
$N,\ b$ & Number of stored parameters, and bits per parameter \\
$\kappa$ & Logical KV bytes for one token across the full model \\
$L_{\mathrm{attn}}$ & Number of layers with full attention (12 here) \\
$h_{\mathrm{kv}},\ d_{\mathrm{head}}$ & Number of key--value heads (2), and width of one head (256) \\
$b_{\mathrm{kv}}$ & Bytes per number in the cache (2 for BF16) \\
$m^{*}$ & Assumed allowance per GPU for all allocations other than weights \\
\bottomrule
\end{tabularx}
\end{table}

The next two subsections compute the two large parts, the weights and the cache.

\subsection{Weights}

$N$ parameters stored with $b$ bits each take
\begin{equation}
W \;=\; \frac{N\,b}{8}\ \text{bytes},
\qquad W_g \approx \frac{W}{G}\ \ \text{when the weights are spread evenly over } G \text{ GPUs}.
\label{eq:8}
\end{equation}
The first part converts bits to bytes. The second assumes an even spread. Quantization metadata and weights
kept at a higher precision can add to this ideal payload.

For a mixture-of-experts model, $N$ is the total parameter count. A token uses 8 of the 256 experts in each
MoE layer (Figure~\ref{fig:6}); across the full model, about 10B of the 122B parameters are active for that
token. A fully GPU-resident deployment still loads all experts, because other tokens can use other experts.
The active count describes token computation; the total count determines the weight budget.

\figw{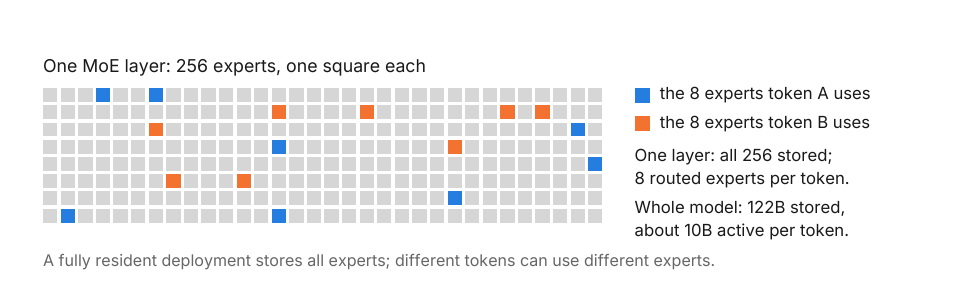}{\textbf{Memory follows the total parameter count; computation follows the active count.} One MoE
layer has 256 experts. Each token is routed to 8 of them; the two illustrated tokens use different sets.}{6}

\begin{example}
122B parameters at 16 bits are $122\times 10^{9}\times 16/8=244\times 10^{9}$ bytes, or 227.2~GiB. The
published checkpoint's tensor index lists 250,173,007,840 bytes, or 233.0~GiB~\cite{qwen35}. An even split of
that inventory gives $233.0/8=29.1$~GiB per GPU on eight GPUs, and 58.2~GiB on four. Four 40~GB cards
therefore cannot hold the complete BF16 checkpoint in GPU memory.
\end{example}

Figure~\ref{fig:7} repeats this calculation for several GPU counts. Ideal 8-bit weights reach 29.1~GiB per
GPU on four GPUs, and ideal 4-bit weights on two. Halving the bits halves the weight payload; cache and
working memory still have to fit.

\figw{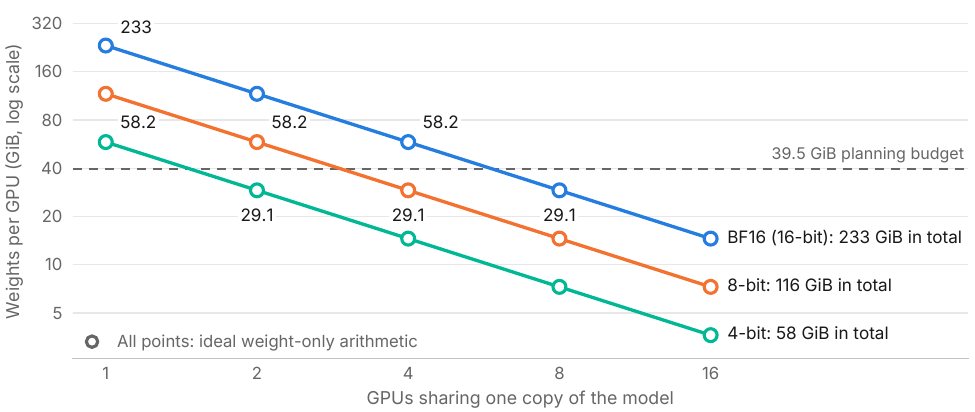}{\textbf{Calculated weights per GPU for the 233~GiB checkpoint} (Eq.~\ref{eq:8}). All plotted
values assume an even split and ideal storage at the stated precision. A value below the dashed memory limit
still needs room for cache and workspace. The Int4 checkpoint is estimated at about 65~GiB, above the ideal
4-bit line.}{7}

\subsection{KV cache}

The cache keeps one key and one value for every token, in every full-attention layer and every key--value
head. Its logical size is
\begin{equation}
\kappa \;=\; 2\,L_{\mathrm{attn}}\,h_{\mathrm{kv}}\,d_{\mathrm{head}}\,b_{\mathrm{kv}}\ \text{bytes per token},
\qquad
K \;=\; \kappa \times (\text{number of cached tokens}).
\label{eq:9}
\end{equation}
The factor 2 counts the key and the value. This is the cache-size calculation used in the vLLM
paper~\cite{vllm}, before accounting for how the engine stores it across devices.

\begin{example}
For this model in BF16, $\kappa=2\times 12\times 2\times 256\times 2=24{,}576$ bytes, or 24~KiB per token. A
256K prompt has 262,144 tokens, so its logical attention cache is $262{,}144\times 24~\text{KiB}=6.0$~GiB. A
128K prompt needs 3.0~GiB.
\end{example}

Only 12 of the 48 layers use full attention, which keeps this cache small for a model of this size. With full
attention in all 48 layers, the logical cache would be four times larger.

\paragraph{What the engine reserves.}
The logical size is not yet a per-GPU allocation. The engine must arrange the cache alongside the state of the
other layers~\cite{vllm_hybrid}. In the tuned configuration, it reports a reserved pool of 8.46~GiB per GPU
and room for 338,250 tokens. Their ratio is
\begin{equation}
\kappa_g \;=\; \frac{\text{reserved pool per GPU}}{\text{reported token capacity}}
\;=\; \frac{8.46~\text{GiB}}{338{,}250~\text{tokens}}
\;\approx\; 26.2~\text{KiB per token, per GPU}.
\label{eq:10}
\end{equation}
This calculated ratio describes the reservation. It does not measure the bytes used by one more token:
reserved pools can include padding and other state. Nor does the ratio alone show whether attention KV is
replicated. The practical lesson is to inspect the engine's allocation instead of simply dividing the logical
cache by the GPU count.

\begin{example}
For a planning illustration, allocate the pool in proportion to token count. Using the unrounded ratio, 256K
tokens receive 6.56~GiB per GPU. This is the lower bar in Figure~\ref{fig:8}; it is not a measured
live-request footprint.
\end{example}

The allocation ratio also changes with the layout. The TP4\x PP2 configuration of Step~8 gives about 6.4~KiB
per token per GPU. A ratio from one layout should not be carried over to another.

\paragraph{All parts together.}
The reported allocation ledger provides the first check of Eq.~\eqref{eq:7}.

\begin{example}
On each GPU, the engine reports 28.66~GiB of resident weights, an 8.46~GiB pool and 0.74~GiB of other
allocations: $28.66+8.46+0.74=37.86$~GiB. With the illustrative 256K pool share, the sum would be
$28.66+6.56+0.74=35.96$~GiB. The first sum is the reported ledger; the second is a calculation and does not
establish free memory during a request.
\end{example}

The resident weight allocation need not equal an even share of checkpoint bytes: the two describe different
stages of loading and execution.

\figw{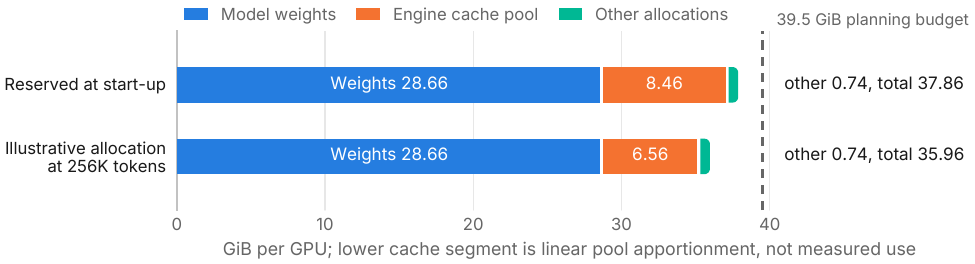}{\textbf{Reserved memory and an illustrative 256K allocation.} Top: the engine's reported
allocation ledger. Bottom: the pool is apportioned linearly by token count while weights and other
allocations are held fixed. Only the top bar is a reported allocation.}{8}

\subsection{Planning the number of GPUs}

To choose a GPU count to try, assume that $m^{*}$ bytes per GPU cover all non-weight allocations. With an even
weight split, the planning count is
\begin{equation}
G_{\mathrm{plan}}(b \mid m^{*}) \;=\; \left\lceil \frac{W(b)}{\,U-m^{*}\,} \right\rceil , \qquad U>m^{*}.
\label{eq:11}
\end{equation}
The denominator is the space left for weights, and the brackets round up to a whole GPU. The allowance must be
valid for the proposed precision and layout. Cache placement, workspace and supported splits can change with
GPU count, so this calculation does not establish a hardware minimum.

\begin{example}
Use the illustrative allowance $m^{*}=6.56+0.74=7.30$~GiB and the reported usable budget $U=39.5$~GiB. That
leaves 32.2~GiB for weights. Table~\ref{tab:6} shows the resulting planning counts and, separately, what was
run.
\end{example}

\begin{table}[!htb]
\centering\small
\renewcommand{\arraystretch}{1.15}
\caption{Conditional GPU-count calculation with a fixed 7.30~GiB non-weight allowance (Eq.~\ref{eq:11}). The
observed runs do not validate that allowance at every precision or GPU count.}
\label{tab:6}
\begin{tabular}{@{}lrrll@{}}
\toprule
Weights & Size $W$ & $W/32.2$ & Planning count & Observed run \\
\midrule
16-bit (BF16) & 233.0~GiB & 7.2 & 8 & 8 GPUs, through 256K \\
8-bit, ideal & 116.5~GiB & 3.6 & 4 & FP8: 4 GPUs, 128K \\
4-bit, ideal & 58.2~GiB & 1.8 & 2 & none at 2 GPUs \\
Int4 checkpoint estimate & about 65~GiB & 2.02 & 3 & 8 GPUs, 128K \\
\bottomrule
\end{tabular}
\end{table}

The four-GPU FP8 result comes from two replicas sharing an eight-GPU node. No two-GPU run, or BF16 run on six
or seven GPUs, is reported. The Int4 estimate's count of three is conditional arithmetic, not a validated
three-GPU layout.

\subsection{Peak memory does not show what a change saved}

Peak allocation checks whether a run stays within memory, but it can hide savings in one component. The
reported vLLM peaks lie between about 37.5 and 39.0~GiB per GPU (Figure~\ref{fig:9}). The engine can turn
space freed from weights into a larger reserved cache pool, leaving the total peak nearly unchanged.

\figw{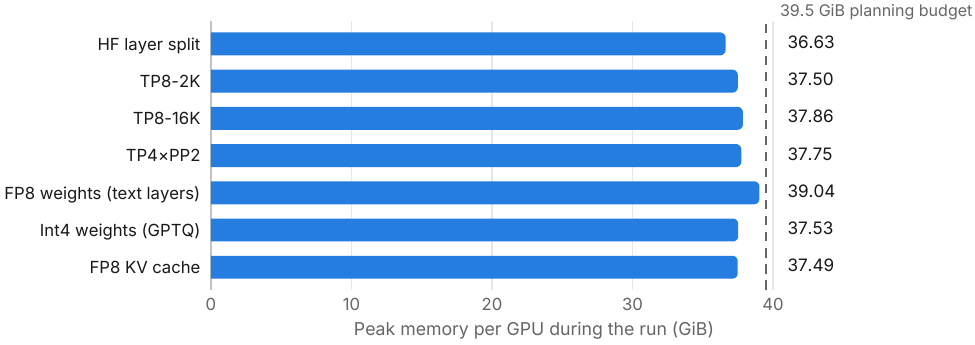}{\textbf{Similar peaks can hide different weight budgets.} Ideal 4-bit storage uses one quarter
of BF16 payload bytes before metadata and unquantized weights. The Int4 run still peaks at 37.53~GiB, within
0.03~GiB of its BF16 reference.}{9}

Cache capacity makes that extra space visible (Figure~\ref{fig:10}). It ranges from 144,704 to 2,168,748
tokens, a factor of 15, across runs whose peak memory differs by about 4\%.

\figw{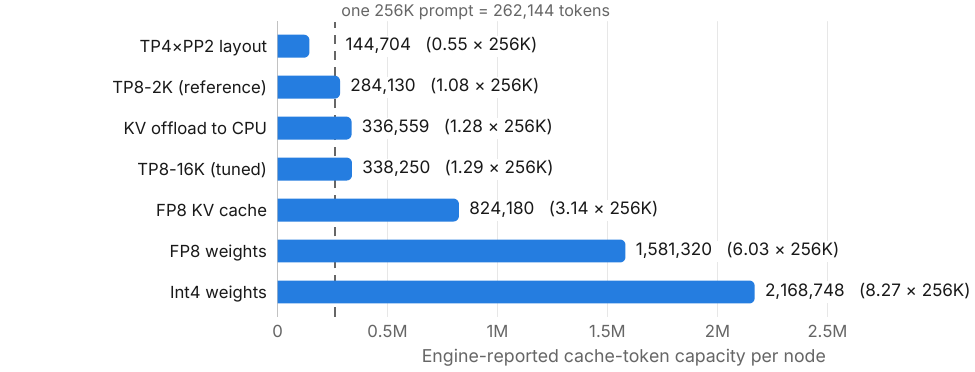}{\textbf{Memory levers change reported cache capacity.} Pool capacity in tokens, with multiples
of one 256K prompt. A value of 1.29 prompt-equivalents cannot hold two full 256K sequences. Admission must
also allow generated tokens, workspace and the configured sequence-length limit.}{10}

\begin{takeaway}{Step 1, answer.}
BF16 inference through 256K was demonstrated on eight GPUs; four cannot hold the complete BF16 weights. The
tuned pool has capacity for one 256K sequence, before its output allowance, but not two. \textbf{Next.} We
have a configuration that runs. We now measure why its starting execution is slow (Step~2).
\end{takeaway}

\section{Step 2: Why is the baseline slow?}
\label{sec:slow}
\stepbar{2}

Hugging Face Transformers can place a large model on several GPUs automatically: the first layers go on GPU~0,
the next layers on GPU~1, and so on~\cite{accelerate}. We call this placement a \emph{layer split}, and this
configuration (\cfg{HF layer split}) is our baseline. It ran without further changes, but the median 128K
request took 105.9~s. A batch of 63 operational items took more than four hours. To decide what to change, we
asked three questions.

\subsection{Which phase takes the time?}

Equation~\eqref{eq:2} separates time to the first token from the remaining decode steps. Which part dominates
depends on the workload (Figure~\ref{fig:11}). For the 128K short-answer workload, reported median prefill
and request times are 96.5 and 105.9~s: their ratio is 91\%. One 32K operational item gives the opposite
result. Its prompt is answered 17 times, and decode takes 297.9 of 333.8~s, or 89\%, across 1,845 steps
averaging about 161~ms each. The first workload needs faster prefill; the second needs faster decode.

\figw{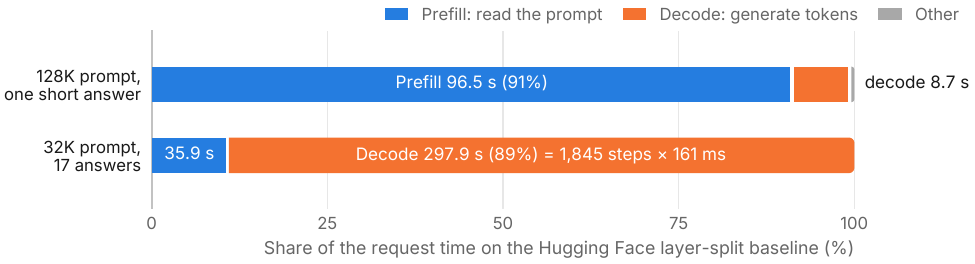}{\textbf{The same baseline has different bottlenecks on two workloads.} Top: reported phase
summaries for 128K prompts with short answers; the prefill share is a ratio of medians. Bottom: one 32K
operational item answered under 17 attention settings.}{11}

\subsection{How many GPUs work at the same time?}

In a layer split, a request passes through the GPUs in sequence. While one GPU computes its layers, the
others hold their weights and wait (Figure~\ref{fig:12}). Let $u_g$ be the share of the window in which GPU
$g$ computes. If at most one GPU computes at once, the node average satisfies
\begin{equation}
\bar u \;=\; \frac{1}{G}\sum_{g=1}^{G} u_g \;\le\; \frac{1}{G} \;=\; 12.5\% \quad\text{for } G=8 .
\label{eq:12}
\end{equation}
An individual GPU can exceed this share when its stage has more work. Equal stages would each have the same
share. The sequential execution itself is documented by Hugging Face~\cite{accelerate}.

\figw{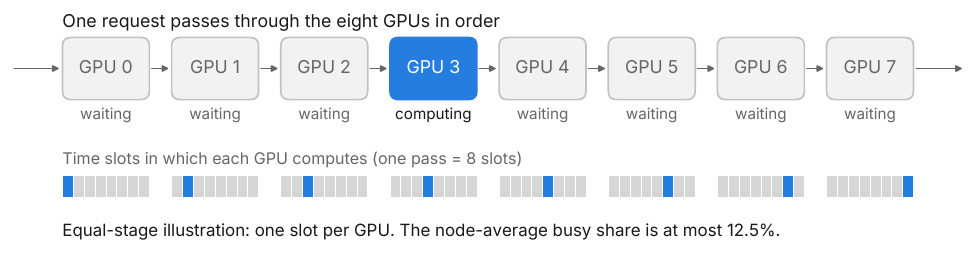}{\textbf{A layer split uses one GPU at a time.} The strips illustrate equal stage costs.
Equation~\eqref{eq:12} bounds the node average even when stage costs differ.}{12}

A kernel profile of one 32K item shows another source of idle time. Over 27.97~s, the eight GPUs together
spent 12.175 GPU-seconds in compute kernels. That is the work of 0.435 GPUs, or a 5.4\% average compute share
across the node. Figure~\ref{fig:13} groups the gaps between kernels by duration:
\begin{itemize}
\item \textbf{Long gaps (10~ms or more)} total 154.7 GPU-seconds. They are consistent with the long waits
between visits to a stage in serial execution.
\item \textbf{Short gaps (10 to 100~$\mu$s)} total 13.2 GPU-seconds across 483,475 gaps, slightly more than
the total compute-kernel time. Their mean is $13.2~\text{s}/483{,}475\approx 27~\mu$s. This motivates testing
host submission costs, although gap duration alone does not identify the cause.
\end{itemize}
The profile points to two useful tests: overlap work across GPUs, then examine the costs between kernels.

\figw{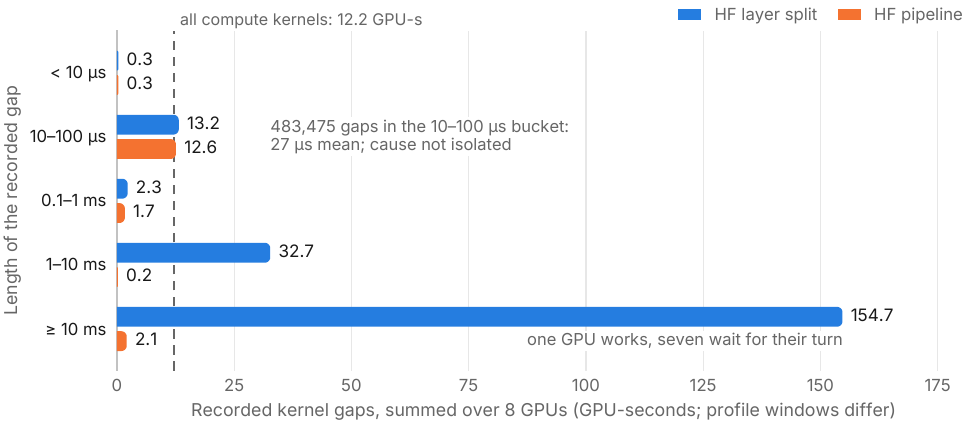}{\textbf{Idle time between kernels, summed over eight GPUs,} for one 32K item. The pipeline has
fewer idle gaps, but communication kernels can occupy periods of waiting. Fewer gaps therefore need not mean
less waiting. The dashed line is total compute-kernel time.}{13}

\subsection{How far is a decode step from the hardware limit?}

A simple lower bound counts only the active weights read for one token. With $\Nact$ active parameters in
BF16 (2 bytes each), memory bandwidth $B$ per GPU, and $G$ GPUs sharing one read of those weights,
\begin{equation}
t_{\text{step}} \;\ge\; \frac{2\,\Nact}{G\,B} .
\label{eq:13}
\end{equation}
This weight-streaming model follows the bandwidth reasoning used by Pope et al.\ and
Erdil~\cite{erdil2025,pope2023}. It leaves out attention, cache reads, recurrent state and communication, so
the time above the bound is not all removable overhead.

\begin{example}
$\Nact=10^{10}$ BF16 parameters occupy $2\times 10^{10}$ bytes. At the A100's peak bandwidth, one GPU needs
$\frac{2\times 10^{10}}{1.555\times 10^{12}}$ seconds, or 12.9~ms, for that read. Eight GPUs sharing it
ideally need 1.6~ms.
\end{example}

The baseline's 161~ms per forward pass at 32K is 12.5 times the one-GPU weight-read bound
(Figure~\ref{fig:14}). The tensor-parallel engine introduced next reports 9.8~ms per output token. Being
below the one-GPU bound is possible when several GPUs share the read; these different timing summaries remain
labeled in the figure.

\figw{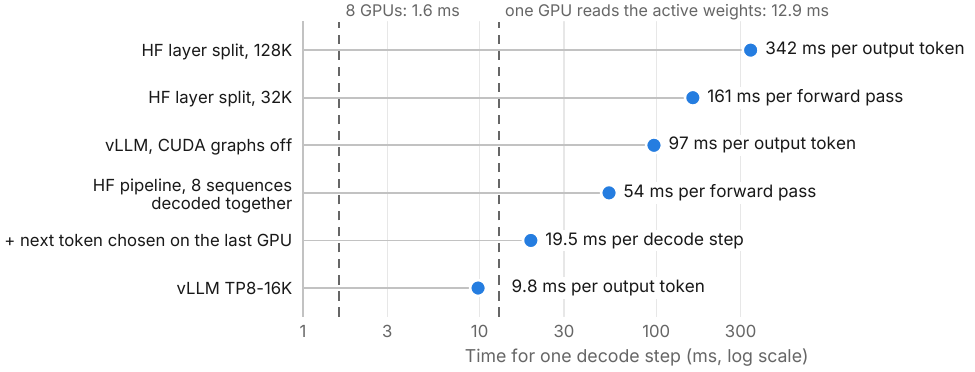}{\textbf{Reported decode times beside the weight-read bound} (Eq.~\ref{eq:13}). Rows retain their
original definitions: time per output token, per forward pass, or per decode cycle. The middle configurations
are explained in Steps~4 and~8.}{14}

\begin{takeaway}{Step 2, answer.}
Serial placement leaves most GPUs waiting, and the profile also shows substantial gaps between kernels. These
are reasons to test execution changes before reducing precision; the weight-only bound does not explain all
of the remaining time. \textbf{Next.} We compare ways to overlap work across GPUs (Step~3), then test engine
settings that affect the cost of each step (Step~4).
\end{takeaway}

\section{Step 3: Use all GPUs at the same time}
\label{sec:parallel}
\stepbar{3}

Step~2 showed that the baseline keeps one GPU busy at a time. This step asks how all eight GPUs can work on
one request together. We first explain the options, then test two of them.

\subsection{Three ways to split a model across GPUs}

\begin{itemize}
\item \textbf{Layer split.} Consecutive layers sit on consecutive GPUs. Each GPU passes its layer outputs to
the next, so one GPU computes at a time on this request. This is the baseline.
\item \textbf{Pipeline}~\cite{gpipe}. The layers stay where they are, but the prompt is cut into chunks. As
soon as GPU~0 has passed chunk~1 on to GPU~1, it starts chunk~2. Several GPUs then work at the same moment,
each on a different chunk.
\item \textbf{Tensor parallelism}~\cite{megatron}. Large operations within a layer are split across GPUs. The
GPUs work on the same tokens together and exchange partial results.
\end{itemize}
A fourth option, expert parallelism, places whole experts on different GPUs~\cite{deepspeedmoe}. We test it
in Step~8. The figures call a way of splitting the model a \emph{layout}.

Figure~\ref{fig:15} compares the three splits on an idealized prompt of eight chunks, where every chunk takes
one time slot on each stage. The layer split needs 64 slots. The pipeline needs 15. Tensor parallelism needs 8
if the work divides perfectly and communication is free. These numbers compare layouts with the same amount of
work; a change of engine can also change that work and its cost.

\figw{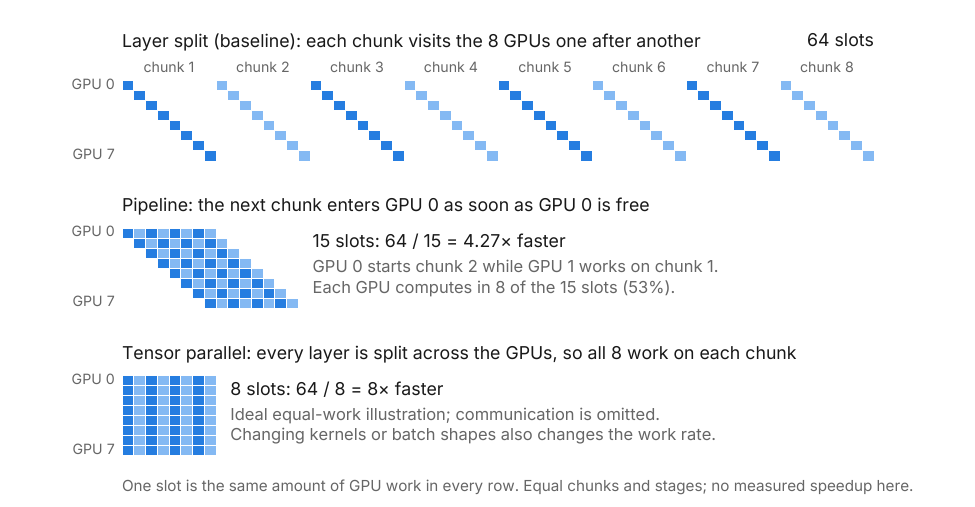}{\textbf{The same work under three splits,} with equal stage costs, perfect division of
tensor-parallel work, and no communication cost. Each row is one GPU and each coloured cell is one chunk being
processed. This is a model of overlap, not a ceiling on gains from changing the whole engine.}{15}

We tried the pipeline first, because it keeps the Hugging Face code and can reproduce the baseline's output
exactly.

\subsection{What a pipeline can give at best}

Suppose a prompt is cut into $C$ chunks and the model into $S$ stages, one per GPU, and every chunk costs one
time slot on every stage. Without overlap this takes $C\,S$ slots. With overlap, the last chunk starts after
$C-1$ slots and then needs $S$ more, so the whole prompt takes $C+S-1$ slots. This gives
\begin{equation}
\text{speedup} \;\le\; \frac{C\,S}{C+S-1},
\qquad
\text{busy share of one GPU} \;\le\; \frac{C}{C+S-1}.
\label{eq:14}
\end{equation}
This is the classical speedup of a linear pipeline from computer architecture~\cite{hwang1993}.

\begin{example}
For $C=8$ chunks and $S=8$ GPUs, the speedup is at most $64/15=4.27$\x, and each GPU is busy at most
$8/15=53.3\%$ of the time. These are the 64 and 15 slots of Figure~\ref{fig:15}.
\end{example}

We measured less: prefill became 2.84\x\ faster over 60 items. The host-timed stage intervals occupied 36.9\%
of the prefill window per GPU on average. These intervals include work and waits inside a stage; they are not
a measurement of compute-kernel occupancy. The next subsection examines why stages differ.

\subsection{Why the pipeline stays below this limit}

Eq.~\eqref{eq:14} assumes that every chunk costs the same. For a long prompt this is not true. In a
full-attention layer, each chunk attends to all chunks before it, so later chunks cost more.
Figure~\ref{fig:16} shows this in the trace of one request: the bars get longer from left to right.

\figw{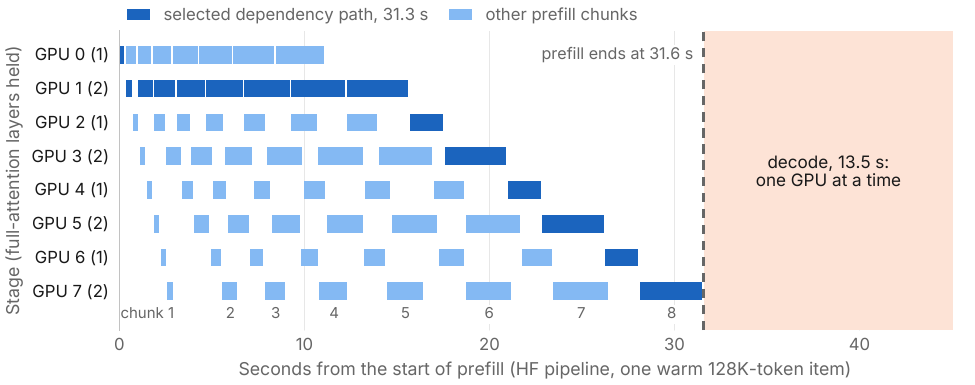}{\textbf{One 128K request on the pipeline.} Each row is one GPU, and its eight bars are
host-timed stage intervals for prompt chunks 1 to 8. The number in brackets is how many full-attention layers
the GPU holds. Dark bars mark the selected dependency path used in Eq.~\ref{eq:15}.}{16}

The growth is approximately linear (Figure~\ref{fig:17}): 0.43~s per chunk on GPUs that hold two
full-attention layers and 0.22~s on GPUs that hold one. Their ratio is 1.98, consistent with a larger
attention workload on the two-layer stages. The host trace does not separate attention from the other work
inside each stage. On a two-layer GPU the last chunk takes 3.4~s, against 0.38~s for the first.

\figw{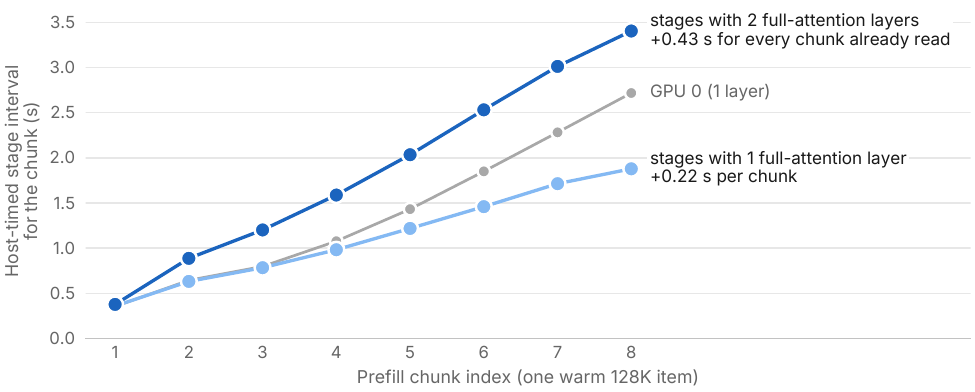}{\textbf{Later chunks cost more.} Host-timed interval for each of the eight chunks on one
pipeline stage, from Figure~\ref{fig:16}. The lines are means over GPUs 1, 3, 5, 7 (two full-attention layers)
and over GPUs 2, 4, 6 (one layer). GPU~0 also holds one layer and is slower than the other one-layer
stages.}{17}

\paragraph{A bound with unequal chunks.}
When chunks cost different amounts, any chain of work that has to happen in order gives a lower bound on the
total time. Let $\tau_{s,k}$ be the recorded interval for stage $s$ on chunk $k$, held fixed for this
calculation. Pick any GPU $s$. The first chunk must travel to it, then it must process all $C$ chunks, and
then the last chunk must travel through the remaining GPUs. The prefill cannot be shorter than this chain, for
any $s$:
\begin{equation}
T_{\text{pipe}} \;\ge\; \max_{s}\ \Bigl[\ \underbrace{\sum_{j<s}\tau_{j,1}}_{\text{chunk 1 reaches GPU } s}
\;+\; \underbrace{\sum_{k=1}^{C}\tau_{s,k}}_{\text{GPU } s \text{ does all chunks}}
\;+\; \underbrace{\sum_{j>s}\tau_{j,C}}_{\text{last chunk finishes}}\ \Bigr].
\label{eq:15}
\end{equation}
This uses the dependency-path argument from flow-shop scheduling~\cite{pinedo}. Eq.~\eqref{eq:15} checks one
family of paths through the stages and chunks; other paths can give a larger bound. With equal costs it gives
back the $C+S-1$ slots of Eq.~\eqref{eq:14}.

\begin{example}
For the traced request, the largest of these selected paths goes through GPU~1: 0.35~s for chunk~1 to
arrive, 15.07~s for GPU~1 to process all eight chunks, and 15.86~s for chunk~8 to pass through GPUs 2 to 7.
The sum is 31.3~s, close to the measured 31.6~s prefill window. The stage intervals sum to 98.4~s, so
$98.4/31.3=3.15$\x\ compares the selected-path bound with executing those same intervals serially. It is a
calculation from this trace, not a measured serial speedup or proof that the implementation is optimal.
\end{example}

The trace shows why equal-cost reasoning is too optimistic for this layout (Figure~\ref{fig:18}). Changing
the layer assignment or chunk sizes could change the stage costs. Twelve full-attention layers cannot be
divided equally as whole layers over eight GPUs, although the other layers also matter for balance. Tensor
parallelism offers another route: several GPUs can work on the same chunk together.

\figw{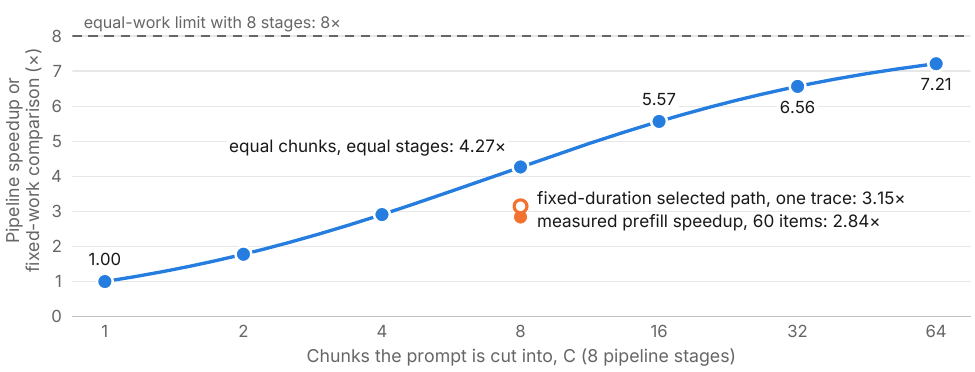}{\textbf{What a pipeline could and did deliver.} The curve is Eq.~\eqref{eq:14} for eight GPUs.
At eight chunks the equal-cost model gives 4.27\x. The selected path gives a 3.15\x\ fixed-duration
comparison for one trace (Eq.~\ref{eq:15}); 2.84\x\ is the separately measured prefill speedup over 60
items.}{18}

The same imbalance appears in the stage intervals. They occupy about 43\% of prefill time on GPUs with two
attention layers and about 27\% on the one-layer group (Figures~\ref{fig:19} and~\ref{fig:20}). Shorter
stages leave more time waiting for work from their neighbours.

\figw{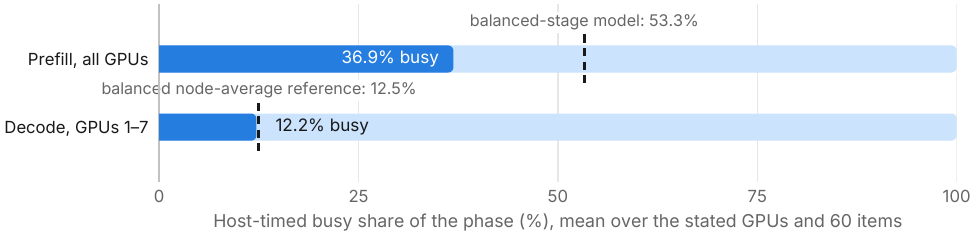}{\textbf{Share of time inside a pipeline stage,} using host-timed phase intervals. Mean over 60
items at 128K, beside the equal-cost reference of Eq.~\eqref{eq:14}.}{19}

\figw{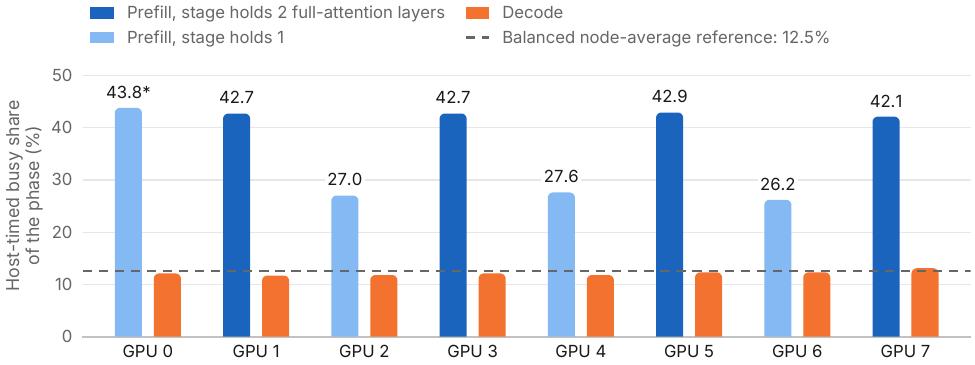}{\textbf{Host-timed stage intervals as a share of each phase.} In prefill, GPUs with two
full-attention layers have longer intervals. Decode is close to an equal share across GPUs; the 1/8 reference
is a node average (Eq.~\ref{eq:12}), not an individual-GPU ceiling. The asterisk marks a stall of GPU~0 on the
last chunk, seen on 10 of 60 items.}{20}

\subsection{One decode sequence cannot overlap pipeline stages}

A pipeline gains by working on several chunks at once. In decode there is only one new token at a time, so
there is nothing to overlap. The token still has to visit the eight GPUs in order (Figure~\ref{fig:21}). Each
GPU works for about 17~ms and then waits for the other seven. Eight visits make one token every 139~ms, giving
an average stage-time share of about $17/139=12.2\%$. Decode was 1.07\x\ faster than on the baseline: a modest
gain, without concurrent stage work on this sequence. Several independent sequences allow the pipeline stages
to overlap; we use this in Step~8.

\figw{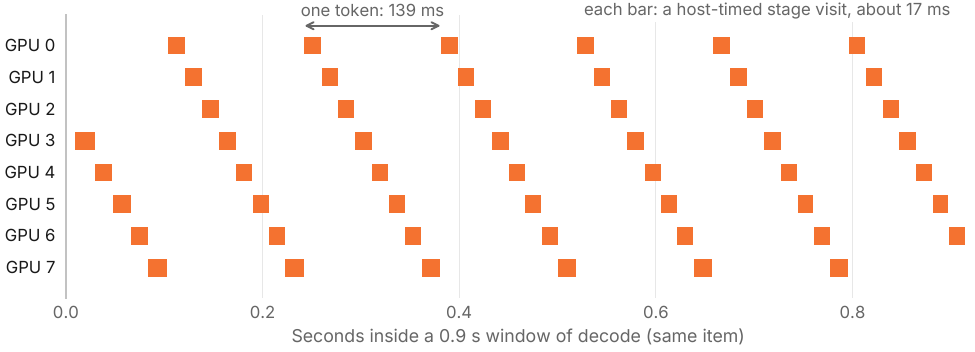}{\textbf{Decode on the pipeline: one GPU after another.} A window of 0.9~s from the request of
Figure~\ref{fig:16}.}{21}

\subsection{A warning about the utilization reading}

While we tuned the pipeline we watched \texttt{nvidia-smi}, the standard tool that reports GPU utilization.
It showed 91\% on the pipeline, up from 5.5\% on the baseline. The kernel profile tells a different story
(Figure~\ref{fig:22}). Summed compute-kernel duration was similar: 12.3 against 12.2 GPU-seconds. But 96.8\%
of summed kernel duration was in send and receive kernels of NCCL, NVIDIA's library for communication between
GPUs. These kernels can stay resident while waiting for a neighbouring GPU. A high utilization reading
therefore does not establish that useful computation increased.

\figw{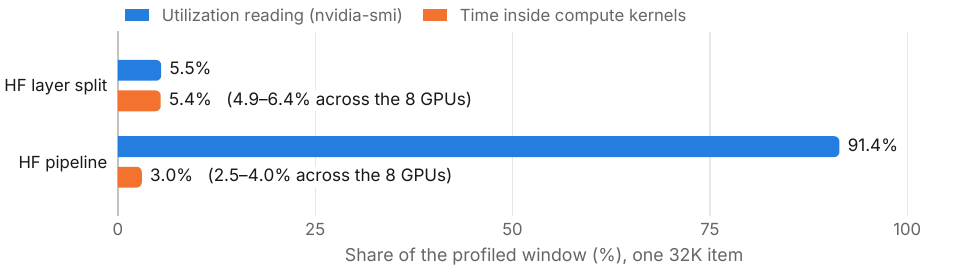}{\textbf{Utilization reading against time spent computing,} for one profiled 32K item. On the
pipeline the reading is 91.4\%; summed compute-kernel duration divided by the wall window and eight GPUs gives
a 3.0\% node-average compute share. The two quantities have different meanings.}{22}

\subsection{Tensor parallelism}

The pipeline reduced matched execution time by 2.37\x\ and kept the exact output. To let GPUs share work
within a layer, we moved to vLLM with tensor parallelism over all eight GPUs. This is \cfg{TP8-2K}. On 20
paired timing items it was 9.77\x\ [9.55, 9.78] faster than the baseline; reported median request times were
11.05~s and 105.9~s. This comparison changes the engine, its kernels and the split at once. The 9.77\x\ is
the gain of the whole system, rather than an isolated tensor-parallelism effect.

\paragraph{Accuracy check.}
The pipeline produced exactly the same output tokens as the baseline on 60 of 60 items. \cfg{TP8-2K} produced
different tokens, which is expected from a different engine. Its mean score on 60 items was the same as the
baseline's, and no item changed between correct and wrong.

\begin{card}{Ablation A: how the model is split across the GPUs}
\begin{cardrows}
Question & Can the eight GPUs work on one request at the same time? \\
We changed & The split: layer split (\cfg{HF layer split}); the same layers as a pipeline of 8 stages over 8
prompt chunks (\cfg{HF pipeline}); tensor parallelism over all 8 GPUs (\cfg{TP8-2K}, vLLM). \\
Kept fixed & Model, BF16 weights, 8 GPUs, one request at a time, 128K prompts. The change to vLLM also
changes the engine and its kernels. \\
Expected & Layer split: node-average compute share at most 1/8 (Eq.~\ref{eq:12}). Pipeline: 4.27\x\ in the
equal-cost model (Eq.~\ref{eq:14}). Tensor parallelism lets GPUs share a layer's work, with communication
between them. \\
Measured & Pipeline: 2.37\x\ [2.29, 2.44] on execution time and 2.22\x\ [2.16, 2.29] on the full time per
item (ratios of total times, 60 items). \cfg{TP8-2K}: 9.77\x\ [9.55, 9.78] (20 items, paired). \\
Accuracy & Pipeline: identical output tokens on 60 of 60 items. \cfg{TP8-2K}: same mean score on 60 items, no
item changed correctness. \\
Decision & \cfg{TP8-2K} becomes the reference. The pipeline remains an option when matching the Hugging Face
runner is a priority. \\
\end{cardrows}
\end{card}

\begin{takeaway}{Step 3, answer.}
With the tensor-parallel engine, a 128K request goes from 105.9~s to 11.05~s. The pipeline gives a smaller
2.37\x\ gain in matched execution time and keeps the exact output. Its trace shows how uneven stages restrict
overlap on a single long prompt. \textbf{Next.} \cfg{TP8-2K} is fast with its default settings. Before tuning
it, we check which of these defaults the speed depends on (Step~4).
\end{takeaway}

\section{Step 4: Which engine settings matter?}
\label{sec:engine}
\stepbar{4}

\cfg{TP8-2K} answers a 128K request in 11.05~s: 10.60~s until the first token, with a reported time per
output token of 9.9~ms. vLLM reaches this with several settings that are on by default. This step asks which
of them the speed depends on for this workload, and where the remaining time is. We changed four settings,
one at a time:
\begin{itemize}
\item \textbf{CUDA graphs} (on by default). The engine records a supported sequence of GPU operations and
later replays it with one graph launch. We turned this off.
\item \textbf{Attention kernel.} The default is FlashAttention~\cite{flashattention}. We replaced it with the
engine's other implementation, which is written in Triton, a language for GPU kernels.
\item \textbf{\texttt{torch.compile}} (on by default). The PyTorch compiler for model code. We turned it off.
\item \textbf{MoE kernel tuning.} The kernel that multiplies by the expert weights has tile sizes that can be
tuned for a GPU type. We tried a set tuned for the A100.
\end{itemize}

\subsection{Why kernel launches can dominate a decode step}

Step~2 found substantial gaps between kernels on the baseline. Host submission is one possible source: decode
uses many small kernels, each of which needs to be launched. If a step has $n_k$ kernels and an average
exposed launch cost $t_\ell$,
\begin{equation}
t_{\text{step}} \;\approx\; t_{\text{compute}} + n_k\,t_\ell .
\label{eq:16}
\end{equation}
Here $t_\ell$ means launch time that does not overlap useful GPU work. The model illustrates a possible cost;
it does not identify that cost from the gaps alone. CPU submission can become a bottleneck for many short
kernels~\cite{pygraph,pytorch_cudagraphs}. CUDA graphs reduce repeated submission by replaying the recorded
sequence with one launch (Figure~\ref{fig:23}).

\figw{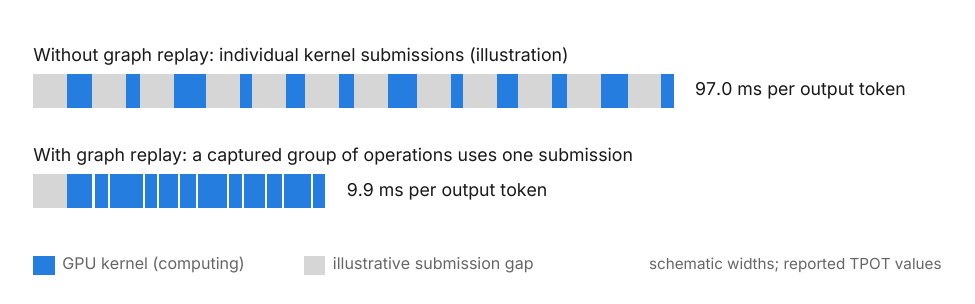}{\textbf{How CUDA graphs can reduce submission gaps} (Eq.~\ref{eq:16}). The kernel sequence and
gaps are illustrative; a recorded sequence can be replayed with one graph launch. The two reported token-time
measurements come from the on/off experiment.}{23}

\begin{example}
With CUDA graphs off, reported time per output token rose from 9.9 to 97.0~ms, an increase of about 87~ms.
Time to first token stayed close: 10.45~s against 10.60~s. The contrast shows where graph replay matters in
this workload. The 27~$\mu$s gap average from the separate Hugging Face profile is not a measured launch
cost, so it cannot tell us how many launches caused this change.
\end{example}

\subsection{What we measured}

Two of the four settings matter, and they act on different phases (Figures~\ref{fig:24} and~\ref{fig:25}).
\begin{itemize}
\item \textbf{CUDA graphs off:} time to first token stayed close (10.45~s against 10.60~s), but reported time
per output token increased 9.8\x\ (97.0~ms against 9.9~ms). The request took 1.349\x\ the time.
\item \textbf{Triton attention:} both phases were slower. The first token came after 16.6~s instead of
10.6~s, and reported time per output token rose to 18.6~ms from 9.9~ms. The request took 1.575\x\ the time.
\item \textbf{\texttt{torch.compile} off:} no clear timing effect (1.004\x\ [0.996, 1.010]).
\item \textbf{Tuned MoE kernel:} a 4.1\% reduction in the timing point estimate (0.959\x), but the interval
reaches 1.002 and the reduction is below our 5\% threshold. We did not keep it.
\end{itemize}

\paragraph{Accuracy check.}
None of the four changes turned a correct answer into a wrong one on the 180-item screen. We checked even
though the weights stay the same: changing kernels or execution can still change floating-point results.

\figw{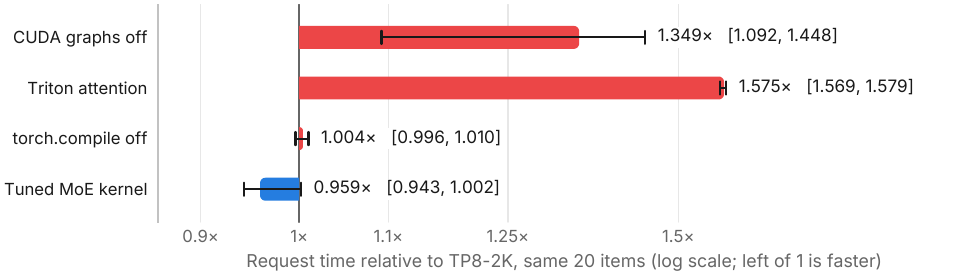}{\textbf{Four engine settings, each against \cfg{TP8-2K}} on the same 20 items. Bars are paired
time ratios (Eq.~\ref{eq:4}) with 95\% intervals. Above 1 is slower.}{24}

\figw{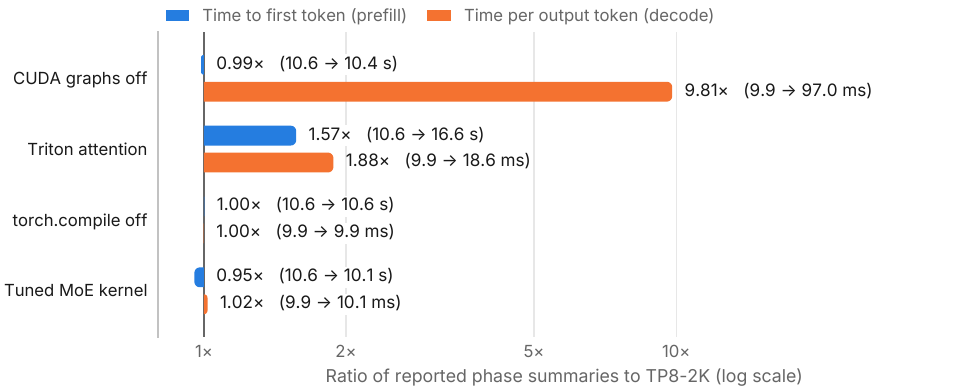}{\textbf{Which phase each setting acts on.} Time to first token and time per output token, each
as a ratio to \cfg{TP8-2K}, with the absolute change in brackets.}{25}

\begin{card}{Ablation B: engine settings}
\begin{cardrows}
Question & Which default settings of the engine does the speed depend on? \\
We changed & One setting at a time: CUDA graphs off; attention kernel from FlashAttention to Triton;
\texttt{torch.compile} off; MoE kernel tile sizes tuned for the A100. \\
Kept fixed & vLLM, tensor parallelism over 8 GPUs, BF16, 2K chunks, the same 20 timing items and 180 accuracy
items. \\
Expected & Decode uses many small kernels, so reducing exposed launch costs could help (Eq.~\ref{eq:16}).
Changing the attention kernel could affect both prefill and decode. \\
Measured & CUDA graphs off: 1.349\x\ [1.092, 1.448]. Triton attention: 1.575\x\ [1.569, 1.579].
\texttt{torch.compile} off: 1.004\x\ [0.996, 1.010]. Tuned MoE kernel: 0.959\x\ [0.943, 1.002]. \\
Accuracy & No \rtw\ change in any of the four (180 items each). \\
Decision & Keep the defaults. Do not adopt the tuned MoE kernel. \\
\end{cardrows}
\end{card}

\begin{takeaway}{Step 4, answer.}
We keep CUDA graphs and FlashAttention: disabling the former mainly hurts decode, and replacing the latter
slows both phases. The other two changes do not meet our timing selection rule. \textbf{Next.} Of the
11.05~s, 10.60~s pass before the first token. We now test a setting that directly changes how this prompt is
processed: the prefill chunk size (Step~5).
\end{takeaway}

\section{Step 5: Choose the prefill chunk size}
\label{sec:chunk}
\stepbar{5}

The first token now arrives after 10.60 of the 11.05~s. The engine does not read a long prompt in one piece.
It reads up to $c$ tokens per step, then the next chunk, and so on. This is called \emph{chunked
prefill}~\cite{sarathi}, and $c$ is the chunk size. The default in our setup was 2,048 tokens.

Small chunks have a purpose: they let a server interleave a long prefill with work on other
requests~\cite{sarathi}. Here we serve one long prompt at a time, so we test whether fewer, larger chunks
finish that prompt sooner. The first question is what work may be repeated for each chunk.

\subsection{What one chunk costs}

\paragraph{Weight reads are one possible repeated cost.}
A token uses 8 of the 256 experts in each MoE layer. Under uniform routing, a chunk of 2,048 tokens would send
an average of $2{,}048\times 8/256=64$ tokens to each expert. This makes broad expert coverage plausible, but
we did not measure which experts each chunk used or how often their weights were read.

For scale, suppose a chunk reads a checkpoint-sized weight volume $W_{\text{stream}}$ once, evenly spread over
$G$ GPUs. At their full memory bandwidth $B$, the corresponding read time is
\begin{equation}
t_{\text{stream}} \;\approx\; \frac{W_{\text{stream}}}{G\,B}
\;=\; \frac{250.2\times10^{9}\ \text{bytes}}{8\times1.555\times10^{12}\ \text{bytes/s}}
\;\approx\; 20~\text{ms per chunk}.
\label{eq:17}
\end{equation}
This calculation gives a scale for the assumed traffic. It is not a measured part of TTFT, and memory reads
can overlap arithmetic.

\begin{example}
A 128K prompt in chunks of 2K is 64 chunks. Under the full-weight-read assumption, that is
$64\times20~\text{ms}=1.3$~s of read-equivalent time. In chunks of 16K it is 8 chunks and 0.16~s. This
illustrates why repeated reads could matter; it does not measure how much of the observed gain they cause.
\end{example}

\paragraph{A weight-only roofline estimate.}
The roofline model~\cite{roofline} gives a second view of the same tradeoff, and Yuan et al.\ apply it to
language models~\cite{yuan2024}. A GPU has a peak arithmetic rate $P$ (operations per second) and a memory
bandwidth $B$ (bytes per second). A piece of work has an \emph{arithmetic intensity} $I$: the number of
operations it does per byte it reads. The model says that the work runs at a rate of at most
$\min(P,\,B\cdot I)$. Below $I^{*}=P/B$ the memory ceiling is lower; above it the arithmetic ceiling is lower.
Actual performance can fall below both.

For a chunk of $c$ tokens, approximate the weight-multiplication work as $2\,\Nact\,c$ operations and assume
one read of $2\,\Ntot$ bytes of BF16 weights. Here $\Ntot$ is the total and $\Nact$ the active parameter
count. This weight-only estimate gives
\begin{equation}
I(c) \;\approx\; c\,\frac{\Nact}{\Ntot},
\qquad
I^{*} \;=\; \frac{P}{B},
\qquad
c^{*} \;=\; I^{*}\,\frac{\Ntot}{\Nact} .
\label{eq:18}
\end{equation}
Here $c^{*}$ is the crossover of the two ceilings in this model. Attention, activations, cache traffic, expert
imbalance and communication are outside the estimate.

\begin{example}
For the A100, $I^{*}=312/1.555=201$ operations per byte. In a dense model all parameters are active, so
$\Nact/\Ntot=1$ and the weight-only crossover is about 201 tokens. In this MoE model
$\Nact/\Ntot=10/122=0.082$, so $c^{*}=201/0.082\approx 2{,}450$ tokens. The default chunk of 2,048 tokens has
$I=168$, below that ridge (Figure~\ref{fig:26}). This is a reason to test larger chunks, not a diagnosis that
the complete prefill is limited by weight reads.
\end{example}

\figw{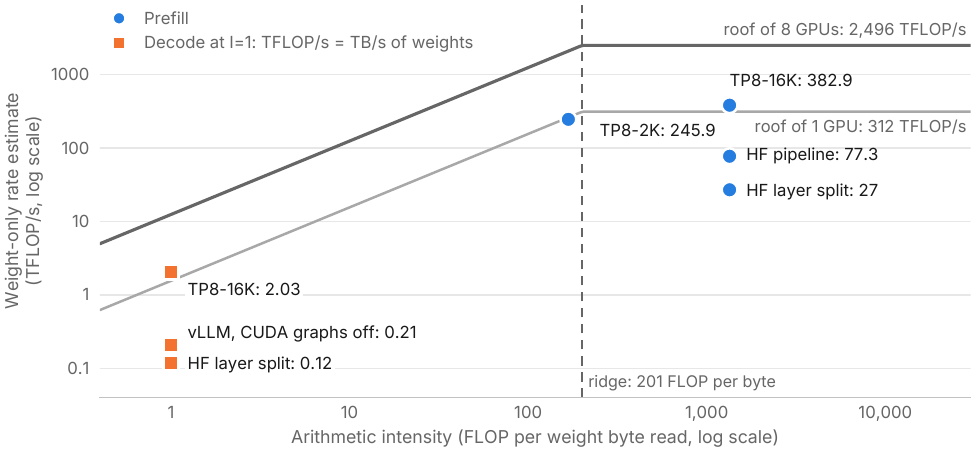}{\textbf{A weight-only roofline estimate for one A100 and for eight.} The 2K chunk lies left of
the model's ridge. Points use estimated weight work divided by elapsed time; their distance from the roof is
not a hardware-utilization measurement. Attention, cache traffic and communication are omitted from the work
estimate.}{26}

\paragraph{A model with two numbers.}
These calculations suggest a hypothesis: doing fewer chunks could reduce repeated work. We summarize the
timing sweep with a simple curve in the number of chunks, $T/c$:
\begin{equation}
\mathrm{TTFT}(c) \;\approx\; t_{\infty} \;+\; o\cdot\frac{T}{c} ,
\label{eq:19}
\end{equation}
where $T$ is the prompt length, $t_{\infty}$ is a fitted intercept, and $o$ is a fitted time per chunk. They
describe the four timing points below; they do not separate physical components of execution.
Figure~\ref{fig:27} shows the idea.

\subsection{What we measured}

Time to first token fell from 10.60~s with 2K chunks to 8.30~s, 7.10~s and 6.78~s with 4K, 8K and 16K chunks
(Figure~\ref{fig:28}). A least-squares fit of Eq.~\eqref{eq:19} to these four points gives
$t_{\infty}=6.10$~s and $o=70$~ms per chunk, with a largest residual of about 0.13~s.

\figw{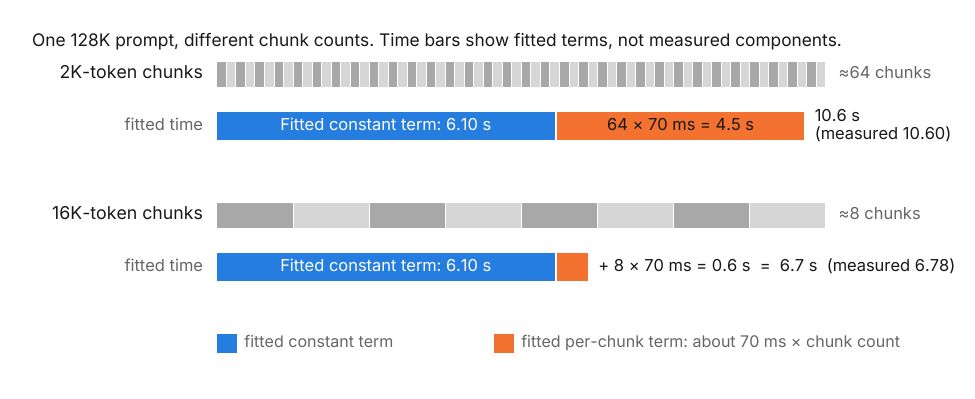}{\textbf{A two-number description of the chunk sweep} (Eq.~\ref{eq:19}). The fitted intercept is
shared by the four points, and the fitted per-chunk term is counted 64 times at 2K and 8 times at 16K. These
are fitted terms, not measured weight-read or compute components.}{27}

\begin{example}
The fitted curve starts at 6.1~s. With 2K chunks, its per-chunk term adds $64\times70~\text{ms}=4.5$~s,
giving about 10.6~s (measured 10.60~s). With 16K chunks, it adds 0.6~s, giving about 6.7~s (measured 6.78~s).
The fit captures the falling time without telling us how much came from weight reads, scheduling or changes in
kernel efficiency.
\end{example}

The fit is a point estimate from four medians. We use it to summarize this sweep and illustrate its
diminishing returns.

\figw{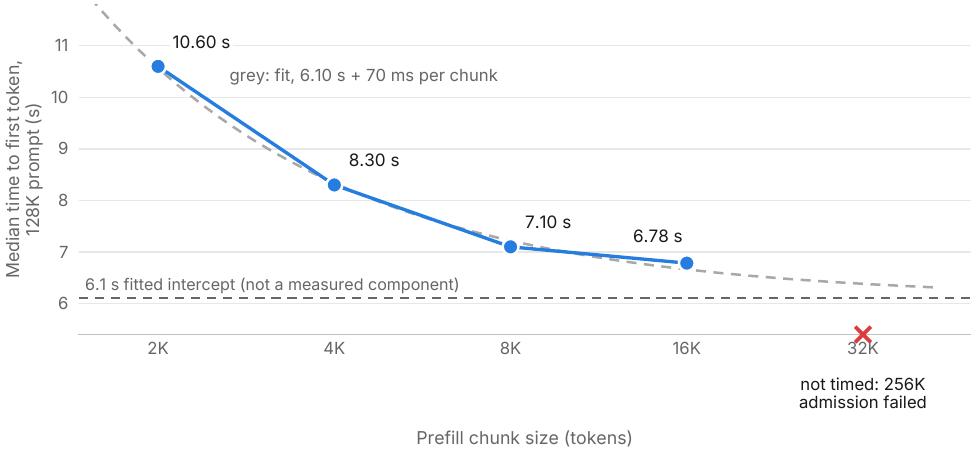}{\textbf{Time to first token against chunk size,} 128K prompts. The grey curve is
Eq.~\eqref{eq:19} fitted to the four measured points. The 32K setting failed the 256K prompt requirement and
was not timed; its status is shown separately from the timing curve.}{28}

\paragraph{Where to stop.}
A larger chunk needs more working memory per step, the part $A_g$ of Eq.~\eqref{eq:7}. With 32K chunks the
engine could not admit a 256K prompt. We therefore stopped at 16K to keep the longest required input. For
context, the fitted curve predicts about 6.4~s at 32K, around 0.4~s below the 6.78~s measured at 16K. That is
an extrapolation, not a measured gain or an upper bound on what 32K chunks could save.

\paragraph{Result.}
With 16K chunks the request takes 0.655\x\ [0.648, 0.659] the time it took with 2K chunks, a cut of 34.5\%.
This is the tuned configuration, \cfg{TP8-16K}: 7.23~s per request, 14.89\x\ [14.81, 14.92] faster than the
baseline.

\paragraph{Accuracy check.}
Changing the chunk size leaves the weights unchanged but can change floating-point results, so we checked the
answers. No correct answer became wrong on the 180-item screen, the 360-item check, or the full 1,008-item
set. On the 1,008 items, three wrong answers became correct (958 fully correct against 955 for
\cfg{TP8-2K}). The mean score changed by $+0.30$ percentage points [0.00, 0.69]. The result supports the
choice on this set; it does not establish a general accuracy benefit from larger chunks.

\paragraph{A consequence for comparing engines.}
We also ran a second engine, SGLang~\cite{sglang}, with its default chunk of 4K tokens. It took 1.183\x\
[1.179, 1.189] the time of \cfg{TP8-16K}: 8.59~s against 7.23~s. This does not rank the two engines. vLLM
with a 4K chunk took 8.68~s in our separate chunk sweep, within about 1\% of SGLang. That similarity motivates
a comparison with chunk size held fixed; it does not prove how much of the original gap came from the engine
and how much from chunking.

\begin{card}{Ablation C: prefill chunk size}
\begin{cardrows}
Question & How many prompt tokens should the engine read per step? \\
We changed & The chunk size: 2K, 4K, 8K, 16K tokens. 32K was tried. \\
Kept fixed & vLLM, tensor parallelism over 8 GPUs, BF16, kernels, items. \\
Expected & Fewer chunks may reduce repeated weight reads and scheduling work
(Eqs.~\ref{eq:17}--\ref{eq:19}), but larger chunks need more working memory. The sweep tests whether that
tradeoff helps this workload. \\
Measured & Time to first token: 10.60, 8.30, 7.10, 6.78~s. Request time at 16K: 0.655\x\ [0.648, 0.659], and
0.654\x\ [0.646, 0.658] in a second 20-item timing run. The full accuracy check used 1,008 items. With 32K
chunks a 256K prompt did not fit. \\
Accuracy & No \rtw\ change on 180, 360 and 1,008 items. Three \wtr\ on 1,008 items. \\
Decision & 16K chunks. This is \cfg{TP8-16K}. \\
\end{cardrows}
\end{card}

\begin{takeaway}{Step 5, answer.}
With 16K chunks a 128K request takes 7.23~s instead of 11.05~s, and no correct answer was lost on 1,008
items. Memory sets the upper end: with 32K chunks the longest prompt no longer fits.
\textbf{Next.} All changes so far left the weights as they are. The usual advice for a model that is too
large is to store it with fewer bits. We test whether this helps further (Step~6).
\end{takeaway}

\section{Step 6: Does lower precision help?}
\label{sec:precision}
\stepbar{6}

The execution changes above kept the weights in BF16. Quantization changes how those weights are stored,
using fewer bits per value. Since BF16 already fits on our eight GPUs, we ask whether lower precision reduces
request time or leaves more room for cache. It can also make a smaller GPU allocation possible
(Table~\ref{tab:6}), but that configuration still has to meet the quality requirement.

We compared five memory settings, including cache offload as an alternative to lower precision:
\begin{itemize}
\item \textbf{Int4 weights (GPTQ).} 4-bit integer weights made with GPTQ~\cite{gptq}, a method that quantizes
a model layer by layer and corrects the rounding error as it goes.
\item \textbf{FP8 weights, text layers.} 8-bit floating-point weights for the text layers of the model, on
eight GPUs.
\item \textbf{FP8 weights, 2\x TP4.} With 8-bit weights the model fits on four GPUs, so the node can hold two
replicas, each with tensor parallelism over four GPUs. We ran this with 128K prompts.
\item \textbf{FP8 KV cache.} The KV cache is stored with 8 bits instead of 16.
\item \textbf{KV offload to CPU.} The KV cache may move to the main memory of the server when GPU memory is
full.
\end{itemize}
A sixth setting, FP8 for all weights including the vision part of the model, failed when the engine started
and gave no result.

\subsection{What to expect}

\paragraph{The ideal weight saving.}
If all weights change from 16 bits to $b$ bits and remain evenly split over $G$ GPUs, Eq.~\eqref{eq:8} gives
the ideal saving
\begin{equation}
\Delta M_g^{\text{ideal}} \;=\; \frac{W_{16}}{G}\Bigl(1-\frac{b}{16}\Bigr)\ \text{on each GPU},
\label{eq:20}
\end{equation}
where $W_{16}$ is the size of the 16-bit weights. Quantization metadata, weights kept at higher precision, and
runtime buffers reduce the saving available to the rest of the workload.

\begin{example}
Using the 233~GiB checkpoint, $W_{16}/G=29.1$~GiB on eight GPUs. The ideal saving is
$29.1\times(1-8/16)=14.6$~GiB per GPU at 8 bits and $29.1\times(1-4/16)=21.8$~GiB at 4 bits. These are
weight-payload calculations, not measured reductions in peak memory.
\end{example}

\paragraph{Speed may not.}
Fewer stored bytes can reduce memory traffic, but conversion, kernels, and communication also take time. The
A100 has no native FP8 arithmetic. vLLM supports an Ampere path that stores FP8 weights and uses 16-bit
arithmetic~\cite{vllm_fp8}. Such a path can still benefit from reading fewer bytes; whether it is faster
depends on the complete implementation and workload. The timing comparison tests that balance.

\subsection{Speed: one small gain}

Int4 weights were the only setting that reduced time against its reference: 0.905\x\ [0.899, 0.909] the time
of \cfg{TP8-2K}, a reduction of 9.5\% (Figure~\ref{fig:29}). The BF16 chunk-size change reduced time by
34.5\% against the same reference. The Int4 run used 2K chunks and took 9.79~s per request. We have no Int4
run with 16K chunks, so we cannot say what the two levers give together.

The other four settings were not faster:
\begin{itemize}
\item \textbf{FP8 weights, text layers:} 8.3\% slower (1.083\x). This measures the complete FP8 execution
path, not the cost of conversion alone.
\item \textbf{FP8 weights, 2\x TP4:} 2.744\x\ the time of \cfg{TP8-16K}, or 19.87~s per request. This is a
combined change in precision, GPUs per replica, and replica count. The 19.87~s median comes from two four-GPU
replicas sharing one eight-GPU node.
\item \textbf{FP8 KV cache:} 35.5\% slower (1.355\x). This run also used the Triton attention kernel, so it
does not isolate the cache format. The separate Triton comparison in Step~4 cannot be divided out to recover
a cache-only effect.
\item \textbf{KV offload to CPU:} a small increase, 1.004\x\ [1.004, 1.006]. This single-request run did not
test sustained memory pressure, so it does not establish how offload would perform with a full cache.
\end{itemize}

\figw{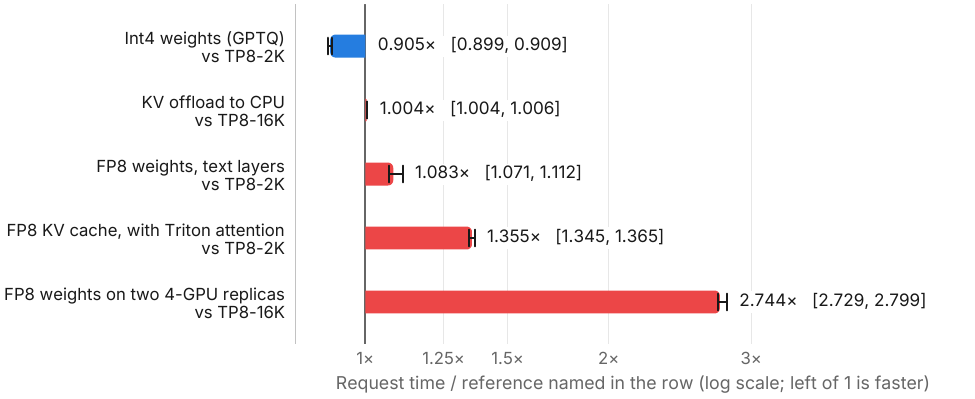}{\textbf{Precision settings: request time against each setting's own reference,} with 95\% intervals. Below 1 is faster. Two rows also change a second setting, as marked.}{29}

\subsection{Memory: more cache capacity}

The reported cache capacity grows to 824,180 tokens with an FP8 cache and 2,168,748 with Int4 weights, about
2.4\x\ and 6.4\x\ the \cfg{TP8-16K} capacity (Figure~\ref{fig:10}). A capacity reading with FP8 weights gives
1,581,320 tokens; it is reported on its own and is not paired with the FP8 timing rows above.

Extra pool capacity can help hold more live sequences. It is not a measured increase in serving throughput,
nor a maximum sequence length: each request still needs space for its prompt and output and must satisfy the
engine's admission limit. Loaded-server performance was not tested here.

\subsection{Accuracy: the totals stayed, the answers changed}

We now apply the four checks of Section~\ref{sec:measure_acc}. Int4 provides the clearest example of why all
four are needed: its mean-score interval includes zero and its fully correct count is unchanged, yet
individual answers and one task category regress.

\paragraph{Check 1, mean score: the interval includes zero.}
For every setting, the 95\% interval of the change in mean score includes zero (Figure~\ref{fig:30}). Int4
has the largest decrease, $-0.58$ points [$-1.60$, $+0.25$]. This screen does not establish a mean-score
difference; it also does not establish equivalent answers.

\figw{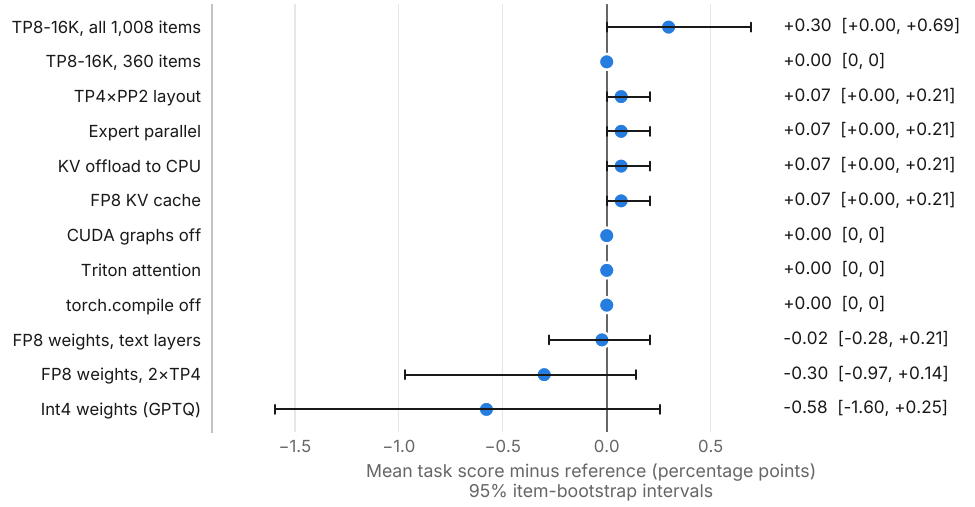}{\textbf{Change in mean score against the reference,} same items. Every interval includes zero.
Rows with [0, 0] had no item change its score.}{30}

\paragraph{Check 2, fully correct items: Int4 keeps the same count.}
With Int4 weights, 340 of 360 items are fully correct. The reference also has 340.

\paragraph{Check 3, flips: answers changed in both directions.}
The equal count hides changes that cancel (Figure~\ref{fig:31}). By Eq.~\eqref{eq:5}, the change in correct
items for Int4 is $3-3=0$, with 6 flips. Three answers that were correct are now wrong, and on three other
items the opposite happened. Dutta et al.\ report the same effect on a larger scale: compressed models with
the same accuracy and many changed answers~\cite{dutta2024}.

\figw{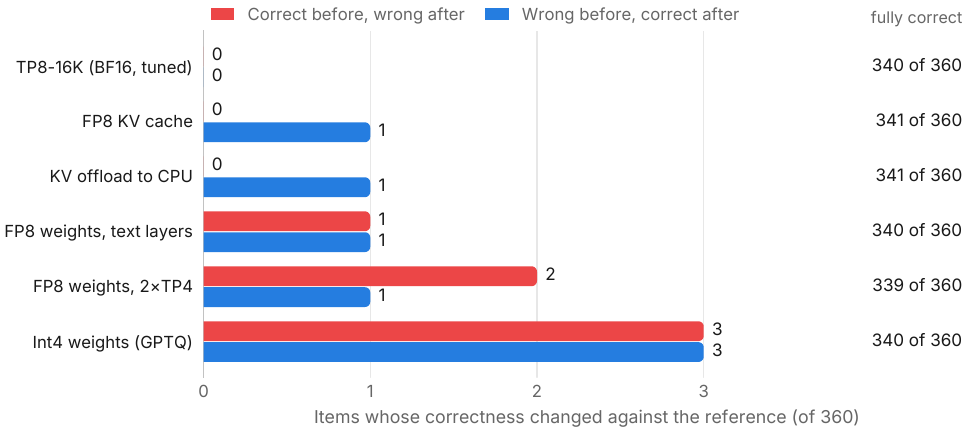}{\textbf{Answers that changed, of 360 items.} Red: correct before, wrong after. Blue: wrong
before, correct after. The right column is the count of fully correct items. Int4 loses three and gains three,
so its count equals the reference's 340.}{31}

\paragraph{Check 4, category ratio: the loss is in one category.}
The category scores locate a loss that the overall count hides (Figure~\ref{fig:32}). With Int4 weights, the
question-answering score is 0.953 of the reference, a drop of 4.7\% in that category. With FP8 weights on two
four-GPU replicas it is 0.984. Both are below the 0.99 of our acceptance rule (Eq.~\ref{eq:6}), so both fail.
The 4.7\% loss is relative to the reference's QA score, not an absolute percentage-point change. FP8 weights
on the text layers pass the quality check with 0.996 and one lost answer, but do not pass the
latency-improvement screen.

\figw{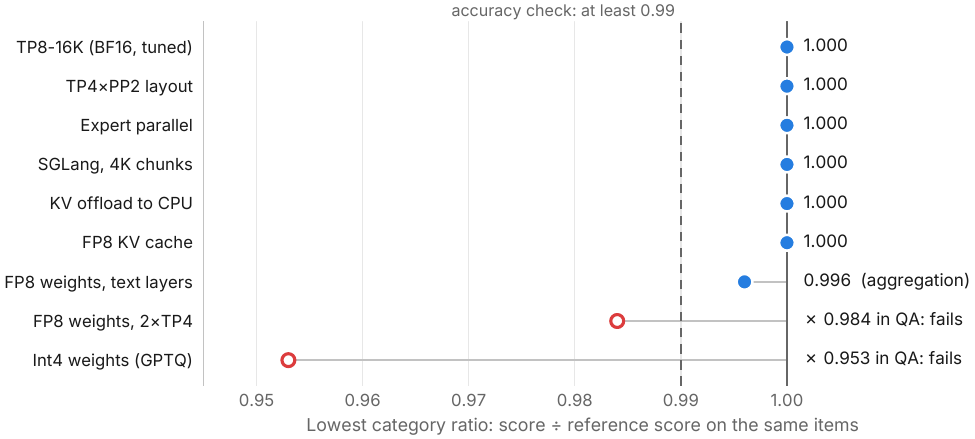}{\textbf{Lowest category ratio against each configuration's own reference.} The displayed
BF16-weight configurations have a reported minimum of 1.000. Two of the three settings with lower-precision
weights fall below the 0.99 line. The screens contain 180 or 360 items.}{32}

\begin{example}[---applying the decision rule]
Int4 meets the latency screen: its time ratio is 0.905 and the interval [0.899, 0.909] is below 1. Its
harmful-flip rate is $3/360=0.83\%$, below the study's 2\% limit. But its QA ratio is $0.953<0.99$, so it
fails the quality requirement. The three checks give one decision: do not select this Int4 configuration for
the stated quality-constrained objective, despite its lower request time.
\end{example}

\subsection{What a lost answer looks like, and why the mean hides it}

Two recorded items show what those scoring regressions look like. Here, ``wrong'' means rejected by the
benchmark's string-matching rule.

\begin{notebox}[breakable]{Two lost answers (model outputs as recorded)}
\small
\begin{minipage}{\linewidth}
\textbf{Question answering, prompt of 128,579 tokens.} Accepted answers: ``north'' or ``the north''.
\begin{center}
\renewcommand{\arraystretch}{1.15}
\begin{tabular}{@{}p{8.4cm}p{4.4cm}l@{}}
\toprule
Configuration & Output & Scored \\
\midrule
\cfg{TP8-2K}, \cfg{TP8-16K} and 11 other runs with 16-bit weights & \texttt{the north of France} & correct \\
Triton attention & \texttt{north of France} & correct \\
FP8 weights, text layers & \texttt{the north of France} & correct \\
\textbf{Int4 weights} & \texttt{\textbf{Normandy}} & \textbf{wrong} \\
\textbf{FP8 weights, 2\x TP4} & \texttt{\textbf{Normandy}} & \textbf{wrong} \\
\bottomrule
\end{tabular}
\end{center}
The two low-precision runs return \texttt{Normandy}, which contains neither accepted string.
\end{minipage}

\medskip
\begin{minipage}{\linewidth}
\textbf{Most frequent words (aggregation), prompt of 126,409 tokens.} Expected: \texttt{pwiwnj},
\texttt{zlzvqy}, \texttt{bsqcrx}.
\begin{center}
\renewcommand{\arraystretch}{1.15}
\begin{tabular}{@{}p{5.0cm}p{7.8cm}l@{}}
\toprule
Configuration & Output (start) & Scored \\
\midrule
\cfg{TP8-2K}, \cfg{TP8-16K}, Int4 weights & \texttt{1.\ pwiwnj 2.\ zlzvqy 3.\ bsqcrx} & correct \\
\textbf{FP8 weights, text layers} & \texttt{1.\ pwiwnj (appears 1,047 times)}\newline \texttt{2.\ \textbf{zlzqy} (appears 832 times)\,\ldots} & \textbf{wrong} \\
\textbf{FP8 weights, 2\x TP4} & \texttt{1.\ pwiwnj (appears 1,048 times)}\newline \texttt{2.\ \textbf{zlzqy} (appears 732 times)\,\ldots} & \textbf{wrong} \\
\bottomrule
\end{tabular}
\end{center}
Both runs with FP8 weights drop one letter from a rare word: \texttt{zlzvqy} becomes \texttt{zlzqy}. That
required string is therefore absent from the output, even though other strings can still earn partial credit.
\end{minipage}
\end{notebox}

These items were selected because they failed across several runs. They illustrate a failure mode, not its
frequency. The full screen supplies the counts. For an application that needs exact names or identifiers, the
lesson is to inspect the strings as well as the average score. A one-character change can matter even when
gains on other items leave the total correct-answer count unchanged.

\begin{card}{Ablation D: precision of weights and cache}
\begin{cardrows}
Question & The model fits in 16 bits. Do fewer bits for the weights or the cache help? \\
We changed & Weights: BF16 to Int4 (GPTQ); to FP8 on the text layers; to FP8 on two replicas of four GPUs.
Cache: BF16 to FP8; offload to main memory. \\
Kept fixed & vLLM and the chunk size of each setting's reference. Two settings change a second thing: the
FP8 cache run uses Triton attention, and the four-GPU replicas use tensor parallelism over 4 GPUs instead of
8. \\
Reason to test & Ideal weight savings of 14.6 to 21.8~GiB per GPU (Eq.~\ref{eq:20}) can leave room for
cache. Lower traffic may help time, while conversion and kernel costs can offset it. \\
Measured & Time: Int4 0.905\x; FP8 text layers 1.083\x; FP8 cache 1.355\x; FP8 2\x TP4 2.744\x; offload
1.004\x, each against its named reference. FP8 cache and Int4 report 2.4\x\ and 6.4\x\ the cache capacity of
\cfg{TP8-16K}; loaded throughput was not tested. \\
Accuracy & Int4: 3 \rtw, 3 \wtr, QA ratio 0.953. FP8 2\x TP4: 2 and 1, QA ratio 0.984. FP8 text layers: 1
and 1, lowest ratio 0.996. FP8 cache and offload: no \rtw. \\
Decision & Retain BF16 for this eight-GPU latency objective. Lower precision remains a memory-saving
candidate when needed, subject to the same category and harmful-flip checks. \\
\end{cardrows}
\end{card}

\paragraph{Relation to published results.}
Kurtic et al.\ compare quantization across models, formats, and hardware~\cite{kurtic2025}. Their broader
study and our case answer different questions. Here, long prompts and string-based scoring expose a few
regressions that a mean alone hides. The counts describe the tested items; they do not determine the error
rate on future requests.

\begin{takeaway}{Step 6, answer.}
Int4 reduces request time against default BF16, but its QA loss rules it out for our objective. The cache
settings also show why memory savings and latency gains must be checked separately. We retain BF16 on eight
GPUs. \textbf{Next.} How does this configuration behave beyond the 128K timing workload (Step~7)?
\end{takeaway}

\section{Step 7: What changes with longer prompts?}
\label{sec:context}
\stepbar{7}

The main timing comparisons used 128K prompts. The context sweep asks whether the same configuration remains
useful through 256K. We first measure how request time grows. A separate quality experiment then asks what
happens when an attention method reads only a selected part of a longer prompt.

\subsection{Time grows faster than the prompt}

Much of the operation count grows roughly in proportion to prompt length: each token passes through the MoE
layers and the 36 linear-attention layers. The 12 full-attention layers also compare tokens with earlier
tokens, giving a quadratic term in the prompt length~\cite{vaswani2017}. This suggests a simple description
of the measured request time. Let $x=T/32{,}768$ be prompt length in units of 32K tokens:
\begin{equation}
t(T) \;\approx\; a\,x + b\,x^{2},
\qquad x=\frac{T}{32{,}768} .
\label{eq:21}
\end{equation}
The coefficients $a$ and $b$ are fitted time scales. They summarize the growth; they are not measurements of
particular operators. With positive coefficients, this model predicts a factor between 2 and 4 when the
prompt doubles, approaching 4 as the quadratic term becomes larger.

The observed trend is consistent with that form (Figure~\ref{fig:33}). On \cfg{TP8-16K}, a request takes
1.32~s at 32K, 2.90~s at 64K, 6.98~s at 128K and 19.83~s at 256K. The three doublings cost 2.20\x, 2.41\x\
and 2.84\x.

\begin{example}
A least-squares fit gives $a=1.06$~s and $b=0.177$~s. At 128K, $x=4$, so the prediction is
$1.06\times4+0.177\times16=4.2+2.8=7.1$~s, beside the measured 6.98~s. At 256K, $x=8$, it is
$8.5+11.3=19.8$~s, beside 19.83~s. The quadratic term contributes about 40\% and 57\% of these fitted totals.
Those shares describe the fitted curve, not profiled attention time.
\end{example}

The fit reproduces the four medians within 6.3\%. The sweep reports one median per length. Its 128K median,
6.98~s, is a separate measurement from the main timing run's 7.23~s.

\figw{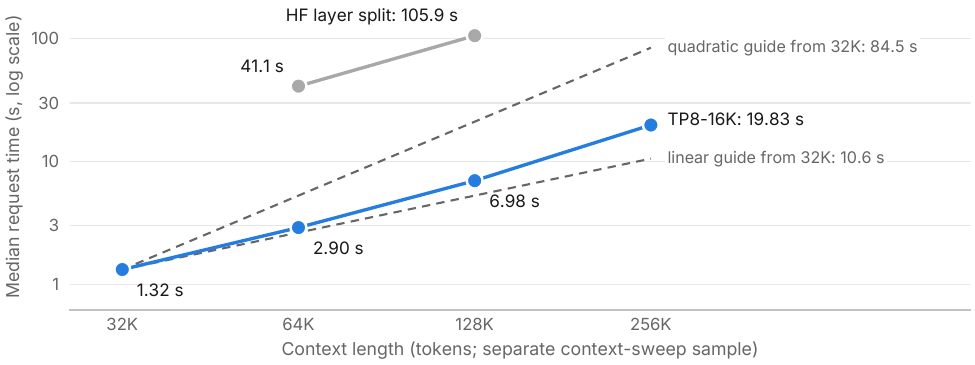}{\textbf{Request time against prompt length,} on logarithmic axes. The lower dashed line shows
linear growth and the upper one quadratic growth, anchored at the 32K measurement. The solid line connects
the four measured \cfg{TP8-16K} medians; the fitted model is described in the text. \cfg{HF layer split} was
run at two lengths.}{33}

Admission remains a separate check. The 256K workload ran with 16K chunks, while the 32K-chunk attempt in
Step~5 did not admit it. The illustrative memory allocation in Figure~\ref{fig:8} helps plan that check; it
is not an additional live-memory measurement.

\subsection{A fixed attention budget becomes too small}

\paragraph{Background.}
One way to reduce cache reads during decode is \emph{sparse attention}: read keys and values for selected
tokens rather than the whole sequence. Quest~\cite{quest}, for example, groups the cache into pages of 16
tokens, estimates for each page whether it matters for the current step, and reads only the best pages. The
number of tokens that may be read is the \emph{budget} $B$. It is a setting that can be held fixed or scaled
with prompt length. Quest keeps the cache and selects which pages to read; fewer reads do not by themselves
mean a smaller resident cache.

\paragraph{Why the budget rule matters.}
A useful starting point is the share of the prompt that the budget covers:
\begin{equation}
\beta \;=\; \frac{B}{T} .
\label{eq:22}
\end{equation}
This is a definition. It shows that a fixed $B$ covers a smaller share as $T$ grows.

\begin{example}
A budget of $B=1{,}024$ tokens covers $1{,}024/32{,}768=3.1\%$ of a 32K prompt and
$1{,}024/262{,}144=0.39\%$ of a 256K prompt. It covers one eighth of the fraction at 256K.
\end{example}

\paragraph{What we measured.}
We ran Quest with two budget rules on two needle-retrieval tasks, and compared each with attention over all
tokens, also called dense attention, at the same prompt length (Figure~\ref{fig:34}). With the fixed budget of
1,024 tokens, the score fell by 1.25 points at 32K, by 7.50 at 128K, and by 22.50 at 256K [$-31.25$,
$-15.00$]. With a budget of $T/32$, which is the same 1,024 tokens at 32K, it fell by 1.25 points at 32K and
not at all at 128K and 256K. The sets contain 80, 40, and 80 items; items differ across lengths.
Appendix~\ref{app:sparse} lists the other methods and diagnostic selections.

These runs measured accuracy only. They do not establish a runtime or memory saving, or a reduction in the
quadratic prefill cost discussed above. They show that the budget rule changes the quality outcome on these
two retrieval tasks.

\figw{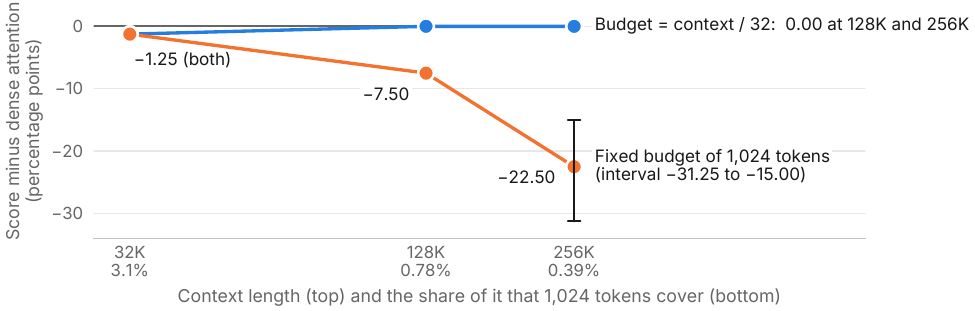}{\textbf{One sparse-attention method with two budget rules,} on two needle-retrieval tasks (80, 40 and 80 items). Scores are relative to attention over all tokens at the same length. The labels under the
axis give the share of the prompt that 1,024 tokens cover. The interval is shown for the fixed-budget 256K
point.}{34}

\begin{card}{Ablation E: prompt length and attention budget}
\begin{cardrows}
Question & What changes when the prompt grows from 32K to 256K? \\
We changed & Prompt length: 32K, 64K, 128K, 256K on \cfg{TP8-16K}. Sparse attention (Quest): a fixed budget
of 1,024 tokens, or a budget of $T/32$. \\
Kept fixed & For the sweep: configuration and kernels. For the budget test: model and task types, with
attention over all tokens as the reference at each length. Items differ across lengths. \\
Reason to test & The linear-plus-quadratic model predicts growth between 2\x\ and 4\x\ per doubling
(Eq.~\ref{eq:21}). A fixed budget covers 3.1\% of a 32K prompt and 0.39\% of a 256K prompt
(Eq.~\ref{eq:22}). \\
Measured & 1.32, 2.90, 6.98, 19.83~s; doublings of 2.20\x, 2.41\x, 2.84\x. \\
Accuracy & Fixed budget: $-1.25$, $-7.50$, $-22.50$ points at 32K, 128K, 256K. Budget of $T/32$: $-1.25$,
0.00, 0.00. \\
Decision & Budget for the measured 2.84\x\ time increase from 128K to 256K in this configuration. For the
tested retrieval tasks at 128K and 256K, the proportional Quest budget avoided the fixed-budget losses. \\
\end{cardrows}
\end{card}

\begin{takeaway}{Step 7, answer.}
The 256K request takes 19.83~s in the context sweep. In the separate retrieval check, a fixed 1,024-token
Quest budget loses 22.5 points at that length; $T/32$ loses none on the tested items.
\textbf{Next.} With single-request behavior understood, we ask how to serve more requests (Step~8).
\end{takeaway}

\section{Step 8: How can we serve more requests?}
\label{sec:scale}
\stepbar{8}

Reducing single-request latency does not settle how to serve many requests. We first test more concurrent
work and different layouts within the same eight-GPU node. We then consider a separate resource budget:
sixteen GPUs, with a second copy of the model on a second node.

\subsection{Several requests at the same time}

For a steady workload, let $n$ be the average number of requests in flight and $\bar t(n)$ their mean request
time. The mean-based relation in Eq.~\eqref{eq:3} gives
\begin{equation}
Q(n) \;=\; \frac{3600\,n}{\bar t(n)} \;>\; Q(1)
\quad\Longleftrightarrow\quad
\bar t(n) \;<\; n\,\bar t(1) .
\label{eq:23}
\end{equation}
Throughput rises only if mean latency grows by less than the concurrency factor. Overlap and shared work can
help; scheduling and memory pressure can work against them. Whether one request uses all the GPUs does not,
by itself, decide the result.

\paragraph{Long prompts: no gain.}
A 128K request spends most of its time before the first token. We tested whether processing four requests at
a time improves throughput on \cfg{TP8-2K}.

\begin{example}
At queue depth four, measured throughput was 321.0 requests per hour, against 328.8 with one request at a
time. Median latency rose from 11.05~s to 44.57~s, or 4.03\x. Together these observations show no throughput
benefit in this test. The median ratio is a descriptive comparison; it is not substituted for the means in
Eq.~\eqref{eq:23}.
\end{example}

Figure~\ref{fig:35} places this change beside the other measured operating points. Queue depth four moves to
much higher latency without increasing throughput.

\figw{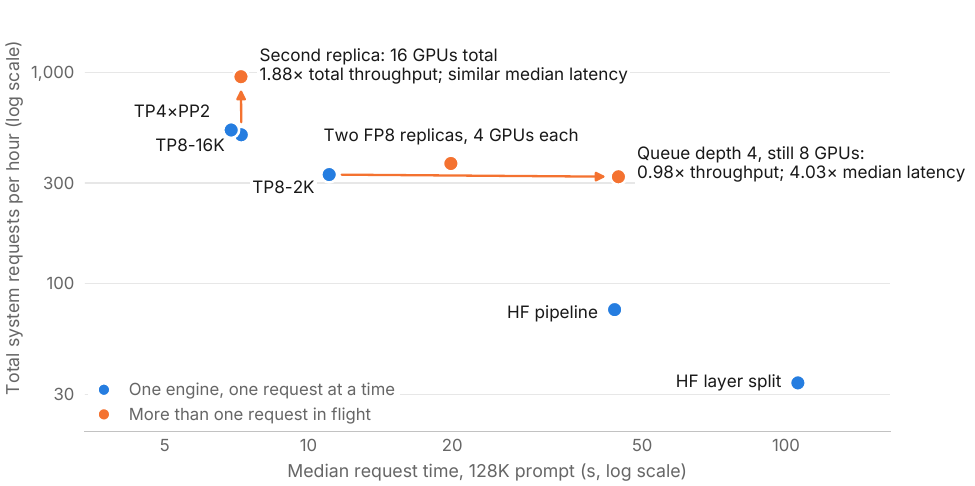}{\textbf{Reported throughput and median latency at 128K.} Each point is one operating condition,
not a load sweep. The second-node point uses sixteen GPUs; the other configurations use eight. No mean-based
concurrency curve is inferred from these medians.}{35}

\paragraph{Many short answers per prompt: a large gain.}
The operational 32K workload provides a different opportunity. Each prompt is read once and then answered 17
times, and 89\% of the time is decode. A single sequence gives the pipeline little work to overlap (Step~3).
Decoding 8 of the 17 sequences together on \cfg{HF pipeline} cut the decode step from 161~ms to 54~ms and the
decode time by 2.99\x. The output tokens were identical on 17 of 17 sequences.

The reported gain from decoding all 17 rather than 8 together was only 1.003\x. Other measurements identified
work in the host-side token loop. After each step, returning the result to GPU~0 and choosing the next token
from the 248,320-entry vocabulary took 12.7~ms. Choosing it on the last GPU took 0.011~ms and brought the
step from 31.1~ms to 19.5~ms. Second, cleaning up Python memory once per item, instead of once per finished
answer, cut the decode time from 103.0~s to 63.0~s. These tests have different scopes, so we do not multiply
their gains. On the full operational run, the pipeline with both fixes was 4.20\x\ faster than the baseline
(Appendix~\ref{app:operational}).

\subsection{Other ways to split the model across the eight GPUs}

We compared two more splits with \cfg{TP8-16K}:
\begin{itemize}
\item \textbf{TP4\x PP2.} The model is cut into two pipeline stages, and each stage uses tensor parallelism
over four GPUs.
\item \textbf{Expert parallel.} Whole experts are placed on different GPUs, and tokens are sent to the GPU
that holds their expert~\cite{deepspeedmoe}.
\end{itemize}
TP4\x PP2 took 0.950\x\ [0.942, 0.952] the time of \cfg{TP8-16K} and finished 534.5 requests per hour against
507.4. Expert parallelism took 0.985\x\ [0.972, 0.989], a 1.5\% improvement, below the study's 5\%
latency-improvement threshold. Neither layout lost a previously correct answer on the 360-item screen.

TP4\x PP2 has two costs. The first is prompt length. Its engine reported a cache capacity of 144,704 tokens
and ran with a maximum total sequence length of 135,168 tokens. This is 132K and includes both prompt and
output, so the tested configuration cannot serve a 256K prompt. The second cost depends on the length of the
answer. TP4\x PP2 reaches the first token earlier (6.39~s against 6.81~s), but needs longer for every further
token (11.01~ms against 9.85~ms). Its advantage shrinks with every output token. For a planning calculation,
use the reported TPOT as an estimate of the interval $d$ between later tokens and hold it constant. Setting
Eq.~\eqref{eq:2} equal for configurations $A$ and $B$ gives
\begin{equation}
N_{\text{out}}^{*} \;=\; 1+\frac{\mathrm{TTFT}_B-\mathrm{TTFT}_A}{d_A-d_B} .
\label{eq:24}
\end{equation}

\begin{example}
With $A=$ TP4\x PP2 and $B=$ \cfg{TP8-16K}, $N_{\text{out}}^{*}=1+(6.808-6.388)~\text{s}\,/\,
(11.01-9.848)~\text{ms}\approx 362$ total output tokens. Below this crossover the model favors TP4\x PP2;
above it, \cfg{TP8-16K}. This is a projection from phase summaries, not a measured output-length sweep.
\end{example}

The same scenario illustrates why CUDA graphs can matter more for long answers. In the 2K-chunk toggle
comparison, projecting to 1,500 output tokens gives about 156~s with graphs off and 25~s with graphs on.

\figw{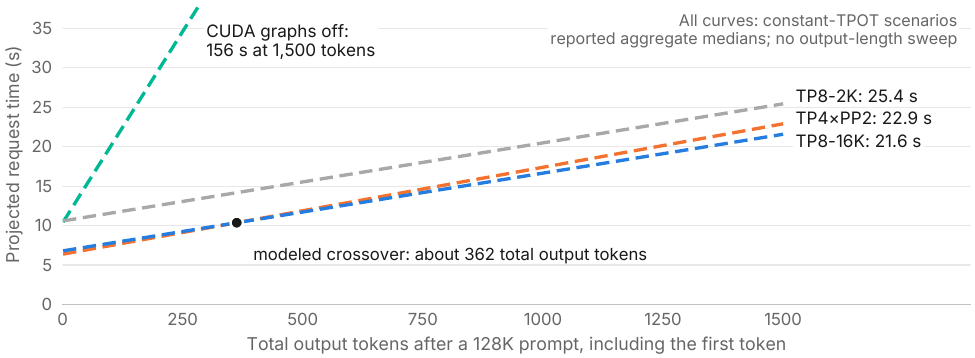}{\textbf{Projected request time against total output length.} Every curve uses Eq.~\eqref{eq:2},
reported phase summaries, and a constant interval between later tokens. The crossover is a scenario
calculation, not a measured answer length.}{36}

\subsection{A second node}

With a second node, the simplest option is a second replica of the model. Two replicas of \cfg{TP8-16K}
finished 955.6 requests per hour, against 507.4 for one node in the same run (Figure~\ref{fig:37}). We
describe this with a scaling efficiency $\eta$:
\begin{equation}
Q(R\ \text{replicas}) \;=\; \eta\,R\,Q(1),
\qquad
\eta \;=\; \frac{955.6}{2\times507.4} \;=\; 0.94 .
\label{eq:25}
\end{equation}
An efficiency of 1 would mean exactly twice the throughput. Reported median latency was nearly unchanged
(7.22~s), and outputs matched the single-node reference on all 60 checked requests in total.

The throughput rose 1.88\x, but the cost per request did not fall: 1,000 requests cost 15.8 GPU-hours on one
node and 16.7 on two. We did not test one model split across both nodes. So we cannot say that replicas are
the best use of sixteen GPUs. This run demonstrates greater total throughput, similar median latency, and
matching outputs on the checked requests.

\figw{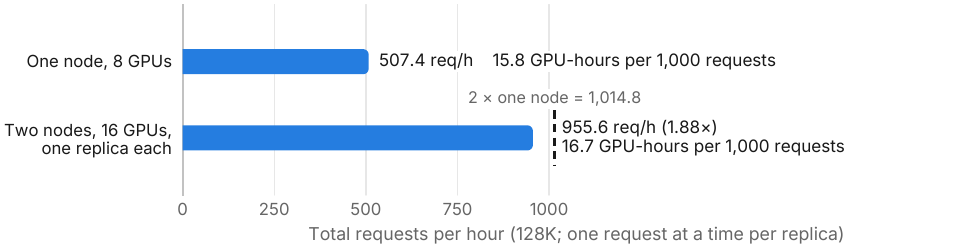}{\textbf{A second node as a second replica.} Throughput rises 1.88\x\ with twice the GPUs. The
dashed mark is exact doubling.}{37}

\begin{card}{Ablation F: concurrency, other splits, replicas}
\begin{cardrows}
Question & One request is fast. How do we finish more requests per hour? \\
We changed & Requests at a time: 1 or 4, on \cfg{TP8-2K}. Split: TP4\x PP2, and expert parallel, against
\cfg{TP8-16K}. Nodes: one or two, with one replica each. On \cfg{HF pipeline}: 1, 8 or 17 sequences decoded
together. \\
Kept fixed & BF16 weights. 128K prompts for the first three. 16K chunks for splits and replicas. \\
Reason to test & Concurrency helps when mean latency grows by less than the concurrency factor
(Eq.~\ref{eq:23}). Independent sequences can overlap in a pipeline. Replicas add serving capacity by using
more GPUs. \\
Measured & Four at a time: 321.0 against 328.8 requests per hour, 4.03\x\ the latency. TP4\x PP2: 0.950\x.
Expert parallel: 0.985\x. Two replicas: 1.88\x\ the throughput. Eight sequences decoded together: step from
161 to 54~ms. \\
Accuracy & No \rtw\ change with four at a time (180 items) or with the two splits (360 items). Replicas and
joint decoding: identical output tokens (60 of 60; 17 of 17). \\
Decision & Queue depth four did not help this 128K test. TP4\x PP2 is a short-answer candidate within its
135,168-token total sequence limit. A second replica increases total throughput with sixteen GPUs. Joint
decoding and host-loop changes helped the separate decode-heavy workload. \\
\end{cardrows}
\end{card}

\begin{takeaway}{Step 8, answer.}
Concurrency helped the repeated-answer pipeline workload, but queue depth four did not help the tested 128K
vLLM workload. A second replica increased throughput while using twice the GPUs.
\textbf{Next.} Section~\ref{sec:pareto} compares these outcomes with memory and quality requirements in view.
\end{takeaway}

\section{All results in one place}
\label{sec:pareto}

The preceding sections explain why each lever was tested and what changed. We now bring the results together
to answer two questions: which changes helped against their references, and which complete configurations are
useful for a reader's objective?

\subsection{Every change against its reference}

Figure~\ref{fig:38} lists each change with its paired time ratio and its accuracy check. Two patterns are
visible.
\begin{itemize}
\item \textbf{Execution changes supplied two useful latency gains.} The chunk-size change and TP4\x PP2
reduced paired time by at least about 5\%, with no lost correct answers on their stated checks. TP4\x PP2
remains subject to its shorter sequence limit.
\item \textbf{The precision comparisons show why speed alone is insufficient.} Each lower-precision weight
configuration in this ledger lost some previously correct answers. Int4 reduced request time, but it and the
FP8 replicas failed the category-quality requirement.
\end{itemize}

\figw{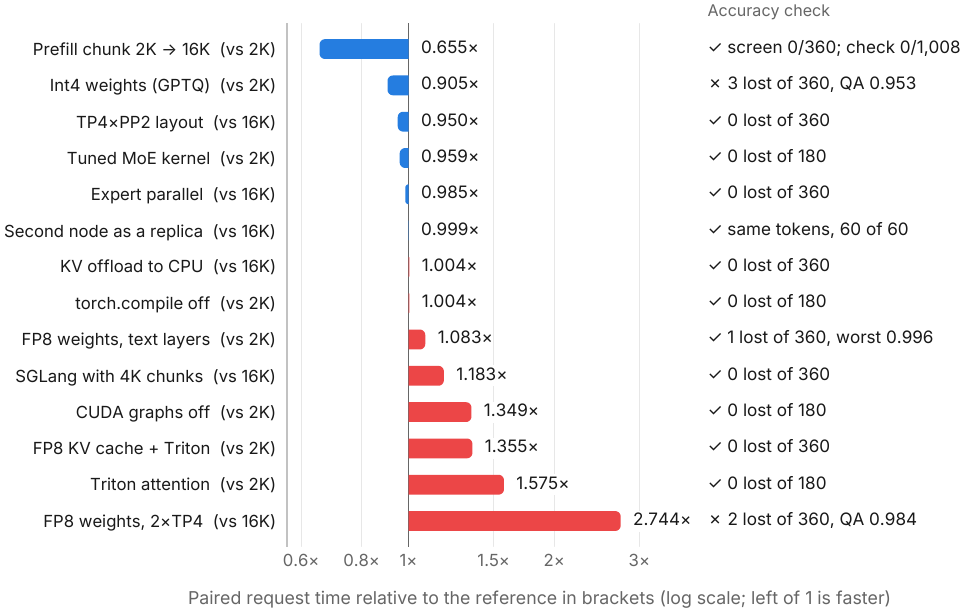}{\textbf{Each change against its named reference,} sorted by reported time ratio. Blue is faster
and red is slower. The right column gives the separate quality check. Timing comparisons and quality screens
have different cohort sizes; the 1,008-item count belongs to the chunk-size quality check, not its timing
cohort.}{38}

\subsection{Trade-offs between two goals}

Some configurations are better on one goal and worse on another. A standard way to show such a trade-off is
the \emph{Pareto front}. For two goals, a configuration is on the front if no other configuration is at least
as good on both goals and strictly better on one. An excluded point is therefore no better on either goal
than another point in that comparison set. NVIDIA's benchmarking guide presents throughput and latency
together to make such choices visible~\cite{nvidia_nim_bench}.

A useful comparison also needs compatible workloads, resource counts, and quality references. We therefore
separate nominal timing frontiers from descriptive quality and capacity plots below. A line between reported
points does not measure the settings between them or establish statistical dominance. For uncertainty, use
the paired comparisons, which carry intervals.

\paragraph{Time to first token against decode speed.}
An earlier first token can come with a slower decode step (Figure~\ref{fig:39}). The chunk change makes the
first token arrive sooner with little change in reported TPOT. TP4\x PP2 and expert parallelism reach it
earlier still, but decode more slowly. This is why the preferred layout depends on output length, as the
projection in Figure~\ref{fig:36} shows. Admission requirements must also hold: TP4\x PP2 cannot serve the
256K workload in its tested configuration.

\figw{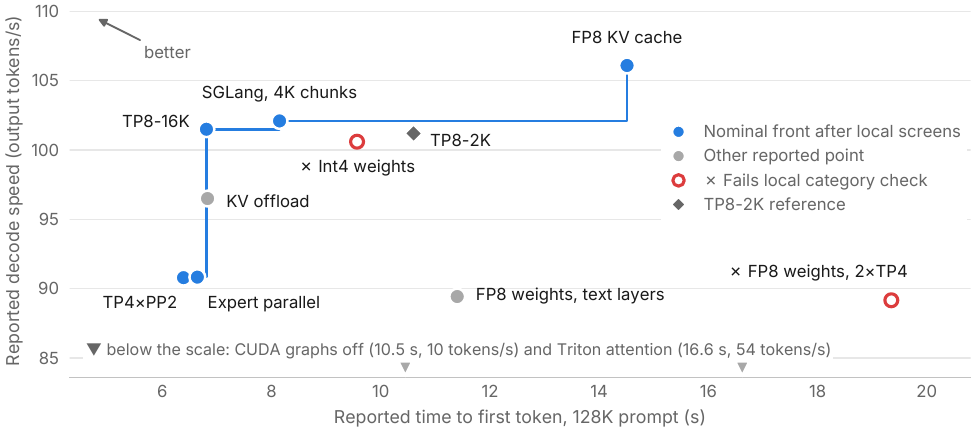}{\textbf{First-token latency against reported decode speed at 128K.} Better is left and up. The
line is a nominal frontier for the displayed candidates that pass their local quality screens. It does not
establish common absolute quality or statistical dominance between nearby points.}{39}

\paragraph{Request time against accuracy.}
Figure~\ref{fig:40} shows how well each configuration retains its reference's category scores. The reported
minimum ratio is 1.000 for the displayed BF16-weight settings. That does not mean every category is exactly
unchanged. References and screen sizes differ, so this is a view of local retention, not a common
absolute-accuracy frontier.

The direct Int4 comparison does show a speed--quality trade-off: 9.5\% less request time than \cfg{TP8-2K},
three lost correct answers, and a failed QA requirement. Separately, tuned BF16 has lower reported latency
than the tested Int4 configuration. No run establishes what Int4 and 16K chunks would give together.

\figw{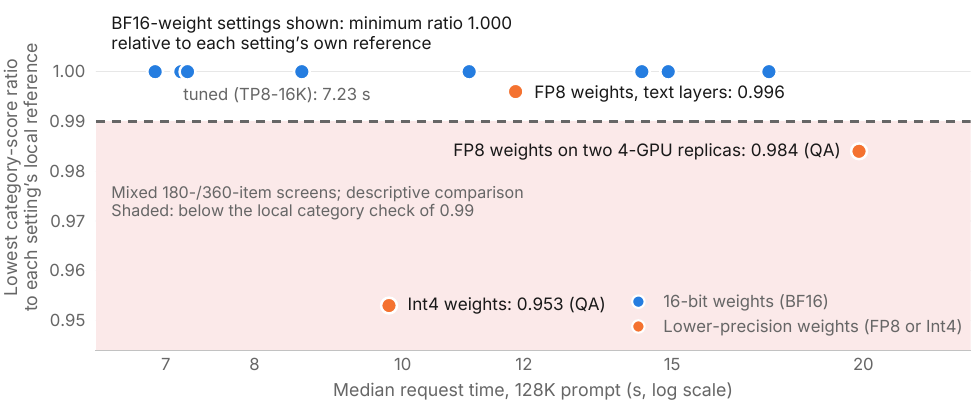}{\textbf{Request time beside local category-score retention.} Candidate points use their own
references and 180- or 360-item screens; \cfg{TP8-2K} is at 1 by definition. The lowest category ratio
measures local retention, not absolute accuracy or a common quality frontier.}{40}

\paragraph{A common reference makes the speed--quality choice clearer.}
The tuned chunk, Int4, text-layer FP8, and FP8-cache settings also have 360-item checks against
\cfg{TP8-2K}. Figure~\ref{fig:41} pairs those loss counts with the corresponding timing ratios. It shows why
the tuned BF16 setting is attractive: it has the lowest time ratio and no lost answer on this screen. The
category requirement still applies beyond these two axes: Int4 is faster than the reference and still fails
the full decision rule.

\figw{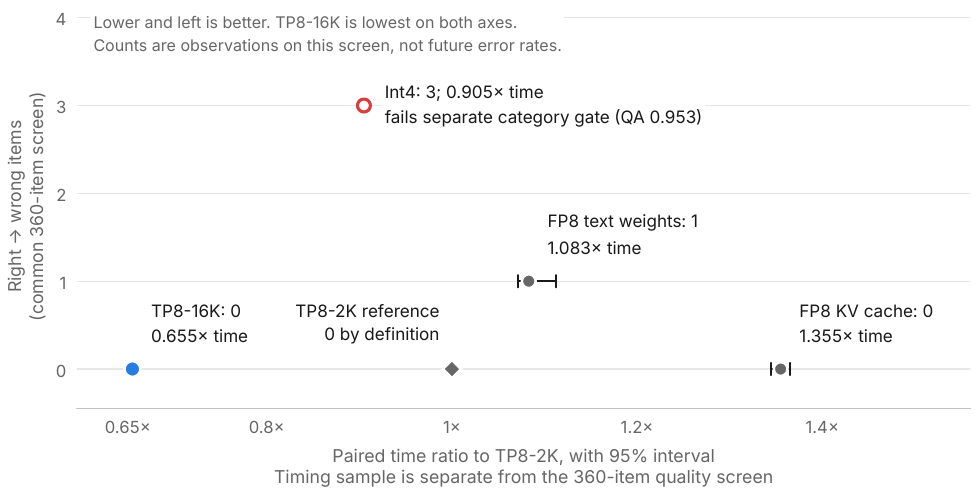}{\textbf{Paired request-time ratio against lost correct answers, with one reference.} Quality
counts use 360-item screens against \cfg{TP8-2K}. Timing uses a separate 20-item cohort with 95\% intervals;
an interval narrower than its marker lies under it. \cfg{TP8-16K} is lowest on both axes, and Int4 fails QA.
The 1,008-item confirmation is not included.}{41}

\paragraph{Request time against cache capacity.}
Figure~\ref{fig:42} places a reported pool capacity beside low-load latency for the configurations that
report both. TP4\x PP2 reports 144,704 tokens; \cfg{TP8-16K} reports 338,250; the FP8 cache reports 824,180.
Int4 reports 2.17 million tokens but fails the category check. These capacities identify candidates for
workloads with more live tokens. They do not establish performance with the cache full, or replace the
maximum-sequence and admission checks.

The 1,581,320-token FP8-weights capacity of Figure~\ref{fig:10} has no paired latency, so it is not plotted
here.

\figw{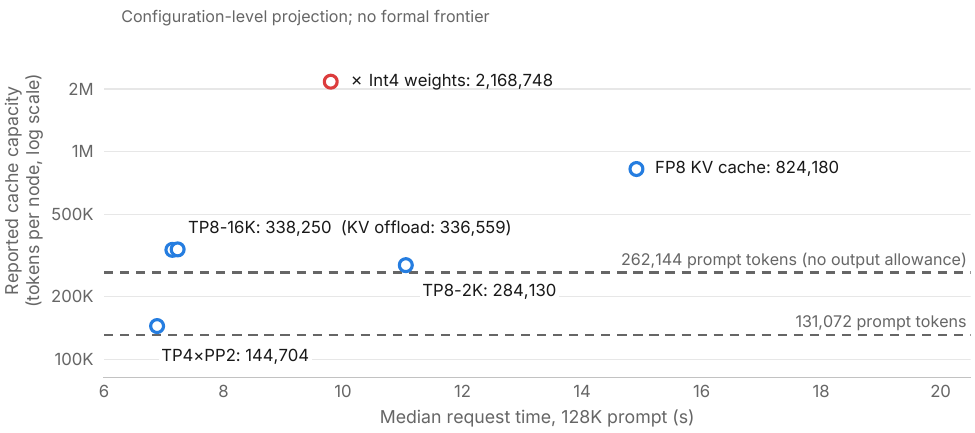}{\textbf{Reported pool capacity beside low-load request time.} This is a configuration-level
projection, not a loaded-serving frontier. A pool's token count is not its maximum admitted sequence
length.}{42}

\paragraph{Throughput per allocated GPU and cost.}
Total throughput can rise simply because more GPUs are allocated. Dividing by that allocation makes the
resource trade-off explicit (Figure~\ref{fig:43}). One tuned node gives $507.4/8=63.4$ requests per hour per
GPU; two nodes give $955.6/16=59.7$. The second node serves more requests at similar latency, but does not
improve throughput per GPU in this run. Two FP8 replicas on one node still count as eight allocated GPUs,
even though each replica uses four.

GPU-hours per 1,000 requests express the same accounting as a cost (Eq.~\ref{eq:3}). The tuned configuration
needs 15.8 GPU-hours, against 16.7 with two nodes (Figure~\ref{fig:44}). The HF layer split and pipeline are
outside this chart's range at 235.9 and 106.1. Cost comes from reported throughput and allocated GPUs;
ranking separate latency medians is not a substitute for that calculation.

\figw{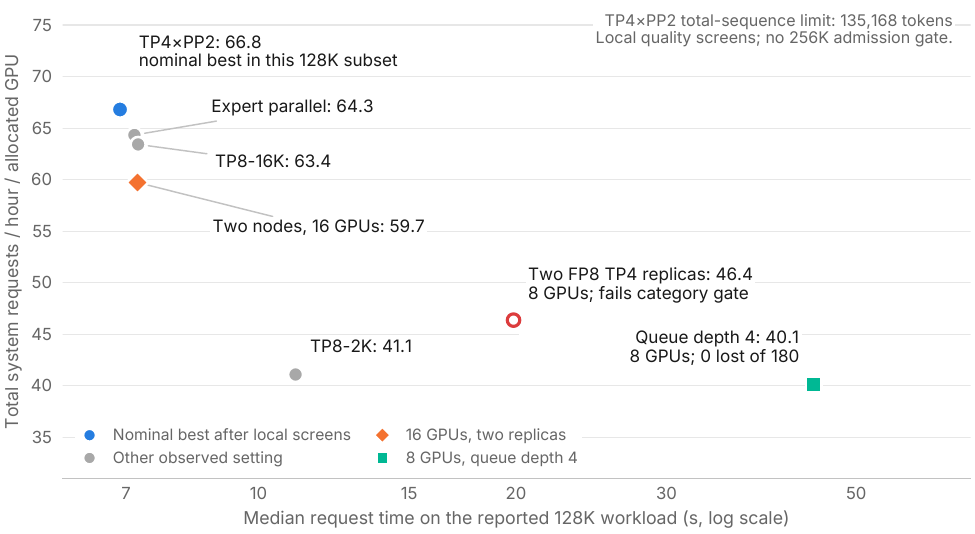}{\textbf{Throughput per allocated GPU against median latency at 128K.} The denominator includes
all GPUs used by the deployment: eight for a single node, sixteen for the second BF16 replica. These are
measured operating points, not load sweeps. Quality markers retain local checks.}{43}

\figw{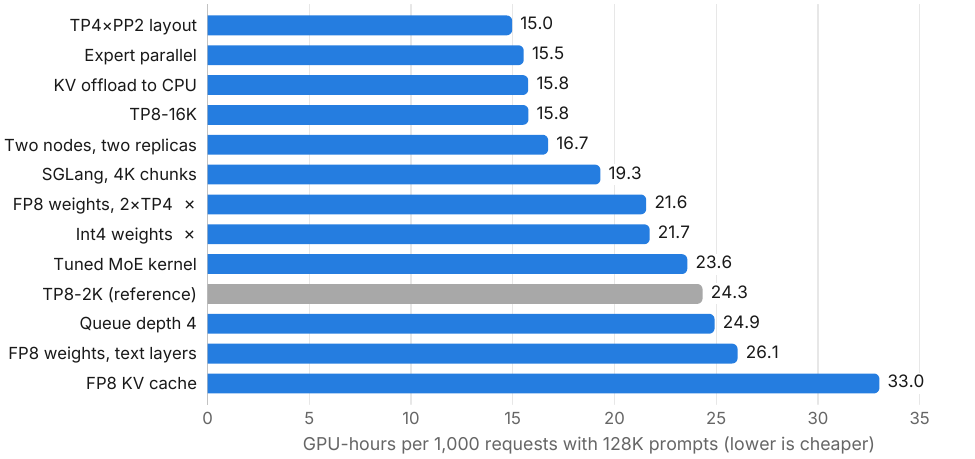}{\textbf{GPU-hours per 1,000 requests with 128K prompts.} A cross marks a configuration that
fails the accuracy check. Two replicas cost slightly more per request than one node (16.7 against 15.8),
because the scaling was 1.88\x\ and not 2\x.}{44}

\begin{takeaway}{Summary of the results.}
Tuned BF16 reduces median latency from 105.9~s to 7.23~s; its chunk-size change loses no correct answers in
the separate 1,008-item check. Int4 is faster than default BF16 but fails the QA requirement. The remaining
choices depend on sequence length, live-token capacity, and total or per-GPU throughput.
Section~\ref{sec:decide} turns these constraints into a procedure.
\end{takeaway}

\section{What to do with your GPUs}
\label{sec:decide}

The experiments give different answers to different constraints. A configuration can be attractive because it
reduces latency, admits a longer prompt, or uses fewer GPUs; it still has to meet the required quality. We now
turn those results into a procedure and a decision table.

\subsection{The order of work}

\begin{figure}[H]
\centering
\begin{tikzpicture}[
  font=\sffamily\footnotesize,
  stepbox/.style={draw=black!45,rounded corners=2pt,fill=black!4,align=left,text width=6.5cm,inner sep=4.5pt,minimum height=0.9cm},
  decbox/.style={draw=black!45,rounded corners=2pt,fill=blue!8,align=left,text width=6.5cm,inner sep=4.5pt,minimum height=0.9cm},
  note/.style={align=left,text width=5.75cm,inner sep=2pt,text=black!75},
  arr/.style={-{Stealth[length=5pt]},draw=black!60,line width=0.6pt},
  node distance=0.34cm]
\node[stepbox] (s1) {\textbf{1. Write down the workload.} Longest prompt, answer length, requests at a time, and the accuracy you must keep.};
\node[decbox,below=of s1] (s2) {\textbf{2. Check memory and admission.} Budget weights, cache, state, and workspace on every GPU. Check the configured sequence limit and the longest required workload (Step~1).};
\node[stepbox,below=of s2] (s3) {\textbf{3. Compare execution layouts.} Test whether the engine uses the allocated GPUs effectively. If exact output is required, include that condition in the comparison.};
\node[stepbox,below=of s3] (s4) {\textbf{4. Tune the phase that takes the time.} For prefill, sweep chunk size and recheck admission. For decode, test graph replay, CPU overhead, and useful concurrency. Retain improvements that meet the objective.};
\node[decbox,below=of s4] (s5) {\textbf{5. Check accuracy after each change.} Every category at 0.99 of the reference or more, and correct$\rightarrow$wrong on at most 2\% of the items (Eq.~\ref{eq:6}). If the check fails, reject the change.};
\node[stepbox,below=of s5] (s6) {\textbf{6. Compare serving options.} Measure latency and throughput at the required concurrency. For replicas, report both total throughput and throughput per allocated GPU.};
\node[stepbox,below=of s6] (s7) {\textbf{7. Recheck at longer context.} Test admission and timing again. If attention is restricted, evaluate the budget on the longer prompts rather than assuming quality transfers.};
\foreach \a/\b in {s1/s2,s2/s3,s3/s4,s4/s5,s5/s6,s6/s7} \draw[arr] (\a) -- (\b);
\node[note,right=0.4cm of s1] {Main workload: 128K prompts, short answers, one request at a time. Longer-context tests extend through 256K.};
\node[note,right=0.4cm of s2] {BF16 runs on eight GPUs through 256K. On four GPUs, the weights alone would require 58.2~GiB each.};
\node[note,right=0.4cm of s3] {The tensor-parallel engine takes 11.05~s at 128K. The HF pipeline takes 43.8~s and preserves the checked output tokens.};
\node[note,right=0.4cm of s4] {Prefill dominates. Chunk size 2K $\rightarrow$ 16K lowers the median from 11.05~s to 7.23~s. The 32K setting fails 256K admission.};
\node[note,right=0.4cm of s5] {Chunk change: 0 lost of 1,008. Int4 and FP8 replicas fail the category check: QA ratios 0.953 and 0.984.};
\node[note,right=0.4cm of s6] {Two nodes: 1.88\x\ total throughput. Four outstanding 128K requests: 321 versus 329 requests per hour.};
\node[note,right=0.4cm of s7] {256K takes 19.83~s in the context sweep. The fixed 1,024-token Quest budget loses 22.5 points on the retrieval screen.};
\draw[arr] (s2.west) -- ++(-0.45,0) |- (s5.west);
\node[font=\sffamily\scriptsize,align=right,text width=2.05cm,anchor=east,text=black!75] at ($(s3.west)+(-0.55,-0.45)$)
  {no: fewer bits, more GPUs or a smaller model; recheck fit and accuracy};
\end{tikzpicture}
\caption{\textbf{The order of work.} Left: the steps. Right: what each step gave in this study. Shaded boxes
are checks. If BF16 does not fit, evaluate a lower-precision candidate, a different GPU allocation, or a
smaller model, and check its answers before treating it as a deployment option.}
\label{fig:45}
\end{figure}
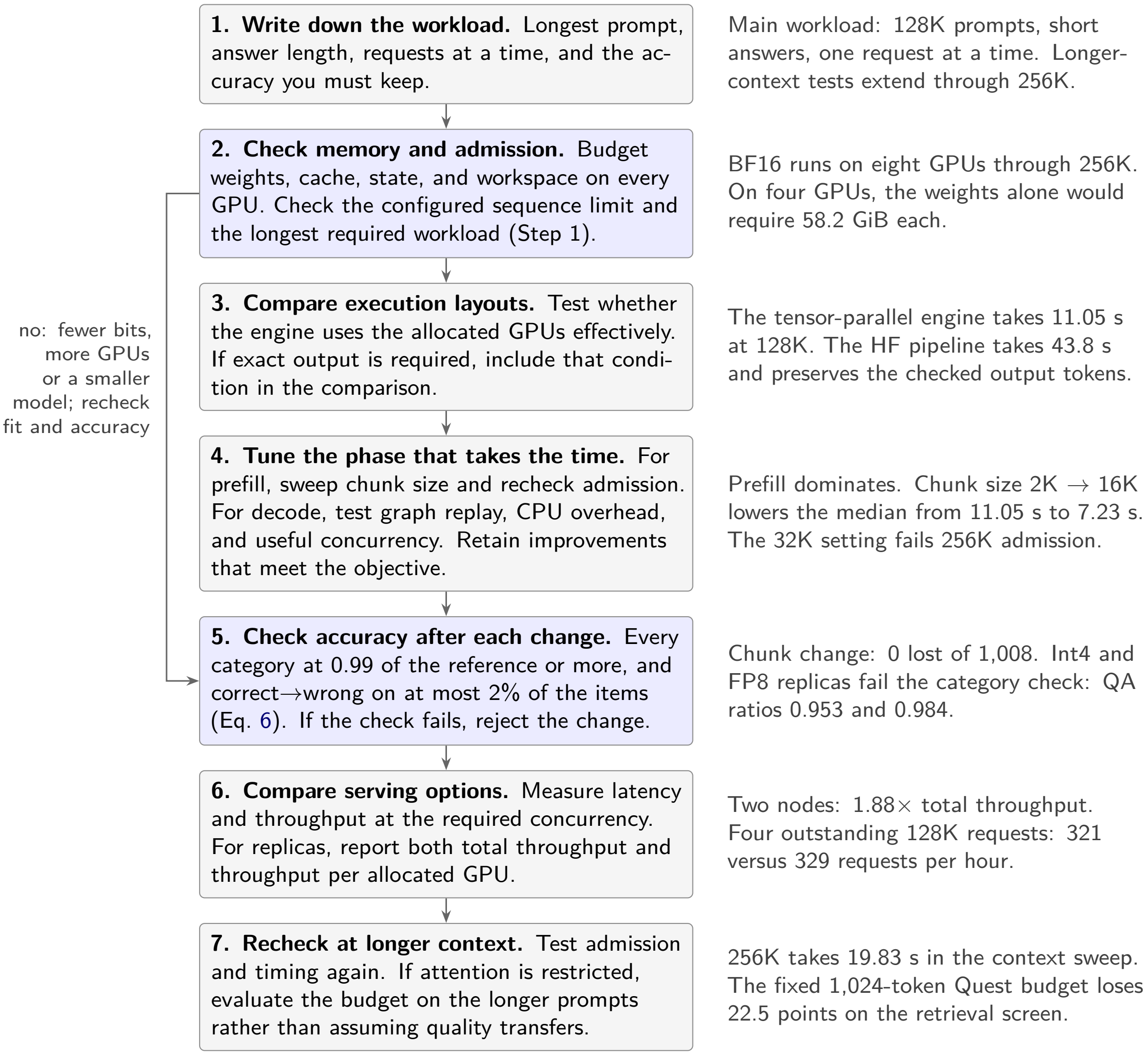

Start with the workload, then check whether the model and requests fit. When BF16 is feasible, execution
settings are a useful first place to look for speed improvements. They still require answer checks. If the
model does not fit, lower precision or a different allocation becomes a feasibility choice before it becomes
a speed choice. Figure~\ref{fig:45} connects each step to the evidence in this case.

\subsection{The decision table}

Table~\ref{tab:7} starts from the reader's constraint. \emph{Observed} means a reported run;
\emph{calculated} means arithmetic from the stated assumptions; \emph{untested} means the configuration was
not run. A weight budget can identify a candidate, but does not establish that its complete workload will
run. Quality evidence remains attached to the configuration and reference that were checked.

Three shortcuts would have led to the wrong decision here. Queue depth four increased latency without
increasing completed requests per hour. The tested FP8 weight path was slower despite its smaller weights.
And similar peak memory or high \texttt{nvidia-smi} activity did not reveal useful computation. Measure the
quantity that decides the objective, and match settings such as chunk size before attributing a difference to
the engine.

\begin{table}[p]
\centering\footnotesize
\renewcommand{\arraystretch}{1.3}
\caption{Decisions supported by this case study for a 122B MoE model on 40~GB GPUs. Each row states what was
demonstrated and the quality evidence available for that choice.}
\label{tab:7}
\begin{tabularx}{\linewidth}{@{}>{\raggedright\arraybackslash}p{2.25cm}>{\raggedright\arraybackslash}p{1.65cm}>{\raggedright\arraybackslash}X>{\raggedright\arraybackslash}p{4.0cm}@{}}
\toprule
Your constraint & Evidence & Configuration and result & Quality evidence \\
\midrule
One 40~GB GPU & Calculated & Even ideal Int4 weights exceed one GPU's memory (58--65~GiB). A fully resident
deployment needs a smaller model or more GPUs. & No fully resident fit; a replacement model needs its own
check. \\
Two 40~GB GPUs & Untested & Int4 is a planning candidate at roughly 29--33~GiB of weights per GPU. Cache,
workspace, and layout feasibility still have to be checked. & Eight-GPU Int4 failed: QA ratio 0.953; 3 harmful
flips on 360 items. This does not validate a two-GPU layout. \\
Four 40~GB GPUs & Observed at 128K & Each FP8 replica uses four GPUs in a two-replica, eight-GPU-node run.
Its reported median is 19.87~s. 256K was not run. & Failed: QA ratio 0.984; 2 harmful flips on 360 items. \\
Eight GPUs; context through 256K & Observed & \cfg{TP8-16K}: 7.23~s at 128K; 19.83~s in the separate 256K
sweep. The reported 128K paired speedup over HF is 14.89\x. & 0 harmful flips on 1,008 items at 128K, relative
to \cfg{TP8-2K}. \\
Eight GPUs; 128K prompts and short answers & Observed; longer answers projected & TP4\x PP2: 6.89~s median,
534.5 requests/hour. Maximum total sequence: 135,168 tokens; reserve output space. & 0 harmful flips on 360
items. The constant-step model crosses \cfg{TP8-16K} near 362 output tokens. \\
Exact output of the HF runner & Observed on checked items & HF pipeline: 2.37\x\ at 128K on execution totals;
2.22\x\ with full item wall time. & Identical output tokens on 60 of 60 items. \\
Many answers per prompt & Observed in the operational runner & Concurrent decode and reduced CPU overhead
lower the reported step from 161 to 54~ms in the 32K operational case. & Identical tokens for 17 of 17 checked
answers. \\
A second identical node & Observed & Two BF16 replicas: 955.6 versus 507.4 requests/hour; approximately
unchanged latency. Uses 16 GPUs rather than 8. & Identical output tokens on all 60 checked requests. \\
Many resident long requests & Capacity reported; serving benefit untested & Lower precision increases reported
cache capacity. Recheck admission and throughput under the intended load. & Text-layer FP8 passes its local
screen with 1 loss of 360; Int4 and FP8 replicas fail. \\
Long context with Quest & Quality observed & At 256K, $T/32$ retains the reported retrieval score; the fixed
1,024-token budget loses 22.5 points. Runtime benefit was not measured. & Two retrieval tasks; 80 items at
256K. \\
\bottomrule
\end{tabularx}
\end{table}

\subsection{Other models on the same hardware}

The same questions apply to another model, but its cache layout, workspace, and supported parallel splits
must be checked again. Figure~\ref{fig:46} places cross-model planning estimates alongside the configurations
that ran. They are starting points for a memory budget, not minimum GPU counts established by a run. The
four-GPU FP8 deployment in Table~\ref{tab:7} was tested at 128K; it does not establish 256K admission.

\figw{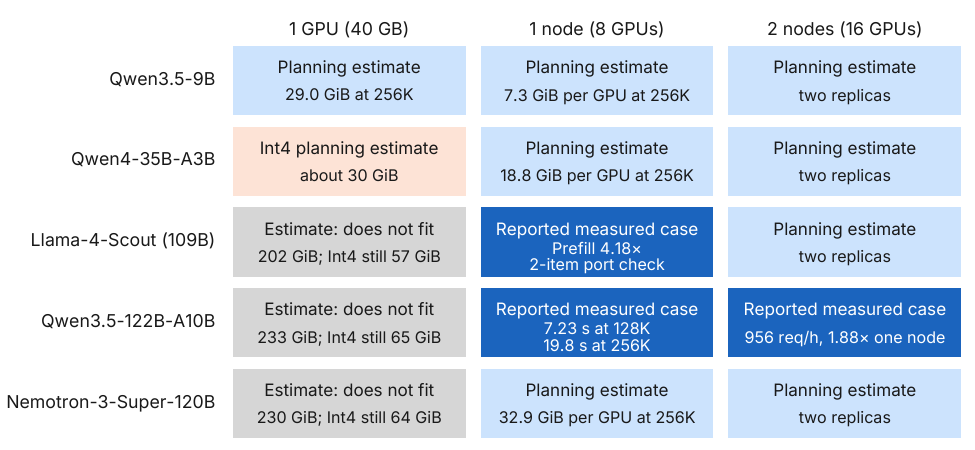}{\textbf{Reported deployments and cross-model planning estimates.} Dark markers identify
configurations that ran; their tested contexts differ. Light cells are planning estimates, not admission
results. Estimated 256K memory is shown separately from the observed deployments.}{46}

\section{Related work}
\label{sec:related}

\paragraph{Benchmarking and deployment decisions.}
NVIDIA's guides define request metrics and compare latency with throughput as concurrency
changes~\cite{nvidia_nim_bench,nvidia_nim_metrics,nvidia_nim_ref,dinatale2025}. InferenceMAX reports
operating points across hardware and engines~\cite{inferencemax}. Our case study connects such comparisons to
two additional deployment questions: can the required workload be admitted, and which individual answers
change? These conditions determine which performance points are useful for a team with a fixed GPU
allocation.

\paragraph{Analytical explanations.}
Pope et al.\ model how to partition Transformer inference across accelerators~\cite{pope2023}. Erdil analyzes
limits from computation, memory, and communication~\cite{erdil2025}; Yuan et al.\ apply the roofline model to
inference techniques~\cite{roofline,yuan2024}. We use simple calculations to explain directions and
trade-offs in one deployment. The weight-read model omits other work, the chunk and context curves are
descriptive fits, and the selected pipeline path is a bound for recorded durations. Their role is to guide
interpretation of the measurements, rather than to establish new hardware limits.

\paragraph{Algorithms and their implementations.}
The tested settings build on pipeline parallelism~\cite{gpipe}, tensor parallelism~\cite{megatron}, expert
parallelism~\cite{deepspeedmoe}, paged cache management~\cite{vllm}, chunked prefill~\cite{sarathi},
FlashAttention~\cite{flashattention}, CUDA graphs~\cite{pygraph,pytorch_cudagraphs}, and GPTQ~\cite{gptq}.
Work from MIT Han Lab also illustrates why the representation and the serving implementation need to be
considered together. QServe combines low-bit quantization with kernels that reduce conversion
overhead~\cite{qserve}. Quest selects cache pages using the current query~\cite{quest}; LServe combines
sparsity choices for prefill and decode in a serving system~\cite{lserve}. These mechanisms help explain why
fewer stored bytes or fewer selected tokens do not, by themselves, establish a runtime benefit. We evaluate
the specific configurations reported here, not every implementation of these methods.

\paragraph{Answer quality under compression.}
Kurtic et al.\ study accuracy and performance across quantization formats, models, and
GPUs~\cite{kurtic2025}. Dutta et al.\ show why an unchanged accuracy total can hide changed
answers~\cite{dutta2024}. We use that distinction alongside category scores. In this case, the category check
rejects two low-precision weight configurations whose overall correct-answer counts conceal regressions.

\section{Limitations}
\label{sec:limits}

\paragraph{One deployment.}
The main results concern one MoE model on A100 GPUs. Only 12 of its 48 layers use full attention, which
reduces the logical attention-cache size. Different model architectures, kernels, or GPU generations can
change the precision and chunk-size results. Most runs use one eight-GPU node; the replica experiment uses
two identical nodes.

\paragraph{Workload and comparison scope.}
Most timings serve one long prompt at a time. The configuration plots are not full load sweeps, and the
additional cache capacity from quantization was not tested under sustained demand. Some comparisons also
change several components: the HF-to-vLLM transition changes engine, kernels, and layout; FP8 cache changes
the attention backend; FP8 replicas change precision and layout. Those results describe configurations, not
isolated causal effects of one setting.

\paragraph{Evidence used.}
The analysis uses aggregate timings, intervals, a host-timed trace, and selected outputs. The companion code
reproduces the analysis and figures from these records; it does not rerun the inference. Memory-planning
calculations, fitted curves, and output-length projections retain their stated assumptions; they are not
additional measurements.

\paragraph{Quality beyond the benchmark.}
RULER tests structured long-context tasks with string matching. The reported screens describe the observed
frequency and type of regressions on those items. No lost answer on 1,008 items does not guarantee unchanged
behavior on future requests or on a different application. The short-answer workload also does not measure
the projected behavior of long generated answers.

\section{Conclusion}
\label{sec:conclusion}

For this 122B model, BF16 inference runs on eight 40~GB GPUs through 256K context. Fitting the model is only
the first requirement: changing the execution configuration reduces median 128K request time from 105.9~s to
7.23~s. Increasing the prefill chunk from 2K to 16K is the largest measured tuning gain, and the separate
1,008-item comparison against the 2K setting finds no lost correct answer.

Lower precision provides more cache capacity, but the runtime and quality results depend on the tested path.
Int4 reduces latency by 9.5\% against default BF16 while losing three correct answers and failing the
category-quality requirement. That outcome is hidden by an unchanged count of fully correct items.

The deployment decision therefore begins with the workload: prompt length, output allowance, concurrency, and
acceptable answer changes. Check memory and admission, identify the phase that takes the time, and compare
eligible configurations against the objective. Category scores and answer-level changes belong in that
comparison alongside latency and throughput.

\appendix
\section{Setup, workloads and reporting}
\label{app:setup}

\paragraph{Hardware and software.}
NVIDIA A100-SXM 40GB GPUs, eight per node. The replication comparison uses two nodes. Software: vLLM 0.35.0
(V1 engine), Hugging Face Transformers 5.19.0, and PyTorch 2.8.0 built for CUDA 12.8. The companion code
reproduces the analysis and figures from aggregate records; it does not rerun the inference.

\paragraph{Models.}
Qwen/Qwen3.5-122B-A10B in BF16 for all main results. Llama-4-Scout (17B-16E-Instruct) for the second-model
check of Appendix~\ref{app:operational}. Qwen3.5-9B, Qwen4-35B-A3B, and NVIDIA-Nemotron-3-Super-120B-A12B
appear only in the planning estimates of Figure~\ref{fig:46}; those cells are estimates, not deployments.

\paragraph{Workloads.}
Table~\ref{tab:8} lists the workloads. We keep them apart because each one supports a different kind of
statement.

\begin{table}[!htb]
\centering\small
\renewcommand{\arraystretch}{1.2}
\caption{Workloads and what each one is used for.}
\label{tab:8}
\begin{tabularx}{\linewidth}{@{}>{\raggedright\arraybackslash}p{3.3cm}>{\raggedright\arraybackslash}p{5.6cm}>{\raggedright\arraybackslash}X@{}}
\toprule
Workload & Size & Used for \\
\midrule
Timing & 20 items, 60 requests, 128K, one at a time (median prompt 130,352 tokens) & paired time ratios
between vLLM configurations and against the baseline; also the confirmatory timing beside the full quality
check \\
Identity check & 60 items, 128K & identical output tokens and time ratios for \cfg{HF pipeline} \\
Accuracy screens & 180 or 360 of the 1,008 items, 128K & category ratios and flips for each change \\
Full accuracy check & 1,008 items, nine tasks, 128K & \cfg{TP8-16K} against \cfg{TP8-2K} \\
Operational run & 165 baseline items and 195 pipeline items, 32K, 17 settings each & unpaired comparison of
the two Hugging Face runners, by task \\
Context sweep & 32K, 64K, 128K, 256K; one median per length & time against prompt length \\
Sparse-budget study & two needle-retrieval tasks; 80, 40, 80 items at 32K, 128K, 256K & accuracy against
attention over all tokens \\
Device profile & one 32K item, 63 generated tokens, kernel-level profiler & where GPU time goes on the two
Hugging Face runners \\
Pipeline traces & 60 items at 128K, timed per GPU on the CPU side & host-timed forward spans; one item is
drawn in Figure~\ref{fig:16} \\
\bottomrule
\end{tabularx}
\end{table}

\paragraph{How we report numbers.}
\begin{itemize}
\item Paired comparisons use the same items for a configuration and its named reference. We do not chain
ratios through a second reference. The separate operational comparison is unpaired.
\item The headline speedup of 14.89\x\ is the median of per-item ratios on 20 items. The ratio of the two
median times (105.89/7.232) is 14.64\x, a different statistic.
\item \cfg{HF pipeline} has two ratios of total times on 60 items: 2.365\x\ for the execution time and
2.223\x\ for the full time per item.
\item The confirmatory time ratio 0.654 uses 20 timing items and 60 requests. The 1,008-item figure belongs to
the separate quality comparison of \cfg{TP8-16K} against \cfg{TP8-2K}.
\item The 4.20\x\ of the operational run is computed per task and then combined, over different items for
the two runners (Appendix~\ref{app:operational}). It is not the ratio of the two overall medians.
\item The 1,581,320-token FP8-weights capacity is a capacity-only reading. It appears in the capacity chart
(Figure~\ref{fig:10}), not in a joint latency--capacity point or the text-layer FP8 row of
Table~\ref{tab:12}.
\item The A100 memory bandwidth is 1,555~GB/s, which we write as 1.555~TB/s.
\item Roofline rates use idealized work and traffic counts. Time above the weight-only bound in
Eq.~\eqref{eq:13} includes necessary attention, cache reads, and communication; it is not all removable
overhead.
\item In Figure~\ref{fig:46}, the cells other than the measured cases are planning estimates, not validated
memory budgets or proofs of fit. For the 35B model, the one-GPU cell gives the Int4 estimate.
\end{itemize}

\section{Where each formula comes from}
\label{app:formulas}

Table~\ref{tab:9} distinguishes definitions, calculations, and fitted models. ``Derived here'' means an
application of the stated assumptions, not a claim of a new performance law. Nominal frontiers in
Section~\ref{sec:pareto} are also calculated from reported points; they do not add measurements or
uncertainty estimates.

{\small
\renewcommand{\arraystretch}{1.18}
\begin{longtable}{@{}l>{\raggedright\arraybackslash}p{5.6cm}>{\raggedright\arraybackslash}p{8.2cm}@{}}
\caption{Source of each formula.}\label{tab:9}\\
\toprule
Eq. & What it gives & Where it comes from \\
\midrule
\endfirsthead
\multicolumn{3}{@{}l}{Table~\thetable\ (continued)}\\
\toprule
Eq. & What it gives & Where it comes from \\
\midrule
\endhead
\bottomrule
\endfoot
\eqref{eq:1} & Configuration choice under resource, admission, and quality requirements & Formulation used
for this case study \\
\eqref{eq:2} & Request time from TTFT and later token intervals & Standard per-request
definition~\cite{nvidia_nim_metrics}; the first token is included in TTFT \\
\eqref{eq:3} & Mean-based throughput relation; GPU-hours per 1,000 requests & Steady-state request
accounting and the definition of resource cost \\
\eqref{eq:4} & Paired time ratio & Paired comparison; interval by the bootstrap~\cite{efron1993} \\
\eqref{eq:5} & Change in correct items; flips & Dutta et al.~\cite{dutta2024} \\
\eqref{eq:6} & Quality requirements and latency screen & Thresholds used for the stated objective in this
study \\
\eqref{eq:7} & Memory on one GPU & Bookkeeping of what the engine allocates \\
\eqref{eq:8} & Size of the weights & Conversion from bits to bytes \\
\eqref{eq:9} & KV cache per token & Follows from what the cache stores; the same calculation appears in the
vLLM paper~\cite{vllm} \\
\eqref{eq:10} & Effective pool-allocation ratio, 26.2~KiB per token per GPU & Reported pool bytes divided by
reported capacity; not marginal live-cache bytes \\
\eqref{eq:11} & Conditional GPU planning count & Rearrangement of Eq.~\eqref{eq:7}, requiring a valid
non-weight allowance for the proposed layout \\
\eqref{eq:12} & Node-average activity in a serial layer split, at most $1/G$ & Sequential execution across
devices~\cite{accelerate}; individual GPUs may have unequal shares \\
\eqref{eq:13} & Ideal weight-reading lower bound for decode & Memory-bandwidth
model~\cite{erdil2025,pope2023}, excluding other necessary work \\
\eqref{eq:14} & Ideal speedup with equal chunks and stages & Classical linear-pipeline
model~\cite{hwang1993} \\
\eqref{eq:15} & Selected dependency-path lower bound & Flow-shop dependencies~\cite{pinedo}, applied with the
recorded host-stage durations held fixed \\
\eqref{eq:16} & Illustrative decode step with exposed launch cost & Simple explanatory model; graph-replay
mechanism described in~\cite{pygraph,pytorch_cudagraphs} \\
\eqref{eq:17} & Ideal full-checkpoint reading time & Weight-payload and bandwidth calculation, not measured
traffic \\
\eqref{eq:18} & Illustrative chunk intensity and ridge point & Roofline model~\cite{roofline,yuan2024}, with
the stated MoE expert-coverage and traffic assumptions \\
\eqref{eq:19} & TTFT against chunk count & Two coefficients fitted to four reported medians \\
\eqref{eq:20} & Ideal weight-payload saving from fewer bits & Eq.~\eqref{eq:8}; excludes quantization and
runtime overheads \\
\eqref{eq:21} & Fitted request time against prompt length & Linear and quadratic growth motivated by
attention~\cite{vaswani2017}; coefficients fitted to four medians, not operator profiles \\
\eqref{eq:22} & Share of the prompt that a budget covers & Definition \\
\eqref{eq:23} & Mean-latency condition for a throughput gain & Eq.~\eqref{eq:3}; medians cannot replace the
means \\
\eqref{eq:24} & Projected output length where two layouts cross & Eq.~\eqref{eq:2}, using reported phase
summaries and constant later-token intervals \\
\eqref{eq:25} & Scaling efficiency of replicas & Definition \\
\end{longtable}}

The 27~\textmu s gap in Step~2 is an aggregate average from the HF profile. The chunk-growth slopes in Step~3
describe recorded host-stage intervals. Neither quantity identifies a kernel-launch count or a causal runtime
component in a different engine.

\section{Experiment catalogue}
\label{app:catalog}

{\footnotesize
\renewcommand{\arraystretch}{1.15}
\begin{longtable}{@{}r>{\raggedright\arraybackslash}p{3.9cm}>{\raggedright\arraybackslash}p{5.0cm}>{\raggedright\arraybackslash}p{1.9cm}>{\raggedright\arraybackslash}p{3.2cm}@{}}
\caption{All 34 numbered entries. 28 produced results, one failed when the engine started (23), and five
were planned and not run (30 to 34). ``2K'' and ``16K'' stand for \cfg{TP8-2K} and \cfg{TP8-16K}.
References, screens, and confirmation checks are not independent ablations.}\label{tab:10}\\
\toprule
ID & Experiment & What it changes & Reference & Outcome \\
\midrule
\endfirsthead
\multicolumn{5}{@{}l}{Table~\thetable\ (continued)}\\
\toprule
ID & Experiment & What it changes & Reference & Outcome \\
\midrule
\endhead
\bottomrule
\endfoot
1 & HF layer split & layers spread over 8 GPUs, one works at a time & -- & baseline \\
2 & vLLM TP8, 2K chunks & tensor-parallel execution over 8 GPUs; new engine and kernels & HF layer split &
reference (\cfg{TP8-2K}) \\
3 & HF pipeline, no CPU fixes & 8 stages, prompt chunks overlap & HF layer split & kept, with the fixes \\
4 & HF pipeline + two CPU fixes & next token chosen on the last GPU; memory clean-up once per item & HF layer
split & kept (exact output) \\
5 & HF pipeline, 32K operational set & 165 baseline and 195 pipeline items; 17 settings each & HF, other
items & unpaired comparison \\
6 & 8 sequences decoded together & 8 of 17 answers share the stages & 1 at a time & kept \\
7 & Scout: HF layer split & second model, layer split & -- & reference \\
8 & Scout: pipeline, first port & default rotary-position setup & Scout HF & same answers; internal checks
differ \\
9 & Scout: pipeline + fixes & model's own rotary-position setup & Scout HF & checks match on 2 items \\
10 & Scout: 32K set & 360 items, 15 settings & none & score only \\
11 & TP4\x PP2 & tensor parallelism over 4 GPUs, 2 pipeline stages & 16K & total sequence limit 135,168
tokens \\
12 & Expert parallel & experts placed on different GPUs & 16K & 1.5\% gain, below 5\% screen \\
13 & Two nodes, two replicas & a second replica on a second node & 16K & kept \\
14 & CUDA graphs off & each decode step launches its kernels one by one & 2K & slower \\
15 & Tuned MoE kernel & tile sizes of the expert kernel for the A100 & 2K & interval includes 1 \\
16 & Triton attention & attention kernel instead of FlashAttention & 2K & slower \\
17 & \texttt{torch.compile} off & no compilation & 2K & interval includes 1 \\
18 & HF grouped expert kernel & experts in one grouped multiplication & HF layer split & no change, already
on \\
19 & SGLang, 4K chunks & another engine, another chunk size & 16K & slower; chunk size differs \\
20 & Prefill chunk sweep & 4K, 8K, 16K chunks & 2K & 16K chosen \\
21 & vLLM TP8, 16K chunks & 16K prefill chunks & 2K & tuned (\cfg{TP8-16K}) \\
22 & Queue depth 4 & 4 requests at a time & 2K & no gain \\
23 & FP8 weights, 8 GPUs & FP8 for all weights & 2K & failed at start \\
24 & FP8 weights, text layers & FP8 on the text layers & 2K & slower \\
25 & FP8 weights, 2\x TP4 & FP8, two replicas of 4 GPUs & 16K & slower, fails accuracy check \\
26 & Int4 weights (GPTQ) & 4-bit weights & 2K & faster, fails accuracy check \\
27 & FP8 KV cache & 8-bit cache, Triton attention & 2K & slower \\
28 & KV offload to CPU & cache may move to main memory & 16K & small time increase; no pressure test \\
29 & \cfg{TP8-16K}, full check & accuracy on 1,008 items; timing on 20 & 2K & confirms chunk comparison \\
30 & HF request scheduler & -- & -- & not run, superseded \\
31 & HF configurations decoded together & -- & -- & not run, see 6 \\
32 & Pipeline across two nodes & -- & -- & not run \\
33 & Context parallel & -- & -- & not run, not supported \\
34 & Int4 packing variant & -- & -- & not run after 26 \\
\end{longtable}}

\section{Numbers behind the figures}
\label{app:numbers}

\begin{table}[H]
\centering\scriptsize
\renewcommand{\arraystretch}{1.15}
\setlength{\tabcolsep}{3.2pt}
\caption{Speed and cost, 128K prompts. Request, TTFT and reported TPOT are medians. \cfg{HF pipeline}
speedups use matched totals on 60 items; vLLM speedups and time ratios use per-item ratios on 20 timing
items. \cfg{TP8-16K} has a paired speedup of 14.894\x\ [14.805, 14.917] against HF. ID~29 also has 20 timing
items and a separate 1,008-item quality check. GPU-hours count all allocated devices.}
\label{tab:11}
\begin{tabular}{@{}rlcrrrlrr@{}}
\toprule
ID & Configuration & Ref & Request s & TTFT s & TPOT ms & Against reference [95\% CI] & Req/h & GPU-h/1k \\
\midrule
1 & HF layer split & -- & 105.89 & 96.47 & 341.60 & -- & 33.9 & 235.9 \\
3 & HF pipeline, no CPU fixes & HF & 44.76 & -- & -- & 2.328\x\ faster [2.256, 2.406] & 71.9 & 111.3 \\
4 & HF pipeline & HF & 43.76 & 33.74 & -- & 2.365\x\ faster [2.293, 2.440] & 75.4 & 106.1 \\
2 & TP8-2K & HF & 11.05 & 10.60 & 9.89 & 9.767\x\ faster [9.546, 9.785] & 328.8 & 24.3 \\
14 & CUDA graphs off & 2K & 14.33 & 10.45 & 96.95 & 1.349 [1.092, 1.448] & -- & -- \\
15 & Tuned MoE kernel & 2K & 10.66 & 10.12 & 10.06 & 0.959 [0.943, 1.002] & 339.2 & 23.6 \\
16 & Triton attention & 2K & 17.35 & 16.62 & 18.58 & 1.575 [1.569, 1.579] & -- & -- \\
17 & \texttt{torch.compile} off & 2K & 10.81 & 10.62 & 9.87 & 1.004 [0.996, 1.010] & -- & -- \\
20 & 16K chunk, screen & 2K & 7.21 & 6.78 & -- & -- & 509.2 & 15.7 \\
21 & TP8-16K & 2K & 7.23 & 6.81 & 9.85 & 0.655 [0.648, 0.659] & 507.4 & 15.8 \\
29 & TP8-16K, final check & 2K & 7.22 & 6.79 & 9.85 & 0.654 [0.646, 0.658] & 502.8 & 15.9 \\
22 & Queue depth 4 & 2K & 44.57 & 38.76 & 158.90 & -- & 321.0 & 24.9 \\
26 & Int4 weights (GPTQ) & 2K & 9.79 & 9.57 & 9.94 & 0.905 [0.899, 0.909] & 368.1 & 21.7 \\
24 & FP8 weights, text layers & 2K & 11.85 & 11.40 & 11.18 & 1.083 [1.071, 1.112] & 307.2 & 26.1 \\
27 & FP8 KV cache & 2K & 14.91 & 14.51 & 9.43 & 1.355 [1.345, 1.365] & 242.3 & 33.0 \\
19 & SGLang, 4K chunks & 16K & 8.59 & 8.15 & 9.80 & 1.183 [1.179, 1.189] & 414.3 & 19.3 \\
11 & TP4\x PP2 & 16K & 6.89 & 6.39 & 11.01 & 0.950 [0.942, 0.952] & 534.5 & 15.0 \\
12 & Expert parallel & 16K & 7.16 & 6.64 & 11.01 & 0.985 [0.972, 0.989] & 514.7 & 15.5 \\
13 & Two replicas (per node) & 16K & 7.22 & -- & -- & 0.999 & 477.8 & 16.7 \\
25 & FP8 weights, 2\x TP4 & 16K & 19.87 & 19.35 & 11.22 & 2.744 [2.729, 2.799] & 371.0 & 21.6 \\
28 & KV offload to CPU & 16K & 7.14 & 6.83 & 10.36 & 1.004 [1.004, 1.006] & 507.7 & 15.8 \\
\bottomrule
\end{tabular}
\end{table}

\begin{table}[H]
\centering\scriptsize
\renewcommand{\arraystretch}{1.15}
\setlength{\tabcolsep}{3.0pt}
\caption{Accuracy and memory. $N$ is the number of items compared. Score is the mean score in percent.
$\Delta$ is the change in score against the reference, in points, with its 95\% bootstrap interval over
items. Flips are \rtw\ / \wtr. Lowest is the minimum category ratio against the row's own reference. Capacity
is the reported engine pool capacity, not the maximum admitted sequence length. The capacity-only FP8-weights
reading of Figure~\ref{fig:10} is not assigned to a row.}
\label{tab:12}
\begin{tabular}{@{}rlrrlclrrr@{}}
\toprule
ID & Configuration & $N$ & Score & $\Delta$ [95\% CI] & Flips & Lowest category & Fully correct & Peak GiB & Capacity \\
\midrule
1 & HF layer split & 60 & 93.89 & -- & -- & -- & 55/60 & 36.63 & -- \\
2 & TP8-2K & 60 & 93.89 & -- & -- & -- & -- & 37.50 & 284,130 \\
14 & CUDA graphs off & 180 & 95.56 & 0.00 [0, 0] & 0 / 0 & 1.000 & -- & -- & -- \\
15 & Tuned MoE kernel & 180 & 95.56 & -- & 0 / 0 & 1.000 & 172/180 & 37.51 & -- \\
16 & Triton attention & 180 & 95.56 & 0.00 [0, 0] & 0 / 0 & 1.000 & -- & -- & -- \\
17 & \texttt{torch.compile} off & 180 & 95.56 & 0.00 [0, 0] & 0 / 0 & 1.000 & -- & -- & -- \\
20 & 16K chunk, screen & 180 & 95.56 & -- & 0 / 0 & -- & 172/180 & 37.86 & -- \\
21 & TP8-16K & 360 & 95.21 & 0.00 [0, 0] & 0 / 0 & 1.000 & 340/360 & 37.86 & 338,250 \\
29 & TP8-16K, final check & 1,008 & 95.44 & $+0.30$ [$+0.00$, $+0.69$] & 0 / 3 & 1.000 & 958/1,008 & -- & -- \\
22 & Queue depth 4 & 180 & 95.56 & -- & 0 / 0 & -- & 172/180 & 37.51 & -- \\
26 & Int4 weights (GPTQ) & 360 & 94.63 & $-0.58$ [$-1.60$, $+0.25$] & 3 / 3 & 0.953 (QA) & 340/360 & 37.53 & 2,168,748 \\
24 & FP8 weights, text layers & 360 & 95.19 & $-0.02$ [$-0.28$, $+0.21$] & 1 / 1 & 0.996 (aggr.) & 340/360 & 39.04 & -- \\
25 & FP8 weights, 2\x TP4 & 360 & 94.91 & $-0.30$ [$-0.97$, $+0.14$] & 2 / 1 & 0.984 (QA) & 339/360 & -- & -- \\
27 & FP8 KV cache & 360 & 95.28 & $+0.07$ [$+0.00$, $+0.21$] & 0 / 1 & 1.000 & 341/360 & 37.49 & 824,180 \\
28 & KV offload to CPU & 360 & 95.28 & $+0.07$ [$+0.00$, $+0.21$] & 0 / 1 & 1.000 & 341/360 & 37.92 & 336,559 \\
19 & SGLang, 4K chunks & 360 & 95.28 & -- & 0 / 1 & 1.000 & 341/360 & 38.05 & -- \\
11 & TP4\x PP2 & 360 & 95.28 & $+0.07$ [$+0.00$, $+0.21$] & 0 / 1 & 1.000 & 341/360 & 37.75 & 144,704 \\
12 & Expert parallel & 360 & 95.28 & $+0.07$ [$+0.00$, $+0.21$] & 0 / 1 & 1.000 & 341/360 & 37.48 & -- \\
\bottomrule
\end{tabular}
\end{table}

\figw{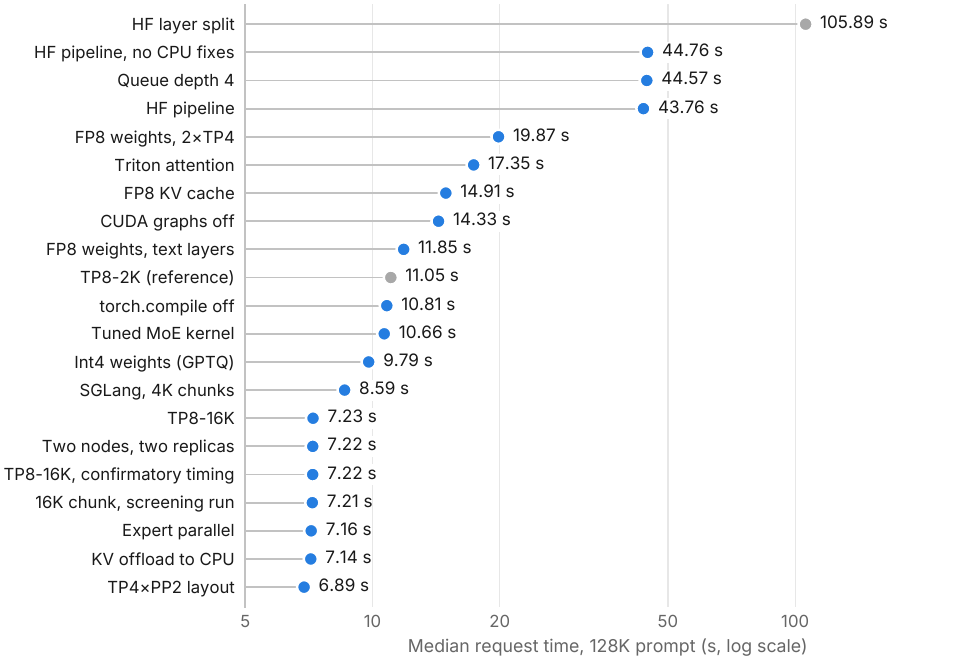}{\textbf{Median request time of every run with a 128K prompt,} slowest first. Grey markers are
the two references.}{47}

\section{The operational run and the second model}
\label{app:operational}

The operational set has 360 RULER items at 32K. Each prompt is answered 17 times with different attention
settings. \cfg{HF layer split} processed 165 of the items, and \cfg{HF pipeline} with both CPU fixes
processed the other 195. So the two runners saw different items, and the comparison is not paired. We compute
the speedup per task, as the ratio of the median item times, and combine the nine tasks with a geometric mean
that is weighted by the number of pipeline items per task. The result is 4.20\x, with per-task values from
3.49\x\ to 5.91\x\ (Figure~\ref{fig:48}). The medians of the two runners over all items are 256.8~s and
49.0~s.

The score difference between the two runners is $+1.19$ points, with an interval of [$-2.42$, $+4.73$]
(Figure~\ref{fig:49}). The reported interval resamples whole items, keeping the 17 answers of each item
together. Because the items differ, an interval that includes zero does not prove equal accuracy on this set.
Identical output is shown separately, on the 60-item check at 128K.

\paragraph{A second model.}
We ported the pipeline to Llama-4-Scout (Figure~\ref{fig:50}). The first port gave the same two test answers
but failed the recorded internal checks. After replacing the default rotary-position setup with the model's
own configuration, the checks matched on 2 of 2 items. The corrected pipeline's prefill time was 13.17~s,
against 54.99~s for the layer split. This small check supports the port on those inputs; it does not
establish exactness in general. A separate Scout run on the 32K set scored 90.9\% [88.4, 93.2], without a
paired baseline.

\figw{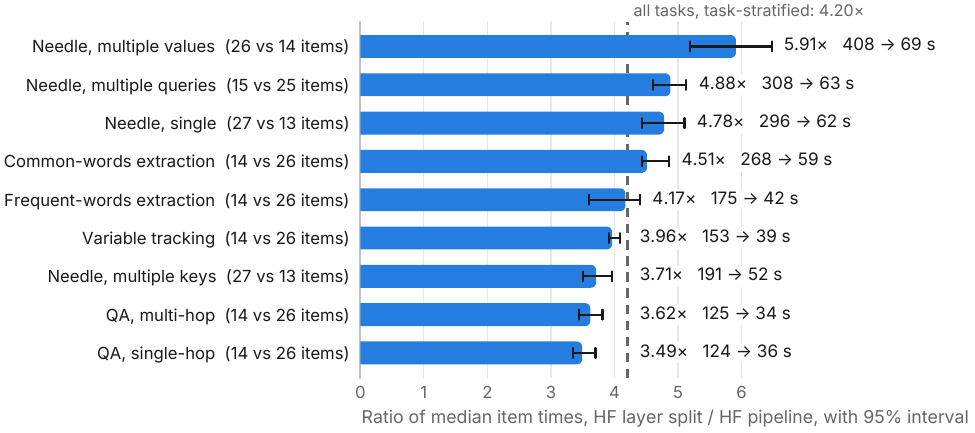}{\textbf{\cfg{HF pipeline} on the operational 32K run, by task.} Bars are ratios of median item
times with bootstrap intervals. The two numbers after each bar are the medians. The two runners processed
different items.}{48}

\figw{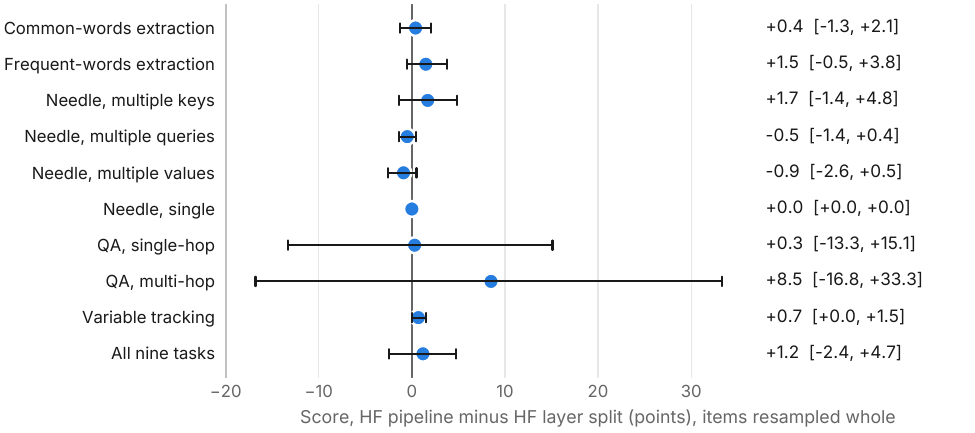}{\textbf{Score difference between the two Hugging Face runners on the operational run, by task.}
Every interval includes zero. The two QA tasks have 14 baseline items each and wide intervals.}{49}

\figw{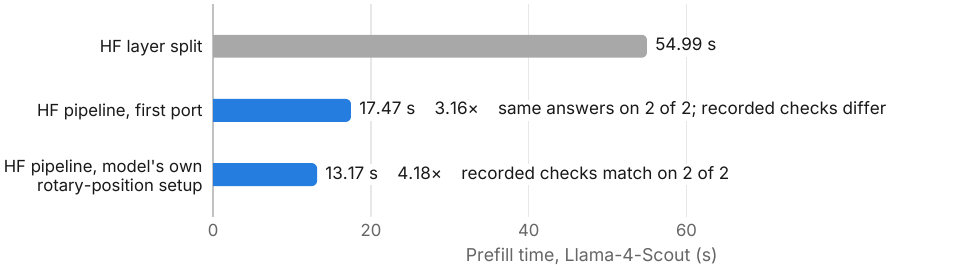}{\textbf{The pipeline on a second model:} prefill time on Llama-4-Scout. The first port preserved
the two test answers but differed on internal checks; the corrected setup matched the reported checks on two
items.}{50}

% Figure 50 may sit at the top of the page on which this appendix starts: skip the float barrier of this one heading
\makeatletter\let\g@savedsecFB\@fb@secFB \let\@fb@secFB\relax\makeatother
\vspace*{0.7em}% the heading follows two top-of-page figures here
\section{Device profile and roofline shares}
\label{app:profile}
\makeatletter\let\@fb@secFB\g@savedsecFB\makeatother

The profile of Step~2 records every kernel on every GPU for one 32K item with 63 generated tokens, after a
warm-up item. Profiling slows the execution, and the two runners have windows of different length (27.97~s
per GPU for the layer split, 44.5 to 58.0~s for the pipeline). So the profile shows where the time goes. It
does not rank the speed of the two runners. Figure~\ref{fig:51} gives the composition of the compute kernels.
About a quarter of compute-kernel time is normalization and elementwise work, spread across many small
kernels. The kernel mix alone does not identify how much runtime a different implementation could save.

\figw{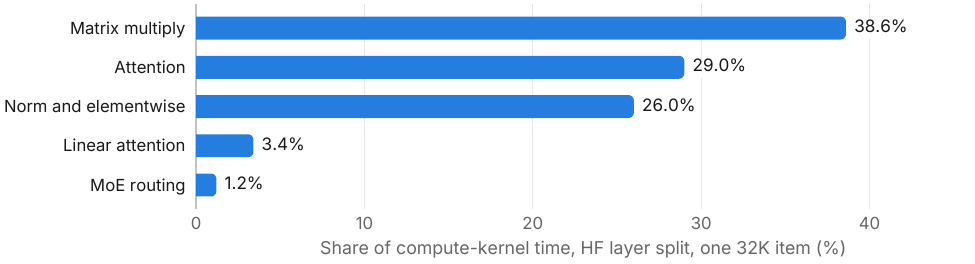}{\textbf{What the compute kernels are,} on \cfg{HF layer split}. The mix on the pipeline is
within 1.2 points of this in every category.}{51}

Figure~\ref{fig:52} repeats the roofline comparison of Figure~\ref{fig:26} with the arithmetic of attention
and cache reads included in our derived accounting. Dividing these estimated counts by reported time and
nominal hardware rates gives 32.5\% of peak compute for prefill and 25.4\% of memory bandwidth for decode.
These are normalized estimates, not hardware-counter measurements of utilization.

\figw{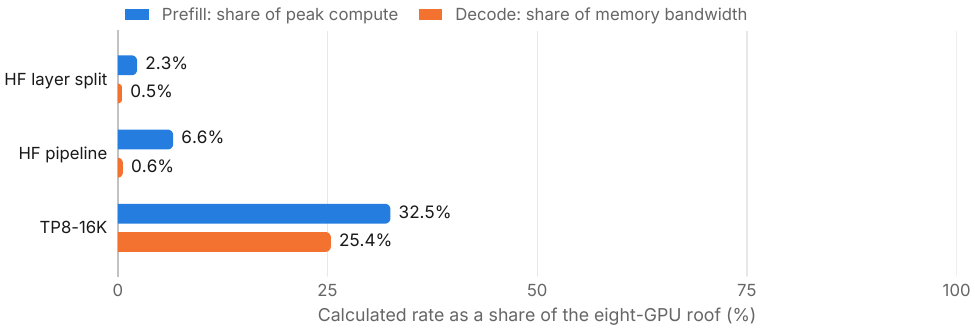}{\textbf{Estimated rates relative to eight-GPU hardware peaks,} with attention work and cache traffic included. The percentages come from derived counts and timing, not measured utilization
counters.}{52}

\section{Sparse-attention methods with a proportional budget}
\label{app:sparse}

Table~\ref{tab:13} lists every method that we ran on the two needle-retrieval tasks. The budget is $T/32$
unless the row says otherwise. The oracle rows select using true attention scores and serve as diagnostic
references. They are not deployable selection methods or formal upper bounds on task accuracy. The losses
describe the recorded implementations, budgets, and two tasks. They are not a verdict on the published
methods in other settings, and no runtime comparison was measured here.

\begin{table}[H]
\centering\small
\caption{Score minus the score of attention over all tokens, in points, on two needle-retrieval tasks. A
dash means not run.}
\label{tab:13}
\begin{tabular}{@{}lrrr@{}}
\toprule
Method & 32K (80 items) & 128K (40 items) & 256K (80 items) \\
\midrule
Oracle page selection & 0.00 & 0.00 & 0.00 \\
Oracle token selection & 0.00 & 0.00 & -- \\
ShadowKV~\cite{shadowkv} & 0.00 & 0.00 & 0.00 \\
Twilight~\cite{twilight} & 0.00 & 0.00 & 0.00 \\
Quest~\cite{quest} & $-1.25$ & 0.00 & 0.00 \\
RocketKV~\cite{rocketkv} & $-1.25$ & 0.00 & 0.00 \\
SnapKV~\cite{snapkv} & $-2.50$ & 0.00 & 0.00 \\
Quest, fused kernel & $-3.75$ & 0.00 & 0.00 \\
Quest, two-level pages & $-6.25$ & $-2.50$ & $-5.00$ \\
Quest, fixed budget of 1,024 tokens & $-1.25$ & $-7.50$ & $-22.50$ \\
StreamingLLM~\cite{streamingllm} & $-100.00$ & $-100.00$ & $-97.50$ \\
H$_2$O~\cite{h2o} & $-100.00$ & $-100.00$ & $-100.00$ \\
Random pages & $-100.00$ & $-100.00$ & -- \\
\bottomrule
\end{tabular}
\end{table}

\section{Definitions of the statistics}
\label{app:stats}

\begin{itemize}[itemsep=0.05em,topsep=0.15em]
\item \textbf{Paired time ratio.} For each item, divide the new configuration's time by its reference's time.
The reported statistic is the median over items; its 95\% interval uses 10,000 bootstrap resamples of those
items.
\item \textbf{Ratio of total times.} The sum of the reference times divided by the sum of the new times on
the same items, with a bootstrap interval. Used for \cfg{HF pipeline}.
\item \textbf{Speedup by task.} The ratio of median item times in each task, combined as a geometric mean
weighted by the number of items of the new configuration in each task.
\item \textbf{Score interval over items.} The score difference with whole items resampled, so that all
answers of one item stay together.
\item \textbf{Identical output.} The same output-token sequence as the reference on the tested inputs.
\item \textbf{Internal checks.} The HF record also reports last-token logit sums and stage-state hashes.
Matching summaries do not prove elementwise logit equality; differing summaries do not by themselves
establish different output tokens.
\item \textbf{Roofline points.} The weight-only illustration counts about $2\Nact T$ prefill operations and
$2\Nact$ BF16 weight bytes per decode step. Dividing the assumed count by measured time gives an estimated
rate. It is not a direct measurement of operations or memory traffic.
\item \textbf{Busy share.} The sum of host-timed forward spans for a stage divided by the phase window. It is
distinct from device compute-kernel activity and from a utilization counter.
\end{itemize}


\begin{thebibliography}{99}\small
\setlength{\itemsep}{0.25em}

\bibitem{sarathi} A.~Agrawal, N.~Kedia, A.~Panwar, J.~Mohan, N.~Kwatra, B.~Gulavani, A.~Tumanov, and R.~Ramjee.
Taming throughput-latency tradeoff in LLM inference with Sarathi-Serve. In \emph{USENIX Symposium on Operating
Systems Design and Implementation (OSDI)}, pages 117--134, 2024.

\bibitem{rocketkv} P.~Behnam, Y.~Fu, R.~Zhao, P.-A.~Tsai, Z.~Yu, and A.~Tumanov. RocketKV: Accelerating
long-context LLM inference via two-stage KV cache compression. arXiv:2502.14051, 2025.

\bibitem{flashattention} T.~Dao, D.~Y.~Fu, S.~Ermon, A.~Rudra, and C.~R\'e. FlashAttention: Fast and
memory-efficient exact attention with IO-awareness. In \emph{Advances in Neural Information Processing Systems
(NeurIPS)}, 2022.

\bibitem{dutta2024} A.~Dutta, S.~Krishnan, N.~Kwatra, and R.~Ramjee. Accuracy is not all you need. In
\emph{Advances in Neural Information Processing Systems (NeurIPS)}, 2024.

\bibitem{efron1993} B.~Efron and R.~J.~Tibshirani. \emph{An Introduction to the Bootstrap}. Chapman \& Hall,
1993.

\bibitem{erdil2025} E.~Erdil. Inference economics of language models. arXiv:2506.04645, 2025.

\bibitem{gptq} E.~Frantar, S.~Ashkboos, T.~Hoefler, and D.~Alistarh. GPTQ: Accurate post-training quantization
for generative pre-trained transformers. In \emph{International Conference on Learning Representations (ICLR)},
2023.

\bibitem{pygraph} A.~Ghosh, A.~Nayak, A.~Panwar, and A.~Basu. PyGraph: Robust compiler support for CUDA
Graphs in PyTorch. arXiv:2503.19779, 2025.

\bibitem{ruler} C.-P.~Hsieh, S.~Sun, S.~Kriman, S.~Acharya, D.~Rekesh, F.~Jia, Y.~Zhang, and B.~Ginsburg. RULER:
What's the real context size of your long-context language models? In \emph{Conference on Language Modeling
(COLM)}, 2024.

\bibitem{gpipe} Y.~Huang, Y.~Cheng, A.~Bapna, O.~Firat, M.~X.~Chen, D.~Chen, H.~Lee, J.~Ngiam, Q.~V.~Le, Y.~Wu,
and Z.~Chen. GPipe: Efficient training of giant neural networks using pipeline parallelism. In \emph{Advances
in Neural Information Processing Systems (NeurIPS)}, 2019.

\bibitem{accelerate} Hugging Face. Accelerate documentation: Big model inference.
\url{https://huggingface.co/docs/accelerate/usage_guides/big_modeling}. Accessed December 2026.

\bibitem{hwang1993} K.~Hwang. \emph{Advanced Computer Architecture: Parallelism, Scalability,
Programmability}. McGraw-Hill, 1993. Section~6.1, linear pipeline processors.

\bibitem{kurtic2025} E.~Kurtic, A.~Marques, S.~Pandit, M.~Kurtz, and D.~Alistarh. ``Give me BF16 or give me
death''? Accuracy-performance trade-offs in LLM quantization. In \emph{Annual Meeting of the Association for
Computational Linguistics (ACL)}, 2025.

\bibitem{vllm} W.~Kwon, Z.~Li, S.~Zhuang, Y.~Sheng, L.~Zheng, C.~H.~Yu, J.~E.~Gonzalez, H.~Zhang, and I.~Stoica.
Efficient memory management for large language model serving with PagedAttention. In \emph{ACM Symposium on
Operating Systems Principles (SOSP)}, 2023.

\bibitem{snapkv} Y.~Li, Y.~Huang, B.~Yang, B.~Venkitesh, A.~Locatelli, H.~Ye, T.~Cai, P.~Lewis, and D.~Chen.
SnapKV: LLM knows what you are looking for before generation. In \emph{Advances in Neural Information
Processing Systems (NeurIPS)}, 2024.

\bibitem{twilight} C.~Lin, J.~Tang, S.~Yang, H.~Wang, T.~Tang, B.~Tian, I.~Stoica, S.~Han, and M.~Gao. Twilight:
Adaptive attention sparsity with hierarchical top-$p$ pruning. arXiv:2502.02770, 2025.

\bibitem{a100} NVIDIA. NVIDIA A100 Tensor Core GPU datasheet. 40~GB SXM: 312~TFLOP/s dense BF16, 1,555~GB/s
memory bandwidth.

\bibitem{nvidia_nim_bench} NVIDIA. NVIDIA NIM LLMs benchmarking: A comprehensive guide to NIM LLM
latency-throughput benchmarking. \url{https://docs.nvidia.com/nim/benchmarking/llm/overview}.
Accessed December 2026.

\bibitem{nvidia_nim_metrics} NVIDIA. NVIDIA NIM LLMs benchmarking: Metrics.
\url{https://docs.nvidia.com/nim/benchmarking/llm/metrics}. Accessed December 2026.

\bibitem{nvidia_nim_ref} NVIDIA. NIM for large language models, reference: Benchmarking.
\url{https://docs.nvidia.com/nim/large-language-models/reference/benchmarking}. Accessed December 2026.

\bibitem{inferencemax} NVIDIA. NVIDIA Blackwell leads on SemiAnalysis InferenceMAX v1 benchmarks. NVIDIA
technical blog, 2025. \url{https://developer.nvidia.com/blog/nvidia-blackwell-leads-on-new-semianalysis-inferencemax-benchmarks}.
Describes the InferenceMAX benchmark of SemiAnalysis.

\bibitem{pinedo} M.~L.~Pinedo. \emph{Scheduling: Theory, Algorithms, and Systems}. Springer, 5th edition,
2016. Chapter on flow shops.

\bibitem{pope2023} R.~Pope, S.~Douglas, A.~Chowdhery, J.~Devlin, J.~Bradbury, J.~Heek, K.~Xiao,
S.~Agrawal, and J.~Dean. Efficiently scaling transformer inference. In \emph{Proceedings of Machine Learning and
Systems (MLSys)}, 2023.

\bibitem{pytorch_cudagraphs} PyTorch. Accelerating PyTorch with CUDA Graphs. PyTorch blog, 2021.
\url{https://pytorch.org/blog/accelerating-pytorch-with-cuda-graphs/}.

\bibitem{qwen35} Qwen Team. Qwen3.5-122B-A10B: model card, configuration and checkpoint index. Hugging Face,
2026. \url{https://huggingface.co/Qwen/Qwen3.5-122B-A10B}. Accessed December 2026. Checkpoint tensor index:
250,173,007,840 bytes.

\bibitem{deepspeedmoe} S.~Rajbhandari, C.~Li, Z.~Yao, M.~Zhang, R.~Y.~Aminabadi, A.~A.~Awan, J.~Rasley, and
Y.~He. DeepSpeed-MoE: Advancing mixture-of-experts inference and training to power next-generation AI scale. In
\emph{International Conference on Machine Learning (ICML)}, 2022.

\bibitem{megatron} M.~Shoeybi, M.~Patwary, R.~Puri, P.~LeGresley, J.~Casper, and B.~Catanzaro. Megatron-LM:
Training multi-billion parameter language models using model parallelism. arXiv:1909.08053, 2019.

\bibitem{shadowkv} H.~Sun, L.-W.~Chang, W.~Bao, S.~Zheng, N.~Zheng, X.~Liu, H.~Dong, Y.~Chi, and B.~Chen.
ShadowKV: KV cache in shadows for high-throughput long-context LLM inference. In \emph{International
Conference on Machine Learning (ICML)}, 2025.

\bibitem{quest} J.~Tang, Y.~Zhao, K.~Zhu, G.~Xiao, B.~Kasikci, and S.~Han. Quest: Query-aware sparsity for
efficient long-context LLM inference. In \emph{International Conference on Machine Learning (ICML)}, 2024.

\bibitem{vaswani2017} A.~Vaswani, N.~Shazeer, N.~Parmar, J.~Uszkoreit, L.~Jones, A.~N.~Gomez, {\L}.~Kaiser,
and I.~Polosukhin. Attention is all you need. In \emph{Advances in Neural Information Processing Systems
(NeurIPS)}, 2017.

\bibitem{vllm_hybrid} vLLM contributors. Hybrid KV cache manager. vLLM design documentation.
\url{https://docs.vllm.ai/en/stable/design/hybrid_kv_cache_manager/}. Accessed December 2026.

\bibitem{vllm_fp8} vLLM contributors. FP8 quantization. vLLM documentation.
\url{https://docs.vllm.ai/en/latest/features/quantization/llm_compressor/fp8/}. Accessed December 2026.

\bibitem{roofline} S.~Williams, A.~Waterman, and D.~Patterson. Roofline: An insightful visual performance
model for multicore architectures. \emph{Communications of the ACM}, 52(4):65--76, 2009.

\bibitem{streamingllm} G.~Xiao, Y.~Tian, B.~Chen, S.~Han, and M.~Lewis. Efficient streaming language models with
attention sinks. In \emph{International Conference on Learning Representations (ICLR)}, 2024.

\bibitem{yuan2024} Z.~Yuan, Y.~Shang, Y.~Zhou, Z.~Dong, Z.~Zhou, C.~Xue, B.~Wu, Z.~Li, Q.~Gu, Y.~J.~Lee, Y.~Yan,
B.~Chen, G.~Sun, and K.~Keutzer. LLM inference unveiled: Survey and roofline model insights. arXiv:2402.16363,
2024.

\bibitem{h2o} Z.~Zhang, Y.~Sheng, T.~Zhou, T.~Chen, L.~Zheng, R.~Cai, Z.~Song, Y.~Tian, C.~R\'e, C.~Barrett,
Z.~Wang, and B.~Chen. H$_2$O: Heavy-hitter oracle for efficient generative inference of large language models.
In \emph{Advances in Neural Information Processing Systems (NeurIPS)}, 2023.

\bibitem{sglang} L.~Zheng, L.~Yin, Z.~Xie, C.~Sun, J.~Huang, C.~H.~Yu, S.~Cao, C.~Kozyrakis, I.~Stoica,
J.~E.~Gonzalez, C.~Barrett, and Y.~Sheng. SGLang: Efficient execution of structured language model programs. In
\emph{Advances in Neural Information Processing Systems (NeurIPS)}, 2024.

\bibitem{dinatale2025} F.~Di~Natale. LLM inference benchmarking: Performance tuning with TensorRT-LLM. NVIDIA
technical blog, July 2025.
\url{https://developer.nvidia.com/blog/llm-inference-benchmarking-performance-tuning-with-tensorrt-llm/}.

\bibitem{qserve} Y.~Lin, H.~Tang, S.~Yang, Z.~Zhang, G.~Xiao, C.~Gan, and S.~Han. QServe: W4A8KV4 quantization
and system co-design for efficient LLM serving. arXiv:2405.04532, 2024.

\bibitem{lserve} S.~Yang, J.~Guo, H.~Tang, Q.~Hu, G.~Xiao, J.~Tang, Y.~Lin, Z.~Liu, Y.~Lu, and S.~Han. LServe:
Efficient long-sequence LLM serving with unified sparse attention. arXiv:2502.14866, 2025.

\bibitem{vllm_engineargs} vLLM contributors. Engine arguments. vLLM documentation.
\url{https://docs.vllm.ai/en/latest/configuration/engine_args/}. Accessed December 2026.

\end{thebibliography}
\end{document}